\documentclass[10pt]{article}

\usepackage[a4paper,margin=1.72cm]{geometry}
\usepackage{amsmath,amssymb,bm,mathtools}
\usepackage{booktabs,longtable,tabularx,array}
\usepackage{graphicx}
\usepackage{xcolor}
\usepackage{microtype}
\usepackage{etoolbox}
\usepackage[numbers,sort&compress]{natbib}
\usepackage[colorlinks=true,linkcolor=blue,citecolor=blue,urlcolor=blue]{hyperref}
\usepackage[nameinlink,noabbrev]{cleveref}
\usepackage{caption}
\usepackage{setspace}
\graphicspath{{./}}
\newcommand{\ii}{\mathrm{i}}
\newcommand{\e}{\mathrm{e}}
\newcommand{\HH}{H_{\mathrm H}}
\newcommand{\Heff}{H_{\mathrm{eff}}}
\newcommand{\Gnr}{\boldsymbol{\Gamma}_{\mathrm{nr}}}
\newcommand{\Grad}{\boldsymbol{\Gamma}_{\mathrm{rad}}}

\usepackage[T1]{fontenc}
\usepackage{lmodern}
\title{\textbf{Maximal Chiral Radiation Engineering with Bound States in the Continuum and Momentum-Locked Valley Emission}}
\author{
Gianluca Balestra$^{1}$, Sergio Balestrieri$^{2}$, Laura Polimeno$^{1}$,\\
David Maria Tobaldi$^{1}$, Iolena Tarantini$^{3}$, Massimo Cuscun\`a$^{1}$,\\
Gianluigi Zito$^{2,*}$, Marco Esposito$^{1,*}$
}

\date{}
\begin{document}
\maketitle
\begin{center}
\small
$^{1}$ Institute of Nanotechnology (NANOTEC), National Research Council of Italy (CNR),
Via Monteroni, 73100 Lecce, Italy\\
$^{2}$ Institute of Applied Sciences and Intelligent Systems ``E. Caianiello'' (ISASI),
National Research Council of Italy (CNR), Via Pietro Castellino 111, 80131 Naples, Italy\\
$^{3}$ Department of Experimental Medicine, University of Salento, 73100 Lecce, Italy\\
$^{*}$ Corresponding authors: gianluigi.zito@na.isasi.cnr.it; marco.esposito@cnr.it
\end{center}
\begin{abstract}
Helicity-selective radiation zeros associated with quasi-bound states in the continuum (qBICs) are often engineered in particular geometries, whereas predictive control over their momentum-space trajectories and the extent of chiral radiation remains challenging. Here, we develop a symmetry-guided analytical inverse-design framework based on the simple radiation zeros and the momentum- and asymmetry-dependent leakage laws of parent BIC states. Crossing a simple zero reverses the complex radiation phase by \ensuremath{\pi}; in a phase-compatible common-pole TE/TM pair, this enables opposite quadrature relations at reciprocal momenta. In-plane asymmetry controls radiative-amplitude balance, while out-of-plane slant shifts the zero and thereby displaces the helicity-selective points. We implement this strategy in a monolithic silver metasurface containing three-dimensional nanohelical apertures. The geometry hybridizes otherwise polarization-separated resonances, producing common-pole radiation amplitudes and extended regions of complementary circular radiation. A multimode Hamiltonian and complex radiation operator, tested against full-wave simulations, Jones-matrix analysis and angle-resolved spectroscopy, separate photonic band hybridization from coherent leakage interference. Spectral alignment with the A-exciton of monolayer WS\ensuremath{_2} transfers the engineered helicity--momentum texture to room-temperature photoluminescence, producing momentum-locked circular emission with local dissymmetry approaching the theoretical limit of 2. These results establish symmetry-derived radiation laws as a route to controlling chiral-domain extent, radiative loss and valley-linked light--matter interactions over extended energy--momentum regions.
\end{abstract}


\section*{Introduction}\label{introduction}

Bound states in the continuum (BICs) are eigenstates embedded in an open radiation continuum yet decoupled from its available leakage channels through symmetry or destructive interference\textsuperscript{1--4}. Near a symmetry-protected BIC with a simple radiation zero, the leading radiation amplitude scales with momentum displacement, while a weak geometric asymmetry can open a previously forbidden channel with an amplitude proportional to the perturbation. The corresponding partial radiative loss scales quadratically\textsuperscript{5,6}. These radiation laws offer a simple basis for controlling not only the resonance linewidth, but also the balance and polarization of the emitted light.

Circular radiation requires two coherent S- and P-polarized components of equal magnitude and relative phase \ensuremath{\pm}\ensuremath{\pi}/2. Their microscopic origin is not unique. Three-dimensional architectures can encode structural handedness\textsuperscript{7--9}, but structural chirality and the helicity of the emitted field are distinct properties\textsuperscript{10,11}. Fernandez-Corbaton et al. formalized the conditions for maximum electromagnetic chirality in reciprocal systems\textsuperscript{12}; Gorkunov et al. showed that a chiral qBIC can selectively decouple a resonant state from one circular continuum while retaining coupling to the opposite helicity\textsuperscript{13}, while Overvig et al. established polarization control through quasi-BIC leakage over the Poincaré sphere\textsuperscript{14}. Recent works involved balanced electric--magnetic radiation\textsuperscript{15,16}, hybridized orthogonally polarized modes\textsuperscript{17--19} and helicity-selective lasing\textsuperscript{20}. However, these results are often demonstrated in specific geometries or at isolated resonances. Following the pioneering demonstration by Liu et al.\textsuperscript{21} of circularly polarized states emerging from a parent BIC through in-plane symmetry breaking, the work of Chen et al.\textsuperscript{15} attracted considerable attention by introducing an additional out-of-plane asymmetry. Combining slant and tapering in dielectric apertures enabled the displacement of a helicity-selective radiation zero to normal incidence, thereby extending the original symmetry-breaking strategy to intrinsic chirality. For emitters, in addition, the relevant signal occupies a finite energy--momentum region\textsuperscript{22}. Merged BICs\textsuperscript{23} and multimode Friedrich--Wintgen interference\textsuperscript{6} further motivate predictive control over entire radiative branches, including the position and extent of their chiral domains.

The challenge, which we address in this work, is to establish simple and physically grounded inverse-engineering rules that are broadly applicable to metasurfaces and photonic crystals of different geometries and symmetries, without requiring detailed knowledge of the microscopic multipolar decomposition of their radiation. By deriving these rules from the symmetry properties of the parent eigenstates and their coupling to the radiation continuum, we aim to provide a general framework for engineering helicity, radiative losses and the spatial extent of chiral domains in momentum space. We develop a symmetry-guided analytical inverse-design framework based on the momentum- and asymmetry-dependent radiation laws of parent BIC states. Central to this framework is the simple (first-order) radiation zero of a symmetry-protected BIC, which provides the physical basis for engineering both the amplitude and phase of its radiative coupling. At the BIC momentum \emph{k}\textsubscript{BIC}, coupling to the radiation continuum vanishes, while the leading radiative amplitude \emph{a}\textsubscript{qBIC} grows linearly with momentum displacement with complex coefficient \emph{a}:

\begin{equation}\label{main:eq1}
a_{qBIC}(k) \simeq a\left( k - k_{BIC} \right),\quad\quad a \neq 0,\quad\quad\gamma_{rad} \propto \left| a_{qBIC}(k) \right|^{2} \propto \left( k - k_{BIC} \right)^{2}.
\end{equation}

The momentum-dependent leakage amplitude changes sign across an exact real-momentum zero, producing a \ensuremath{\pi} phase reversal. In the symmetry-broken, common-pole systems initially considered here, the complex coupling between orthogonal radiation channels converts this phase structure into opposite TE/TM quadratures on the two sides of the zero. The second engineering rule leverages the fact that momentum scaling and in-plane asymmetries can be tailored to set TE and TM amplitude balance. Finally, an out-of-plane asymmetry, implemented through a through-film slant of the unit-cell aperture, displaces the parent radiation zero in momentum space. This additional degree of freedom allows the TE/TM amplitude balance to be achieved at prescribed momenta, including normal incidence, thereby controlling the positions of the helicity-selective radiation zeros. Importantly, these conditions are not restricted to isolated, finely tuned geometries but can be satisfied along continuous manifolds in the geometric parameter space. Together, these relations allow full engineering of circular-polarization zeros and momentum-space extent of useful chiral radiation, based on first principles independent of the specific design --- the symmetry group transformations of the photonic lattice --- and thereby identifying entire classes of symmetry-compatible geometric deformations rather than individual optimized structures. Such control is also particularly important for optical emitters, which couple to extended energy--momentum regions.

The main theoretical construction is provided for a parent BIC belonging to the B\ensuremath{_1} irreducible representation of the C$_{4v}$ point group, taken as a representative square-lattice implementation. This choice also allows us to benchmark our theoretical predictions against the slanted, asymmetric dielectric aperture demonstrated by Chen et al.\textsuperscript{15}, which belongs to the same symmetry class. Subsequently, we extend it from an individual BIC-derived resonance to multimode photonic dispersions. Indeed, an essential requirement of our strategy is that the two orthogonal S- and P-polarized radiation amplitudes originate from the same resonant eigenmode and thus share a common complex scattering pole. This condition can be satisfied either by opening an additional radiation channel of an existing eigenmode through controlled symmetry breaking or by deliberately hybridizing initially polarization-separated resonances to create eigenmodes with mixed polarization character. We experimentally implement the latter strategy in a monolithic Ag metasurface patterned with intrinsically chiral three-dimensional nanohelical apertures. By breaking the relevant mirror symmetries, the helicoidal geometry enables coupling between otherwise separated modal domains, extending helicity engineering over hybridized photonic branches.

The resulting momentum-resolved helicity is relevant to monolayer WS\ensuremath{_2}, whose \emph{K} and \emph{K\ensuremath{\prime}} valley optical transitions have opposite circular selection rules\textsuperscript{24--27}. Chiral nanophotonic structures have been used to control valley-linked absorption and emission\textsuperscript{28--32}, BIC photonic crystals to redirect WS\ensuremath{_2} photoluminescence\textsuperscript{33}, and high-Q chiral cavities and polaritonic structures to enhance helicity-selective responses\textsuperscript{34,35}. By aligning our engineered photonic branches with the WS\ensuremath{_2} A-exciton, we transfer their helicity--momentum texture to room-temperature emission over broad angular regions. The metasurface operates as a momentum- and helicity-selective photonic reservoir, in which coherent radiative interference suppresses opposite circular polarization channels at reciprocal momenta. Coupling monolayer WS\ensuremath{_2} to this engineered environment translates the helicity-dependent radiation landscape into spin--momentum-locked photoluminescence. The resulting emission exhibits pronounced directional helicity selectivity, with circular dissymmetry approaching its theoretical limit of 2.

\section*{Results}\label{results}

\subsection*{Multimode Hamiltonian and complex radiation-channel}

We first reconstruct the photonic dispersion in a square lattice using temporal coupled-mode theory\textsuperscript{36} (full derivation in \textbf{Supporting Information, Sec. S1, Table S1}). In brief, the resonant subspace is truncated to four interacting waves \(\left| D_{+}\rangle, \right|Q_{1}\rangle,|D_{-}\rangle\) and \(|Q_{2}\rangle\). The \(D_{\pm}\) components are counter-propagating approximately linear waves coupled by the mass term \emph{U}, whereas \(Q_{1}\)and \(Q_{2}\) provide the quadratic branches required to reproduce the observed avoided crossings and weakly dispersive response. Along the measured\(\ \Gamma - X\) momentum cut, the Hermitian four-wave Hamiltonian is

\begin{equation}\label{main:eq2}
H_{H}(k) = \begin{pmatrix}
\omega_{1} + v_{g}k & C & U & - V \\
C & \omega_{2} + \alpha_{1}k^{2} & - C & 0 \\
U & - C & \omega_{1} - v_{g}k & V \\
 - V & 0 & V & \omega_{3} + \alpha_{2}k^{2}
\end{pmatrix},\quad\quad H_{H}(k)\mathbf{\psi}_{n}(k) = \omega_{n}(k)\mathbf{\psi}_{n}(k).
\end{equation}

Here \(v_{g}\) is the slope of the counter-propagating linear waves crossing at \ensuremath{\omega}\ensuremath{_1}; \ensuremath{\alpha}\textsubscript{1} and \ensuremath{\alpha}\textsubscript{2} are the quadratic dispersion coefficients; \emph{U} couples the two linear components, \emph{C} hybridizes the linear and quadratic sectors, and \emph{V} couples the fourth wave to \(D_{+}\) and \(D_{-}\). This multimode description has been introduced in earlier work\textsuperscript{6} to reconstruct the underlying real-frequency bands, to extend the Friedrich--Wintgen treatment of interacting bright/dark\textsuperscript{37} and Dirac-like systems\textsuperscript{38--40}, with recent extension to polaritonics\textsuperscript{41}, and found in excellent agreement with rigorous coupled-wave analysis (RCWA) simulations and experimental measurements.

Chirality enters when its eigenvectors are coupled to the radiation continuum, which is described by a complex radiation coupling operator \(\mathbf{D}(k)\), which maps the four-component eigenvector onto the outgoing S/P amplitudes. For the top and bottom ports (which in general lead to different responses),

\begin{equation}\label{main:eq3}
D = \begin{pmatrix}
D_{s,t} \\
D_{p,t} \\
D_{s,b} \\
D_{p,b}
\end{pmatrix} \in \mathbb{C}^{4 \times 4}.
\end{equation}

For an eigenstate \emph{n} and selected port \(\eta \in \left\{ t,b \right\}\),

\begin{equation}\label{main:eq4}
\mathbf{a}_{n}^{(\eta)}(k) = \begin{pmatrix}
a_{S,n}^{(\eta)} \\
a_{P,n}^{(\eta)}
\end{pmatrix} = \begin{pmatrix}
\mathbf{D}_{s,\eta}(k) \\
\mathbf{D}_{p,\eta}(k)
\end{pmatrix}\mathbf{\psi}_{n}(k),\quad\quad a_{\mu,n}^{(\eta)}(k) = \sum_{j = 1}^{4}d_{\mu,\eta;j}(k)c_{jn}(k).\
\end{equation}

Here \(d_{\mu,\eta;j}\) denotes a continuum-coupling coefficient of the internal elementary \emph{j}-th wave, whereas \(a_{\mu,n}^{(\eta)}\) denotes the outgoing amplitude of the complete eigenmode. Destructive cancellation of that sum is the Friedrich--Wintgen interference condition expressed directly in the continuum-coupling basis. The non-Hermitian Hamiltonian of the system is

\begin{equation}\label{main:eq5}
H_{eff}(k) = H_{H}(k) + \Delta_{rad}(k) - \frac{i}{2}D^{\dagger}(k)D(k) - \frac{i}{2}\Gamma_{nr}(k).
\end{equation}

Here \(D^{\dagger}(k)D(k) = \Gamma_{rad}\) determines the radiative decay matrix\textbf{,} \(\Gamma_{nr}\)contains non-radiative loss (e.g., dominated by absorption in silver), and \(\Delta_{rad}\) describes the Hermitian radiative frequency renormalization\textsuperscript{6}. The diagonal elements of \(D^{\dagger}D\mathbf{\ }\)describe the radiation of the uncoupled components, whereas its off-diagonal elements encode continuum-mediated, far-field dissipative coupling. The same radiation operator therefore determines both the observed far-field amplitudes and the radiative part of the open-system dynamics. The radiation-dark limit occurs when a hybrid eigenvector enters the null space of the complete radiation operator at a certain momentum,

\begin{equation}\label{main:eq6}
D\left( k_{BIC} \right)\mathbf{\psi}_{n}\left( k_{BIC} \right) = 0.
\end{equation}

The circular basis is constructed from the S/P radiation amplitudes. With the helicity convention used throughout the simulations and experiments, the RCP and LCP amplitudes are respectively

\begin{equation}\label{main:eq7}
a_{R} = \frac{a_{S} - ia_{P}}{\sqrt{2}},\quad\quad a_{L} = \frac{a_{S} + ia_{P}}{\sqrt{2}},
\end{equation}

with third Stokes parameter

\begin{equation}\label{main:eq8}
S_{3} = \frac{\left| a_{R} \right|^{2} - \left| a_{L} \right|^{2}}{\left| a_{R} \right|^{2} + \left| a_{L} \right|^{2}} = \frac{2\, Im\left( a_{P}a_{S}^{*} \right)}{\left| a_{S} \right|^{2} + \left| a_{P} \right|^{2}}.
\end{equation}

A helicity-selective radiation zero --- leading to the maximal chirality of the optical response --- is therefore obtained when

\begin{equation}\label{main:eq9}
a_{L} = 0 \Longleftrightarrow a_{P} = + ia_{S},\quad\quad a_{R} = 0 \Longleftrightarrow a_{P} = - ia_{S}.
\end{equation}

Thus, cancellation of one circular channel requires equal S/P amplitudes and phase quadrature, \(\left| a_{S} \right| = \left| a_{P} \right|\) and \(\Delta\phi_{SP} = \pm \pi/2\). Since the S and P amplitudes are themselves coherent sums of the four internal modes, the chiral response is generated by multimode hybridization followed by radiation projection onto the helicity basis.

\subsection*{Symmetry-derived radiation laws and inverse-design strategy}

\textbf{Figure 1} summarizes the symmetry-guided design principle for a square-lattice realization, where we select a nondegenerate \emph{B\textsubscript{1}} parent state of the \emph{C\textsubscript{4v}} point group. Examples of in-plane geometric perturbations are shown in \textbf{Fig. 1a.} The first-order radiation vectors are specific to the representation and to the chosen deformation directions (\textbf{Supporting Information, Sec. S2}). For a given resonant branch and output port, let \(\delta\) denote in-plane asymmetry and \(\varphi\) out-of-plane slant. Covariance under the \emph{C\textsubscript{4v}} symmetry operations, accounting for the \emph{B}\textsubscript{1} transformation character of the parent BIC, yields the following first-order transverse radiation law, with complex coefficients \emph{a}, \emph{b}, and \emph{c}:

\begin{equation}\label{main:eq10}
\mathbf{a}_{xy}\left( \mathbf{k},\delta,\varphi \right) = a\begin{pmatrix}
k_{x} \\
 - k_{y}
\end{pmatrix} + b\delta\begin{pmatrix}
0 \\
1
\end{pmatrix} + c\varphi\begin{pmatrix}
1 \\
0
\end{pmatrix} = \begin{pmatrix}
ak_{x} + c\varphi \\
 - ak_{y} + b\delta
\end{pmatrix}
\end{equation}

Remarkably, Eq. (10) can be recast in the compact form

\begin{equation}\label{main:eq11}
\mathbf{a}_{xy}\left( \mathbf{K} \right) = a\begin{pmatrix}
K_{x} \\
 - K_{y}
\end{pmatrix},\quad\quad\mathbf{K} = \begin{pmatrix}
k_{x} + \frac{c}{a}\varphi \\
k_{y} - \frac{b}{a}\delta
\end{pmatrix},
\end{equation}

where \(\mathbf{K}\) defines a generally complex synthetic momentum incorporating the geometric deformations. Within this description, momentum displacement and symmetry-breaking perturbations enter the radiation law on an equal footing. Along a generic direction of the in-plane momentum \(\ \mathbf{k}\  = \ k(cos\ \beta,sin\ \beta),\) the outgoing radiation amplitudes can be obtained by projecting the laboratory radiation vector onto the local TM (P) and TE (S) polarization directions (up to conventional oblique-incidence normalization factors):

\begin{equation}\label{main:eq12}
a_{P}(k,\beta) = ak\cos(2\beta) + b\delta \sin\beta + c\varphi \cos\beta,
\end{equation}

\begin{equation}\label{main:eq13}
a_{S}(k,\beta) = - ak\sin(2\beta) + b\delta \cos\beta - c\varphi \sin\beta.
\end{equation}

The two high-symmetry cuts exchange the role of the momentum-dependent radiation zero:

\begin{equation}\label{main:eq14}
\Gamma X(\beta = 0):\mspace{6mu}\mspace{6mu} a_{P} = ak + c\varphi,\mspace{6mu}\mspace{6mu}\mspace{6mu} a_{S} = b\delta;
\end{equation}

\begin{equation}\label{main:eq15}
\Gamma M(\beta = \pi/4):\mspace{6mu}\mspace{6mu}\mspace{6mu} a_{P} = (b\delta + c\varphi)/\sqrt{2},\mspace{6mu}\mspace{6mu}\mspace{6mu} a_{S} = - ak + (b\delta - c\varphi)/\sqrt{2}.
\end{equation}

Along \ensuremath{\Gamma}--\emph{X}, Eq. (14) reveals the distinct roles of the two deformations. The complex P amplitude varies linearly with signed momentum \(k\), and its zero can be displaced from \ensuremath{\Gamma} by the slant \(\varphi\), whereas \ensuremath{\delta} opens a finite S radiation channel (\textbf{Fig. 1b}). We can say that \(\varphi\) acts as a longitudinal momentum displacement of the P-polarized radiation zero inherited from the parent BIC, whereas \(\delta\) emulates a transverse momentum shifting the momentum coordinate from the forbidden original direction (without changing the physical momentum). In other words, given a surface branch in momentum space, the asymmetries shift the reference system of the associated radiation vector.

Recalling Eq. (1), provided that the P component retains an exact simple zero at a real momentum \(k_{B} = - c\varphi/a\), its sign reversal induces a change of \(\pi\) in the relative S/P phase. For a phase-compatible common-pole radiation pair, this produces opposite phase quadratures on either side of the zero. Equal amplitudes are then attained at two momenta carrying opposite circular polarizations, symmetrically located around the displaced radiation zero inherited from the parent BIC (\textbf{Fig. 1c}). To leading order, their candidate positions are \(k_{\pm} = k_{B} \pm i\frac{b}{a}\delta = - \frac{c}{a}\varphi \pm i\frac{b}{a}\delta.\) When these solutions are real, the slant controls their midpoint through the displacement of \(k_{B}\), while \ensuremath{\delta} controls their separation (\textbf{Fig. 1d}). One of the circular-channel zeros may occur at normal incidence when \(c\varphi = \pm ib\delta.\) Other parent irreducible representations and point groups obey different symmetry-allowed radiation laws (\textbf{Supporting Information, Sec. S2}).

A more general construction is obtained by introducing two independently oriented deformation vectors, \(\mathbf{\delta}\) and \(\mathbf{\phi}\), such that

\[\mathbf{a} = aT_{B_{1}}\mathbf{K},\quad\quad\mathbf{K} = \mathbf{k} - \frac{b}{a}\mathbf{\delta} + \frac{c}{a}\mathbf{\phi},\]

where \(T_{B_{1}} = diag(1, - 1)\) (\textbf{Supporting Information, Sec. S3}). The complex nature of the synthetic momentum \(\mathbf{K}\) enables simultaneous control over the amplitude and relative phase of the outgoing polarization components. In the phase-compatible limit, \(b/a \in i\mathbb{R}\) and \(c/a \in \mathbb{R}\), the two complementary circular radiation zeros can be positioned in momentum space according to \(\mathbf{k}_{R0,L0} = \mathbf{\rho} \pm \mathbf{s},\) where \(\mathbf{\rho}\) is the midpoint displacement from \(\Gamma\) and \(\mathbf{s}\) is the directed half-separation vector. Within the first-order model, four geometric degrees of freedom govern the positioning of the C-point pair, which are illustrated with representative aperture transformations enabling this additional orientational control in \textbf{Fig. S1}. The resulting evolution of the C-point pair, from the undeformed parent BIC to independently prescribed positions, is illustrated in \textbf{Fig. S2}.

The linear coefficients can be obtained directly from the Hamiltonian diagonalization fitting numerical simulations of the specific design. The existence of a real valued momentum zero satisfying both phase and amplitude conditions must then be verified from the tracked resonant branch. We verified that the corner-truncated and trapezoidal apertures, with either single- or double-sided tapering, allow easy geometric implementations of these inverse-design rules.

\subsection*{Common resonant pole condition}

In a mirror-symmetric square lattice, S- and P-polarized scattering along \ensuremath{\Gamma}--X and \ensuremath{\Gamma}--M generally select different sets of resonant eigenmodes according to their mirror parity. Each nondegenerate eigenmode is characterized by a single complex resonance pole, \({\widetilde{\omega}}_{n}\left( \mathbf{k} \right) = \omega_{n}\left( \mathbf{k} \right) - \frac{i}{2}\gamma_{n}\left( \mathbf{k} \right),\) where \(\gamma_{n}\) denotes the resonance FWHM. The slanted-trapezoid dielectric aperture studied by Chen et al. provides a clean benchmark of the symmetry-derived radiation laws, and also clarifies another fundamental criterion. In \textbf{Fig. S3}, we show that along \ensuremath{\Gamma}--X, a BIC exists at normal incidence as visible in the P-radiation channel (the S-channel is closed for all wavevectors along this direction). Only on this specific resonance, the in-plane taper \(\delta\) opens the S component. Then, the through-film slant moves the P zero along signed momentum. The simple-zero P amplitude changes sign across zero as evidenced by the scattering pole calculations. Thereby, when the fitted coefficients place the two components in quadrature, opposite circular zeros occur at the amplitude-balance crossings in symmetric positions around the first-order radiation zero at \emph{k}\textsubscript{BIC}.

However, the coexistence of TE and TM radiation channels does not necessarily imply their association with the same electromagnetic eigenmode --- common pole condition. Indeed, all other resonances that can be tracked in the band diagram show a distinct behavior. A prerequisite for intrinsic control of the resonant eigenpolarization is that the two outgoing polarization components share a common resonant pole since the radiation laws described above can be usedto manipulate the radiative balance and phase only if the S- and P-polarized amplitudes evolve along the same eigenfrequency curve (say, \({\widetilde{\omega}}_{TE} = {\widetilde{\omega}}_{TM}\)). This depends on the unit cell geometry. For the circular-aperture reference, for instance, the relevant polarization-selected resonances originate from distinct branches, and no equally suitable single mode persists under the required deformation. In this case, the radiation laws cannot be transferred directly between those resonances (\textbf{Fig. S4}). A more general strategy to control this mechanism is necessary. One possibility is hybridizing initially distinct eigenmodes using the very same symmetry breaking principle leading to the radiation opening in the first place, thus enforcing them to share a common pole through hybridization. The three-dimensional helicoidal aperture provides this route producing hybridized branches that radiate coherently into both S and P channels. Other geometries for mode hybridization are of course possible.

\subsection*{Metasurface design}

The experimental design used to engineer chiral far-field emission of WS\textsubscript{2} photoluminescence is a three-dimensional hollow-nanohelix-based metasurface (3D-NHbM) (\textbf{Fig. 2a}). The unit cell consists of an arc-shaped aperture whose local etch depth evolves along the azimuthal trajectory, milled through a silver film deposited on a glass substrate (\textbf{Fig. 2b}), following previous nanofabrication strategies\textsuperscript{8}. As shown in \textbf{Fig. S5}, the straight-hole reference retains largely separable S- and P-polarized branches, whereas the helicoidal geometry hybridizes these branches and lifts their near-flat-band spectral overlap. The expected resulting radiation landscape calculated through the Hamiltonian model is illustrated in \textbf{Fig. 2c} (details of calculation are in \textbf{Supporting Information, Sec 6}). The dispersions of the hybridized photonic branches exhibit complementary radiative responses in the RCP and LCP channels. This redistribution of radiative weight across momentum space produces selected states for which one circular radiation component is suppressed while the opposite component remains radiative. Reversing the in-plane momentum exchanges the preferential helicity at the complementary states, i.e. a spin--momentum correspondence. \textbf{Figure 2d} shows the calculated near-field distributions and far-field eigenpolarization maps. At selected reciprocal momenta, the near-field excitation of the resonant mode is strongly enhanced for one incident circular polarization and quenched for the other, with complementary behaviour upon momentum reversal. The intensity enhancement approaches \(10^{3}\) around the lower chiral qBIC pair near 2.34 eV (including measured silver extinction coefficient), while the accompanying momentum-space polarization maps identify the helicity carried by the residual radiation.

\subsection*{Theory validation and characterization of far-field chirality}

Two spectrally shifted realizations of the same platform are used below. The first is designed around 2.33 eV for passive far-field and SNOM characterization, whereas the second is shifted toward the \(\sim 2.0\ \)eV WS\textsubscript{2} A-exciton emission for the active PL experiments. The same branch-resolved radiation mechanism applies to both devices.

\textbf{Fig. 3a} compares the branch-resolved radiation model, and its associated reflectance circular dissymmetry (\textbf{Fig. 3b}), defined as

\begin{equation}\label{main:eq16}
\mathcal D=2\mathrm{CD}=2\left( I_{R} - I_{L} \right)/\left( I_{R} + I_{L} \right),
\end{equation}

with the angle-resolved reflectance and experimental dissymmetry from the first fabricated 3D-NHbM shown in \textbf{Fig. 3c-d}. The measured spectrum resolves the same hybridized branch manifold and reproduces the complementary redistribution of RCP and LCP radiative weight predicted by the model. The highest-energy chiral resonance reaches \(Q \approx 120\) in the representative dataset. The strongest helicity selectivity occurs at finite-momentum, where \(\mathcal{D}\) approaches its limiting values of \(\pm 2\) around the helicity-selective radiation minima.

The branch-resolved linewidths \(\gamma_{R}^{(n)}(k)\)and \(\gamma_{L}^{(n)}(k)\) further expose the underlying continuum coupling (\textbf{Fig. 3e,f}). Their minima identify the momenta at which a tracked eigenvector approaches the null space of the corresponding circular projection of \(\mathbf{D}\). The geometry sets the complex coupling between the internal modes and external channels, whereas momentum changes the hybrid eigenvector that is projected through that coupling. This allows us to define the radiation-loss circular dichroism, \(CD = \left\lbrack \gamma_{R}^{(n)}(k) - \gamma_{L}^{(n)}(k) \right\rbrack/\left\lbrack \gamma_{R}^{(n)}(k) + \gamma_{L}^{(n)}(k) \right\rbrack\) and evaluate its magnitude over finite momentum domains (\textbf{Fig. 3g}).

\textbf{Figure S6} compares the fitted model with full-wave RCWA for this first metasurface. The model reproduces the complementary visibility of the same branches in the two circular channels. The complex-Jones analysis in \textbf{Fig. S7} tests the amplitude balance and phase quadrature in the full-wave response. Along each branch, both the relative S/P amplitude and phase evolve continuously with momentum. At the identified chiral points, the two components become approximately equal in magnitude while their relative phase approaches \(\pm \pi/2\), and \(\left| S_{3} \right|\) approaches unity. \textbf{Figure S8} applies the same diagnostics to the tracked eigenvectors of the four-wave model and recovers the corresponding RCP and LCP radiation zeros. For a fixed structural enantiomer, suppression of one circular channel at one finite momentum is accompanied by the complementary helicity response at the reciprocal momentum. It is also evident that the relevant branch of the present helicoidal structure retains a strongly suppressed P-polarized radiation component at normal incidence, while its S-polarized component remains finite. A noteworthy feature of this metasurface is that the intrinsic chirality of the unit cell hybridizes otherwise polarization-separated modes without necessarily inducing intrinsic optical chirality at normal incidence, owing to the preserved suppression of the P-polarized radiation channel inherited from the parent BIC. Therefore, the equal-amplitude requirement for circular cancellation cannot be satisfied at normal incidence. This highlights that structural chirality alone does not guarantee chiral resonant radiation at normal incidence\textsuperscript{42}. Nonetheless, this is consistent with our design objective, which is not achieving a chiral qBIC at normal incidence, but spatially separating the RCP and LCP radiation extrema at opposite momenta within a symmetric angular detection range, quantifying the chiral coupling extent with the emitters.

\subsection*{Characterization of near-field chirality}

Aperture SNOM probes the local response of the same chiral structure from a complementary perspective (\textbf{Fig. 4}). A silver-coated aperture probe with approximately 90 nm opening locally excites the metasurface at 2.33 eV from the superstrate side, while transmitted light is collected through the substrate and analyzed in either RCP or LCP. Because the localized aperture excites a broad in-plane momentum distribution and the objective integrates over a finite numerical aperture, the measured map is not the single-\(k\) quantity \(|E|^{2}\). It is instead a helicity-resolved local excitation--mode--outcoupling transfer function that may be written as

\begin{equation}\label{main:eq17}
I_{\sigma}^{SNOM}\left( \mathbf{r}_{t},\omega \right) \propto \int_{NA}^{}d\mathbf{k}_{\parallel}\, W_{coll}\left( \mathbf{k}_{\parallel} \right)\left| D_{\sigma n}^{(b)}\left( \mathbf{k}_{\parallel} \right)\frac{g_{n}\left( \mathbf{k}_{\parallel},\mathbf{r}_{t} \right)}{\omega - {\widetilde{\omega}}_{n}\left( \mathbf{k}_{\parallel} \right)} \right|^{2}.
\end{equation}

Here \(g_{n}\) describes the coupling of the localized aperture source to eigenmode \(n\), \(D_{\sigma n}^{(b)}\) is its radiation amplitude into helicity \(\sigma\ \)at the bottom port, and \(W_{coll}\) contains the collection and detection transfer function. Because the experimental structure does not weigh the two reciprocal momentum regions identically, the pupil-integrated signal need not cancel even for an underlying reciprocal radiation texture. For the right-handed structure, the RCP-filtered transmitted signal is approximately one order of magnitude larger than the LCP-filtered signal at the selected resonance (\textbf{Fig. 4a}). The calculated helicity-resolved near-field response of the corresponding resonance reproduces the principal spatial features of the measured response (\textbf{Fig. 4b}). The simultaneously recorded topography is shown in \textbf{Fig. 4c}. The near field is strongly chiral and tightly confined to the three-dimensional aperture. The normalized optical-chirality density reaches an enhancement of approximately 50 at the metasurface surface (\textbf{Fig. 4d}), while depth-resolved calculations show continuous reorganization of the field along the helicoidal groove and a peak \(|E|^{2}\) enhancement approaching \(1.2 \times 10^{3}\) near the top interface (\textbf{Fig. 4e}). The corresponding momentum-space Stokes and polarization textures (\textbf{Fig. 4f,g}) provide the reciprocal-space counterpart of this localized response and show that high helicity persists over a finite momentum interval around the chiral qBIC.

\textbf{Figure S9} provides a microscopic check of the chiral behavior (\textbf{Supporting Information, Sec. S5}). At the chiral qBIC the derived S and P amplitudes projected in the far field are both finite and approximately balanced in quadrature, producing cancellation when combined onto one circular channel. The near-field calculation therefore microscopically recovers the chiral radiation conditions predicted by the model.

\subsection*{Target application: spin-momentum locking of WS\textsubscript{2} valley emission}

To convert the passive chiral radiation pattern into an active optical response, a monolayer WS\ensuremath{_2} flake is transferred onto the second 3D-NHbM, whose band manifold is shifted to overlap the A-exciton emission. The sample is excited non-resonantly with linearly polarized 488 nm light, well above the approximately 2.0 eV emission energy, and the resulting PL is analyzed in the Fourier plane in the RCP and LCP channels. The optical arrangement is summarized schematically in \textbf{Fig. S10}.

\textbf{Figure 5a} shows the measured helicity-resolved passive dispersion of the WS\ensuremath{_2}-matched metasurface, with the corresponding circular dissymmetry in \textbf{Fig. 5b}. Although its spectral position differs from the first device, the same complementary redistribution of RCP and LCP radiation is retained. The fitted four-wave dispersion is shown in \textbf{Fig. S11} and is used to quantify how the chiral branches overlap the finite spectral and momentum window sampled by the WS\ensuremath{_2} emitter. Three complementary quantities are introduced in \textbf{Supporting Information, Sec. S6}: the emission-weighted helicity purity \(P_{\chi}\), the chiral radiative efficiency \(\eta_{\chi}\), and the high-chirality phase-space coverage \(F_{ps}\). For branch \(n\),

\begin{equation}\label{main:eq18}
P_{\chi,n} = \frac{\int_{\mathcal{K}}^{}w_{X,n}(k)\,\gamma_{rad,n}(k)\left| S_{3,n}(k) \right|\, dk}{\int_{\mathcal{K}}^{}w_{X,n}(k)\,\gamma_{rad,n}(k)\, dk},
\end{equation}

\begin{equation}\label{main:eq19}
\eta_{\chi,n} = \frac{\int_{\mathcal{K}}^{}w_{X,n}(k)\,\gamma_{rad,n}(k)\left| S_{3,n}(k) \right|\, dk}{\int_{\mathcal{K}}^{}w_{X,n}(k)\left\lbrack \gamma_{rad,n}(k) + \gamma_{nr,n}(k) \right\rbrack\, dk},
\end{equation}

and

\begin{equation}\label{main:eq20}
F_{ps,n} = \frac{\int_{\mathcal{K}}^{}w_{X,n}(k)\,\gamma_{rad,n}(k)\Theta\left( \left| S_{3,n}(k) \right| - S_{th} \right)\, dk}{\int_{\mathcal{K}}^{}w_{X,n}(k)\,\gamma_{rad,n}(k)\, dk},\quad\quad S_{th} = 0.60.
\end{equation}

Here \(w_{X,n}(k) = W_{X}\left\lbrack E_{n}(k) \right\rbrack\ \)weights each branch by the WS\ensuremath{_2} emission spectrum centered at \(E_{0} = 2.010\)eV. These metrics distinguish three different design objectives: \(P_{\chi}\) measures the average circular purity of the radiatively emitted signal, \(\eta_{\chi}\) additionally penalizes non-radiative loss, and \(F_{ps}\) measures how broadly the condition \(\left| S_{3} \right| \geq 0.60\ \)persists over the emitter-weighted radiative phase space. For the fitted device, mode 4 maximizes \(\eta_{\chi}\), whereas mode 3 maximizes \(F_{ps}\). Thus, the branch providing the most efficient chiral extraction is not necessarily the branch providing the broadest high-helicity momentum coverage.

We next compare WS\ensuremath{_2} photoluminescence from the unpatterned Ag region with that from the WS\ensuremath{_2}/3D-NHbM hybrid. On the reference region, the two circularly polarized radiation channels exhibit nearly identical momentum distributions, whereas on the metasurface the emission develops pronounced helicity- and momentum-dependent features that follow the passive chiral photonic branches (\textbf{Fig. 5c,d}). The metasurface also enhances the peak PL intensity by approximately one order of magnitude relative to the reference region. Consistently, the corresponding circular dissymmetry reaches \(\mathcal{D} \approx 0.6\) within the resonant region (\textbf{Fig. 5f}). After spectral integration, the momentum-space emission retains a structured chiral isofrequency pattern (\textbf{Fig. 5g}), and the corresponding dissymmetry remains large over emission angles extending to at least \(\pm 30^{\circ}\ \)(\textbf{Fig. 5h}). The metasurface therefore transfers its reciprocal spin--momentum radiation texture to the angular distribution of the WS\ensuremath{_2} PL over a finite spectral and momentum domain.

The branch-resolved analysis in \textbf{Fig. S11} establishes a strategy for enhancing chiral light emission by maximizing the spectral overlap between the WS\ensuremath{_2} exciton and photonic bands exhibiting strong helicity-selective radiative coupling. Guided by this principle, we reduced the metasurface lattice pitch to blueshift the chiral photonic dispersion, bringing the upper quasi-BIC branch (mode 4) into resonance with the WS\ensuremath{_2} A-exciton. The helicity-resolved reflectance dispersions (\textbf{Fig. 6a}) confirm the redistribution of the chiral photonic branches relative to the exciton energy, with complementary RCP and LCP signatures at opposite in-plane momenta. The corresponding P-polarized reflectance (\textbf{Fig. 6b}) further resolves the underlying photonic dispersion, providing a polarization-independent reference for identifying the relevant resonant branches.

This spectral alignment reshapes the chiral-resolved emission of monolayer WS\ensuremath{_2}. The energy--momentum PL distributions (\textbf{Fig. 6a}, lower panels) exhibit strongly directional, helicity-dependent emission concentrated near the exciton resonance, with enhanced RCP and LCP radiation emerging at positive and negative momenta, respectively. The circular dissymmetry reaches values approaching its theoretical limits of \(\pm 2\) (\textbf{Fig. 6b}, lower panel), indicating nearly complete selectivity between the two circular radiation channels. Notably, this pronounced asymmetry emerges from the balance between the excitonic emission spectrum and the momentum-dependent radiative coupling of the chiral photonic modes. The spectrally integrated angular PL maps (\textbf{Fig. 6c}) reveal that this behavior extends well beyond individual resonances or isolated momentum points. Two principal contributions can be distinguished: the middle branch (mode 3), supporting helicity-selective emission over a broad angular region, and the upper branch (mode 4), producing pronounced chiral radiation features closer to normal emission. The RCP and LCP distributions exhibit complementary textures, in which extended regions of strong radiation in one circular channel coincide with suppression in the opposite channel. This correspondence is directly captured by the angular dissymmetry map (\textbf{Fig. 6d}), revealing large domains of opposite helicity throughout the accessible two-dimensional momentum space. These measurements demonstrate that spectral engineering of the chiral band structure enables selective access to extended regions of the radiative continuum, rather than relying on the response of a single-point chiral resonance.

To elucidate how this momentum-selective radiation couples to the excitonic degrees of freedom, we extended the four-wave Friedrich--Wintgen framework to a non-Hermitian six-state Hamiltonian incorporating the two time-reversed WS\ensuremath{_2} valley excitons (\textbf{Supporting Information, Sec. S7}). The model describes exciton--photon hybridization while retaining the complex, helicity-dependent radiation amplitudes responsible for the chiral response of the photonic bands. The calculated PL is reconstructed from the excitonic weights and radiative coupling of the hybrid eigenstates, thereby linking the measured emission directly to the underlying coupled-mode dispersion. As shown in \textbf{Fig. 6e}, the model reproduces the principal momentum-dependent features of the experimental RCP emission, including the pronounced intensity asymmetry and spectral redistribution around the exciton resonance, with an exciton--photon coupling parameter of 2\(g\)=18 meV (indicating a weak coupling regime, fit values in \textbf{Table S2}). The corresponding evolution of the theoretical PL with the adimensional chirality parameter \(\chi_{g}\) and exciton--photon coupling strength is further examined in \textbf{Fig. S12}, where the helicity-dependent emission asymmetry persists across different coupling conditions and a clearly resolved avoided crossing emerges for 2\(g\)=30 meV. These calculations establish how exciton--photon hybridization and chiral radiative outcoupling jointly determine the observable polariton emission. Finally, \textbf{Fig. S13} shows the enantiomer-dependent polarization textures of WS2 photoluminescence, experimentally measured on the opposite enantiomeric metasurfaces, revealing same structured polarization topological charge (+1) but opposite \emph{S}\textsubscript{3} texture.

The observed spin--momentum-locked PL does not by itself imply a steady-state K/K\ensuremath{\prime} population imbalance. Three quantities must be distinguished: the population feeding each valley-linked optical transition, its coupling to the local electromagnetic reservoir, and the branching of the resulting radiation into the detected far-field channel. In the weak-coupling regime, the detected PL can be written schematically as

\begin{equation}\label{main:eq21}
I_{\sigma}(k,\omega) = \eta_{\sigma}(k,\omega)\sum_{\nu = K,K'}^{}N_{\nu}\,\mathcal{F}_{\nu n}(k,\omega)\,\beta_{\sigma n}(k,\omega) + I_{\sigma}^{bg},
\end{equation}

with

\begin{equation}\label{main:eq22}
\beta_{\sigma n} = \frac{\kappa_{\sigma n}}{\kappa_{tot,n}},\quad\quad\kappa_{\sigma n} \propto \left| \mathbf{D}_{\sigma}\mathbf{\psi}_{n} \right|^{2}.
\end{equation}

Here \(N_{\nu}\) is the population feeding valley-linked transition \(\nu\), \(\mathcal{F}_{\nu n}\) describes mode feeding through the projected electromagnetic reservoir and emitter--mode overlap, \(\beta_{\sigma n}\) is the branching ratio into detected helicity \(\sigma\), and \(\eta_{\sigma}\ \)contains the collection and detector response. At a helicity-selective radiation zero, \(\mathbf{D}_{\sigma}\mathbf{\psi}_{n} \rightarrow 0\) and hence \(\beta_{\sigma n} \rightarrow 0\), even if the local field and projected LDOS remain finite or enhanced. A dark feature in helicity-resolved PL is therefore an extraction zero and not evidence for disappearance of the underlying local photonic state.

This conceptual separation is particularly important for WS\ensuremath{_2}, where transfer from bright to momentum-dark excitons can occur on tens-of-femtoseconds timescales and bright-valley depolarization can occur on sub-picosecond timescales under relevant conditions\textsuperscript{43--45}. The chiral photonic environment can modify radiative rates through a polarization-dependent LDOS and may therefore perturb the steady-state populations\textsuperscript{46} but a large far-field helicity contrast does not uniquely quantify a K/K\ensuremath{\prime} population imbalance. Related experiments have attributed room-temperature valley-selective emission in high-Q chiroptical cavities to a strongly modified chiroptical LDOS\textsuperscript{34}, while resonant plasmonic scattering can itself alter the polarization of valley-linked emission\textsuperscript{47}. Recent work has further emphasized the distinction between valley-dependent emission routing and ordinary photonic spin--momentum coupling\textsuperscript{48}. We therefore use ``valley-linked'' or ``valley-selective radiative channel'' to describe the optical functionality demonstrated here and reserve intrinsic valley imbalance for measurements that independently constrain the exciton populations.

Within this interpretation, the active functionality follows directly from the branch-resolved radiation map. Opposite photon helicities are preferentially extracted into opposite momentum regions of the reciprocal photonic dispersion. Because the K and K\ensuremath{\prime} optical transitions of WS\ensuremath{_2} couple to opposite circular dipoles, this photonic radiation manifold maps the valley-linked optical selection rules onto momentum-directed far-field emission under non-resonant room-temperature excitation. The resulting functionality differs from previously demonstrated enhancement or steering by superchiral plasmonic fields\textsuperscript{29--31}, achiral dielectric metasurfaces \textsuperscript{32}, BIC polarization singularities\textsuperscript{33} and high-Q chiral cavities or polaritonic systems\textsuperscript{34,35}. Here, indeed the complete chain is resolved from multimode dispersion, through the complex radiation operator and helicity-selective branch structure, to momentum-routed WS\ensuremath{_2} emission.

\section*{Discussion}\label{discussion}

We have established a symmetry-guided framework for engineering chiral radiation from parent BIC states, in which the position, helicity and radiative strength of the resulting qBICs follow from the momentum- and geometry-dependent laws governing their coupling to the radiation continuum. Central to this framework is the phase reversal across a simple radiation zero, which, under appropriate phase-compatibility and common-pole conditions, provides the basis for complementary circular radiation. The formulation identifies classes of symmetry-compatible geometric perturbations rather than individual optimized structures. In particular, the magnitude and orientation of the in-plane and out-of-plane asymmetries provide four degrees of freedom for controlling the separation, orientation and displacement of complementary C points in momentum space. This extends the engineering of intrinsic optical chirality at normal incidence to the more general problem of positioning helicity-selective radiation zeros throughout the accessible momentum plane.

An essential aspect of this strategy is the distinction between opening orthogonal radiation channels of an existing eigenmode and deliberately hybridizing initially polarization-separated resonances to establish the common-pole condition. Our three-dimensional silver nanohelix metasurface implements the latter route. Remarkably, the intrinsic chirality of the unit cell does not necessarily translate into maximal intrinsic chirality of the optical response at normal incidence. Instead, the helicoidal deformation hybridizes the photonic branches while retaining strongly suppressed P-polarized radiation at \(\Gamma\) for the relevant mode, enabling complementary helicity-selective radiation at finite reciprocal momenta. The four-wave Hamiltonian and complex radiation operator capture this behavior by distinguishing modal hybridization from coherent radiative interference. Full-wave RCWA simulations, complex-Jones analysis, angle-resolved spectroscopy and aperture SNOM provide complementary evidence supporting this interpretation.

The plasmonic implementation entails a deliberate trade-off. Although Ohmic absorption limits the attainable quality factor, metallic confinement concentrates the electromagnetic field near the metasurface, favoring its spatial overlap with a two-dimensional emitter. By spectrally aligning the engineered photonic branches with the A-exciton of monolayer WS\ensuremath{_2}, we transfer the passive helicity--momentum texture to room-temperature photoluminescence over extended angular regions, with local circular dissymmetry approaching the theoretical limit of 2. Such optical contrast reflects helicity- and momentum-selective radiative routing and does not, by itself, establish an imbalance in the excitonic valley populations. Combining the present strategy with independent electrical, magnetic, strain-induced or resonant optical control of valley populations could enable independent engineering of valley-state preparation and directional optical readout.

More broadly, our results establish the eigenfrequency dispersion and the radiation continuum as two coupled but distinct degrees of freedom in the design of open photonic systems. While the Hamiltonian determines the available eigenstates and their spectral distribution, the radiation operator determines their accessibility, linewidth and polarization character. Engineering both aspects simultaneously extends the functionality of chiral qBICs beyond isolated resonances, providing control over the extent of useful chiral radiation across energy--momentum space. This perspective opens opportunities for designing chiral light sources, directional quantum emitters and valley-photonic interfaces in which helicity purity, radiative efficiency and momentum-space coverage can be jointly optimized.

\section*{Methods}

\subsection*{Metasurface fabrication}

The metasurface was fabricated on a glass substrate coated with 100 nm of Ag, using a dual-beam focused ion beam/scanning electron microscope (FIB/SEM), specifically the Carl Zeiss Auriga Crossbeam system. The right-handed unit cell comprises a hollow nanohelical aperture with an external diameter of approximately 300 nm, a vertical pitch of 100 nm, a central pillar/aperture diameter of approximately 90 nm, and a lattice period of 520 nm. The helical cavity is formed by an arc-shaped through-aperture continuously connected to a depth-graded groove. Grayscale FIB milling was used to vary the Ga\ensuremath{^{+}} dose along the trajectory, thereby controlling the local etch depth from the surface to complete penetration of the film. The structures were milled using an ion beam energy of 30 kV and an ion beam current of 1 pA. The ion dose was varied between 300 and 2500 \ensuremath{\mu}C/cm\ensuremath{^2}, accounting for proximity effects during the patterning process. The patterning was performed over a 100 \ensuremath{\mu}m \ensuremath{\times} 100 \ensuremath{\mu}m write field. To compensate proximity and redeposition effects, the helical loop was divided into four sectors with progressively adjusted dose. SEM and AFM were used to verify the lateral pattern and the depth-dependent chiral morphology.

\subsection*{Optical simulations and radiation-channel analysis}

Rigorous coupled-wave analysis (RCWA) retained the complex, frequency-dependent permittivity of silver, including Ohmic loss. The three-dimensional helicoidal aperture in silver was discretized into depth slices using a custom MATLAB geometry-generation routine and solved with Ansys Lumerical RCWA (2024). A custom RCWA solver based on MATLAB was developed to investigate symmetry-derived BIC-based laws of radiation. Complex S/P reflection and transmission Jones matrices were converted to RCP/LCP channels using a consistent propagation-direction convention. The four-wave Hermitian Hamiltonian was fitted to the observed real-frequency dispersion, and tracked eigenvectors were projected through the complex radiation operator. Field-intensity maps, optical chirality and depth-resolved vector fields were evaluated from the full-wave solution (Supporting Information).

\subsection*{Angle- and polarization-resolved reflectance}

Broadband reflectance was measured using Fourier-plane imaging and analyzed in RCP and LCP channels with a quarter-wave plate and linear polarizer. Momentum calibration and polarization conventions were matched to the numerical calculations.

Angle--energy maps were converted to in-plane wavevector using the calibrated optical geometry. Passive helicity-resolved maps were used to identify the dispersive branches and the momentum dependence of helicity-selective reflectance minima.

\subsection*{Aperture near-field optical microscopy}

Near-field measurements were performed in contact mode with a silver-coated aperture probe of approximately 90-nm aperture diameter. The metasurface was locally excited from the superstrate side at 532 nm, and transmitted light was collected through the sample with a 60\ensuremath{\times} Nikon objective in an inverted-microscope geometry. RCP/LCP analyzers were placed in the detection path before a photon-counting module. Maps were acquired over a 4 \ensuremath{\times} 4 \ensuremath{\mu}m\ensuremath{^2} area at 512 \ensuremath{\times} 512 pixels with an integration time of 0.1 s per pixel. RCP and LCP maps were displayed using a common normalization to preserve the measured helicity contrast. Because the aperture is a localized source and the objective integrates a finite momentum range, the maps were interpreted as local excitation--transmission transfer functions rather than single-k near-field intensities.

\subsection*{WS\textsubscript{2} integration and momentum-resolved photoluminescence}

Monolayer WS\ensuremath{_2} was mechanically exfoliated from bulk crystals (HQ Graphene) using Nitto SPV 224 tape, transferred onto a viscoelastic stamp (Gel-Pak Gelfilm) and dry-transferred onto the patterned Ag metasurface. The device was non-resonantly excited with linearly polarized 488-nm light. Photoluminescence was collected in reflection through a 100\ensuremath{\times}, NA = 0.9 objective, with an excitation spot of approximately 20 \ensuremath{\mu}m and a nominal pump power of approximately 1 \ensuremath{\mu}W. A Fourier-plane imaging spectrometer with a cooled CCD recorded the energy--momentum distribution. Right- and left-circularly polarized emission was analyzed using a quarter-wave plate and linear polarizer. Patterned and unpatterned Ag-supported regions were measured under matched acquisition conditions. Circular dissymmetry was calculated from the two helicity-resolved intensities according to the stated detection convention.

\section*{Supporting Information}

The Supporting Information includes the derivation of the four-wave Hamiltonian and complex polarization-resolved radiation operator; reciprocity and helicity conventions; multipolar interpretation and Friedrich--Wintgen interference; symmetry-derived radiation laws and their application to the Chen-type benchmark; single-branch and multimode hybridization strategies; synthetic-momentum formalism and vectorial inverse design of C-point positions; generalization to other point-group symmetries; Hamiltonian fitting and RCWA validation; complex-Jones analysis, pole-residue interpretation and mode-resolved radiation diagnostics; polarization-resolved dispersions and near-field calculations; optical characterization setup; branch-resolved helicity purity, radiative efficiency and momentum-space coverage; valley-selective emission theory and population considerations; non-Hermitian exciton--photon modeling of WS\ensuremath{_2} photoluminescence, including fitting parameters and parametric simulations; and enantiomer-dependent emission polarization maps.

\section*{Acknowledgements}

The authors acknowledge financial support under the National Recovery and Resilience Plan (NRRP), Mission 4, Component 2, Investment 1.1, Call for tender No. 1409 published on 14.9.2022 by the Italian Ministry of University and Research (MUR), funded by the European Union -- NextGenerationEU-- Project Title Chiral Bound States IN the Continuum by Shallow 3D Plasmonic SPIRal MEtacrystal (INSPIRE) -- CUP B53D23024270001 -- Grant Assignment Decree No. 1380 adopted on 01/09/2023 by the Italian Ministry of University and Research (MUR). The work was supported by the Italian Ministry of Research (MUR) in the framework of the National Recovery and Resilience Plan (NRRP), ``NFFA-DI'' Grant (CUP B53C22004310006), ``I-PHOQS'' Grant (CUP B53C22001750006) and under the complementary actions to the NRRP, ``Fit4MedRob'' Grant (PNC0000007, CUP B53C22006960001), funded by the European Union -- NextGenerationEU. The work was also partly supported by the Italian Ministry of Health, FSC 2014-2020 (CUP F83C22001560003).

\section*{Author contributions}

M.E. conceived the idea of experimentally implementing metasurfaces based on three-dimensional helicoidal apertures. G.Z. conceived and formulated the symmetry-derived laws governing chiral radiation from BICs. G.B. fabricated the samples in collaboration with D.M.T., under the supervision of M.E. G.B. and L.P. performed the experimental measurements. I.T. and M.C. carried out material deposition. G.Z. developed the custom RCWA code in MATLAB, the analytical model of optical chirality and validated the model against full-wave RCWA calculations. S.B. and G.Z. performed the numerical simulations. G.B., G.Z. and M.E. analysed the results and wrote the manuscript, with contributions from all authors. All authors discussed the results and contributed to their interpretation. G.Z. and M.E. jointly supervised the research.

\section*{Data availability}

The data used in this study are presented in the main paper and Supporting Information. Further data and information supporting the findings can be requested from the corresponding authors.

\section*{Code availability}

Custom MATLAB routines were used for spectral fitting, numerical diagonalization of the non-Hermitian Hamiltonian and comparison with experimental data. A custom implementation of RCWA was developed for specific numerical investigations. The underlying theoretical model is fully described in the manuscript and Supporting Information and can be reproduced without dedicated software. The MATLAB codes are available from the corresponding author upon reasonable request.

\section*{Additional information}

\textbf{Supplementary information} The online version contains supplementary material available at {[}{]}.

\textbf{Correspondence and requests for materials} should be addressed to Gianluigi Zito and Marco Esposito.

\clearpage
\begin{figure}[p]
\centering
\includegraphics[width=\linewidth,height=.74\textheight,keepaspectratio]{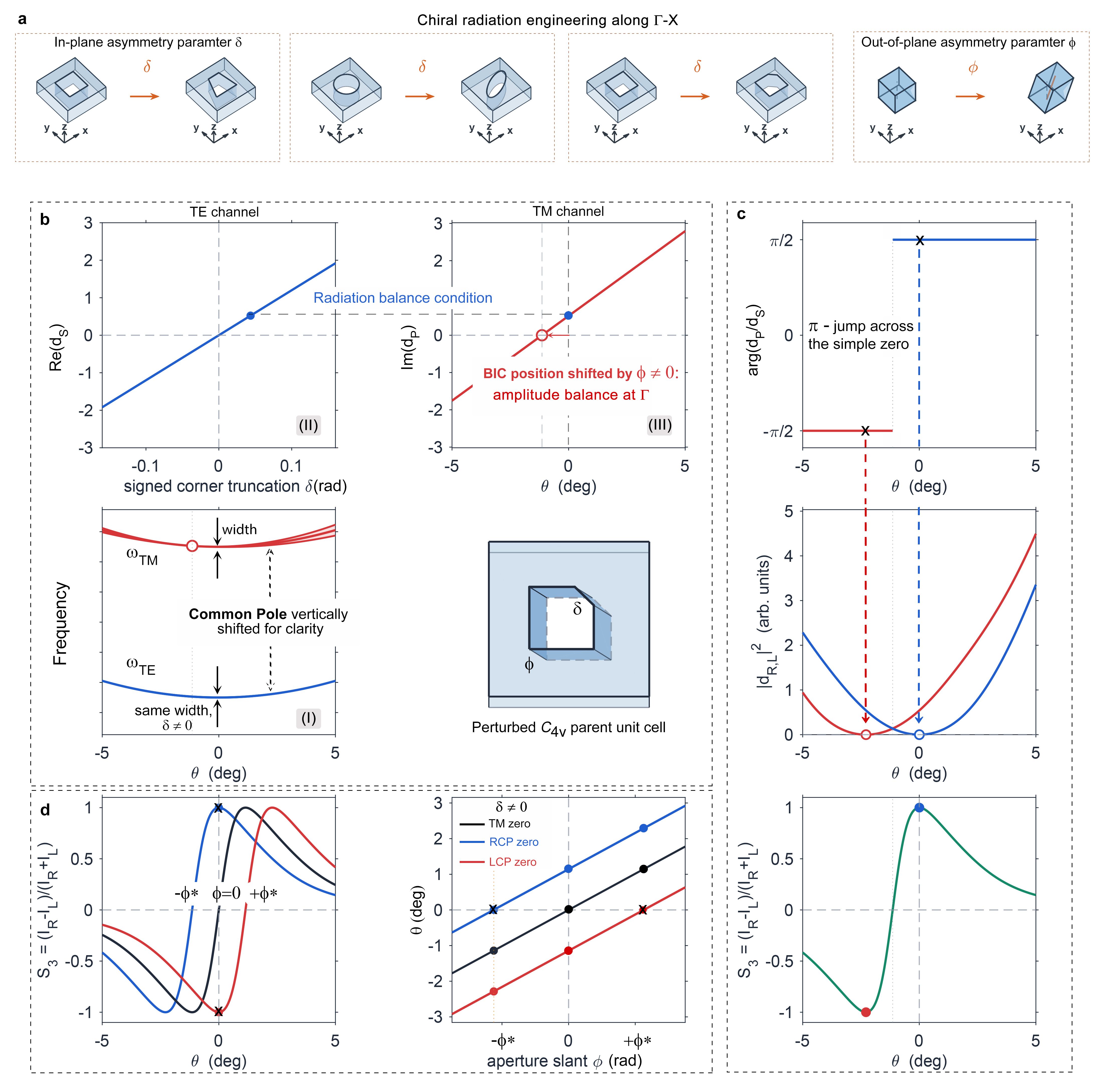}
\caption{\textbf{Symmetry-guided engineering of helicity-selective radiation. a}, Independent in-plane (\ensuremath{\delta}) and out-of-plane (\ensuremath{\varphi}) deformations of a square-lattice parent unit cell. \textbf{b}, Along \ensuremath{\Gamma}--X, the selected C\textsubscript{4v} -- B\textsubscript{1} parent mode has a P-polarized simple radiation zero, displaced by \ensuremath{\varphi}, while \ensuremath{\delta} opens the S channel. The two outgoing components must belong to a common complex resonance pole; the band offset in the schematic is for visual clarity only. \textbf{c}, Crossing the zero reverses the P-radiation phase by \ensuremath{\pi}. When the complex channel coefficients provide quadrature, equal S/P amplitudes suppress opposite circular radiation channels on the two sides, with opposite \emph{S}\textsubscript{3}. \textbf{d}, Independently, varying \ensuremath{\delta} and \ensuremath{\varphi} controls the separation and displacement of the helicity-selective points. These are local radiation laws for the specified parent representation, other symmetry groups and irreducible representations have distinct laws.}\label{main:fig1}
\end{figure}

\clearpage
\begin{figure}[p]
\centering
\includegraphics[width=\linewidth,height=.74\textheight,keepaspectratio]{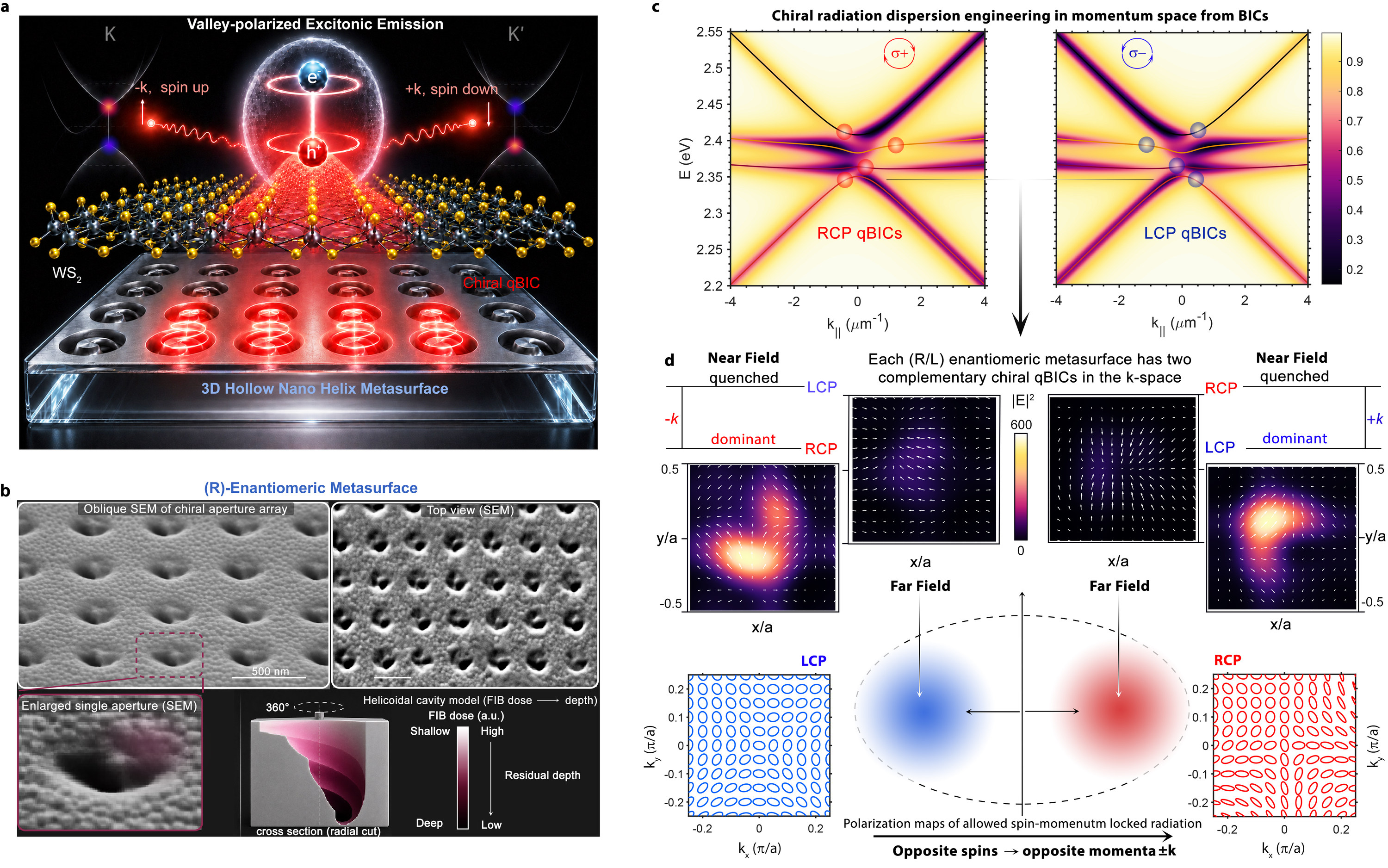}
\caption{\textbf{Three-dimensional nanohelical silver metasurface and WS\ensuremath{_2}-emission concept.} \textbf{a}, Conceptual integration of monolayer WS\ensuremath{_2} with the helicoidal silver metasurface: the K and K\ensuremath{\prime} optical transitions couple to opposite circular polarizations, while the metasurface provides momentum-selective outcoupling. \textbf{b}, SEM views of the fabricated right-handed apertures and the depth-dependent geometric model. \textbf{c}, Calculated RCP/LCP dispersions for the coupled photonic branches, illustrating complementary helicity-selective radiation from the same hybridized modal manifold. \textbf{d}, Complementary near-field and reciprocal-momentum descriptions of opposite-helicity radiation at reciprocal momenta.}\label{main:fig2}
\end{figure}

\clearpage
\begin{figure}[p]
\centering
\includegraphics[width=\linewidth,height=.74\textheight,keepaspectratio]{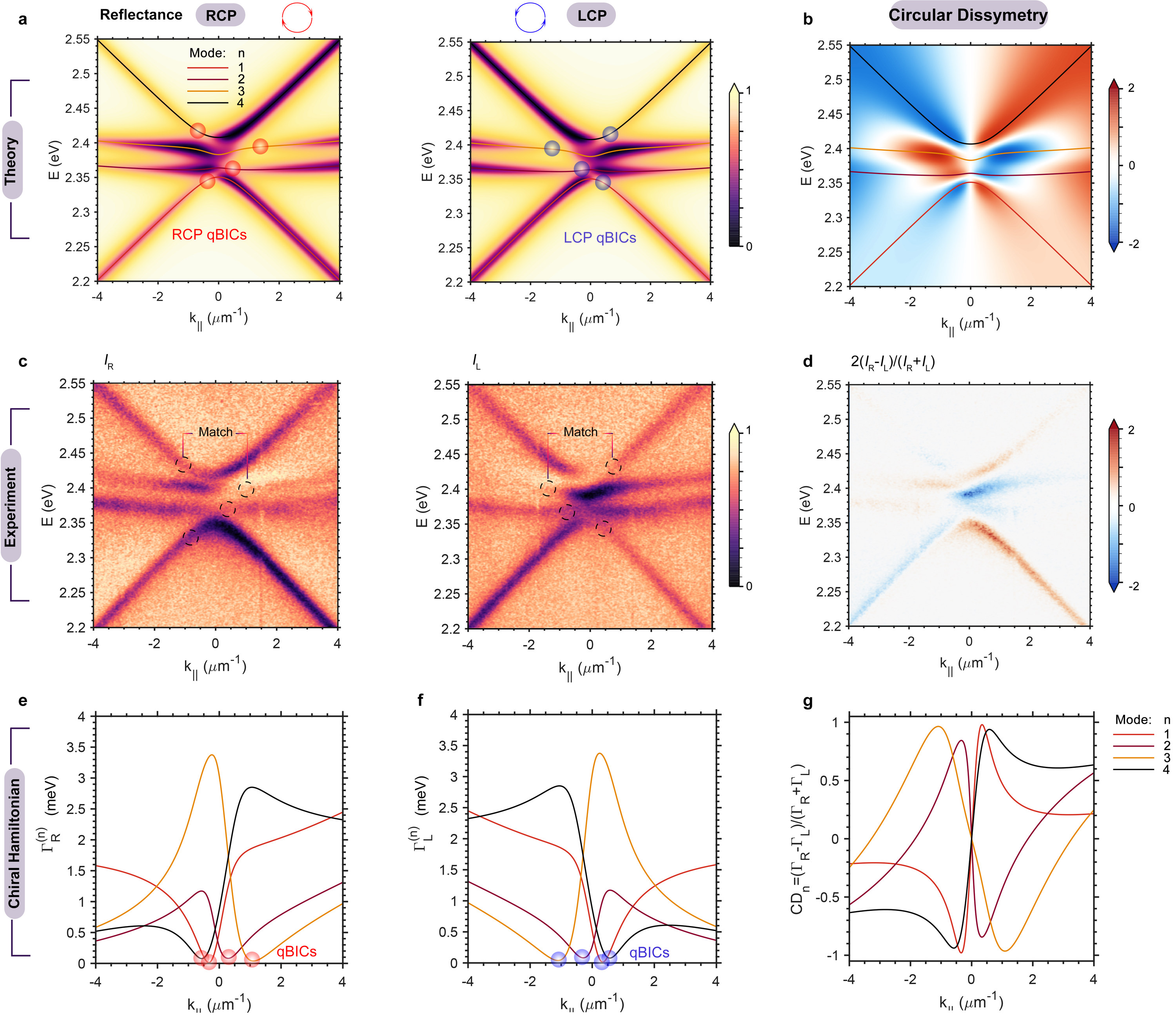}
\caption{\textbf{Momentum-resolved validation of the multimode chiral radiation operator.} \textbf{a}, Calculated RCP- and LCP-resolved reflectance maps with the four tracked dispersive branches. \textbf{b,} Corresponding circular dissymmetry. \textbf{c,} Measured RCP/LCP angle-resolved reflectance. \textbf{d,} Experimental dissymmetry, showing complementary circularly dark features at reciprocal momenta. \textbf{e,f} Branch-resolved helicity-dependent linewidths from the four-wave radiation model. \textbf{g}, Resulting chiral dissymmetry. The labels indicate the radiation-channel zeros.}\label{main:fig3}
\end{figure}

\clearpage
\begin{figure}[p]
\centering
\includegraphics[width=\linewidth,height=.74\textheight,keepaspectratio]{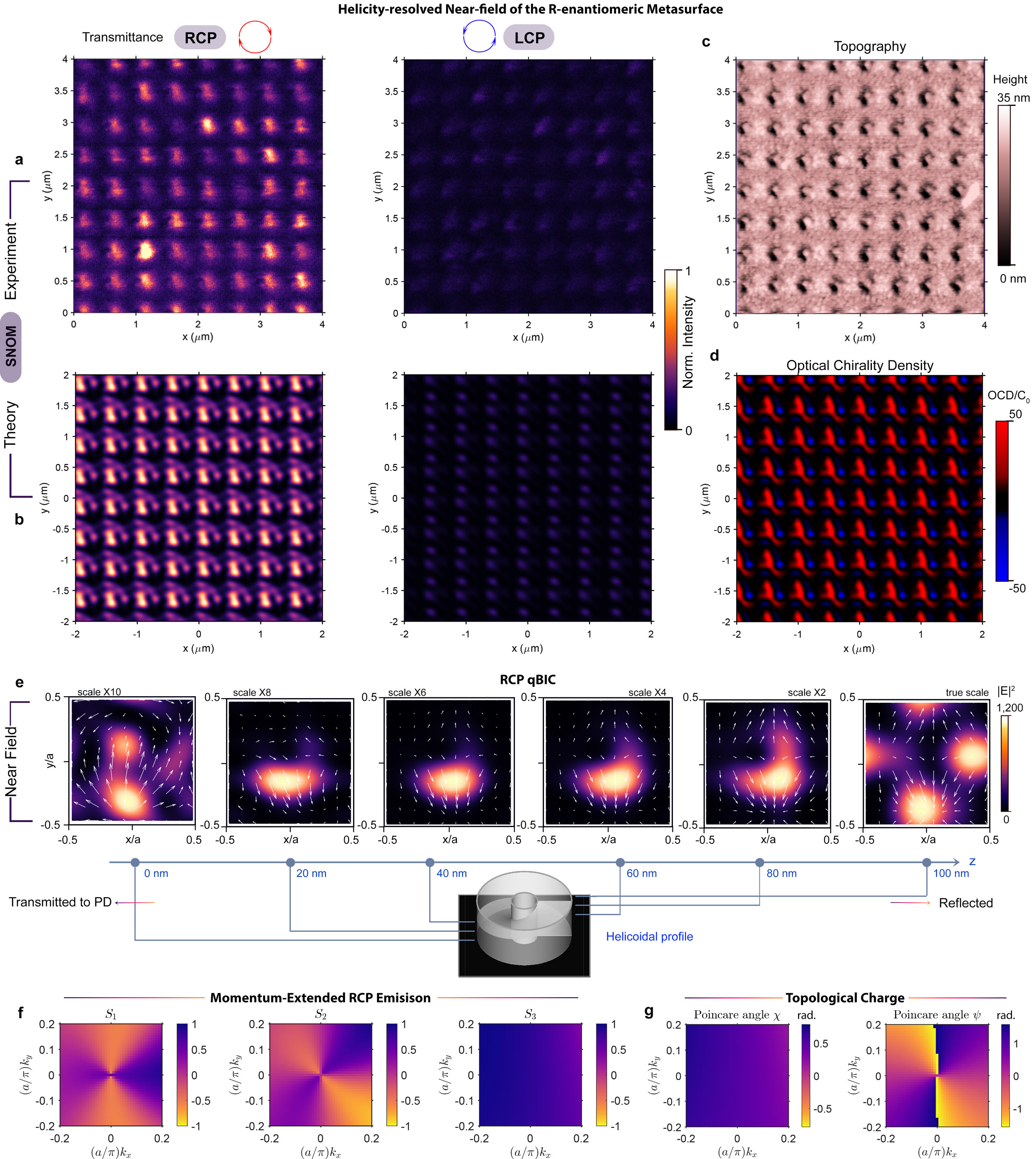}
\caption{\textbf{Helicity-resolved aperture near-field response of the right-handed enantiomer. a,} Measured transmitted near-field maps analyzed in RCP and LCP output channels and corresponding full-wave maps in \textbf{b}. The RCP-filtered response is approximately tenfold stronger under the selected resonant condition. \textbf{c,} Simultaneous topography and calculated optical-chirality density at the surface in \textbf{d}. \textbf{e,} Calculated field intensity and in-plane vector texture at successive depths of the helicoidal aperture; the rightmost map is shown on the true simulation scale and reaches a peak \textbar E\textbar\ensuremath{^2} enhancement approaching 1.2\ensuremath{\times}10\ensuremath{^3}. \textbf{f, g} Momentum-space Stokes and Poincaré-angle textures, showing that the helicity preference is extended over finite momentum rather than confined to a single point. The SNOM signal is interpreted as a localized excitation--transmission response integrated over the collection NA.}\label{main:fig4}
\end{figure}

\clearpage
\begin{figure}[p]
\centering
\includegraphics[width=\linewidth,height=.74\textheight,keepaspectratio]{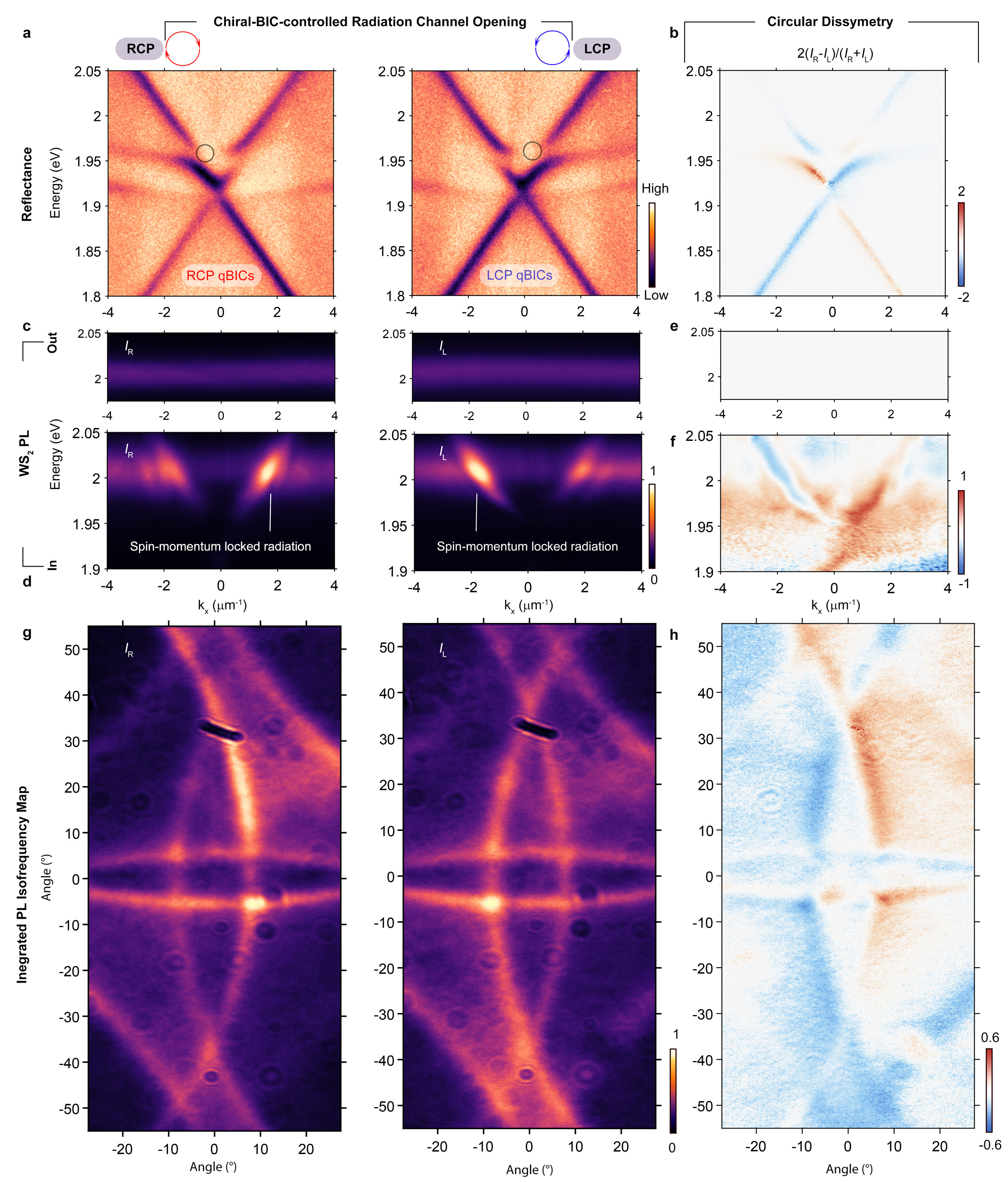}
\caption{\textbf{Passive helicity-resolved radiation and valley-linked WS\ensuremath{_2} photoluminescence.} \textbf{a,b}, RCP/LCP angle-resolved reflectance and corresponding circular dissymmetry from the WS\ensuremath{_2}-matched nanohelical metasurface. \textbf{c,d}, Helicity-resolved WS\ensuremath{_2} photoluminescence outside the patterned region (c) and on the metasurface (d): the patterned region develops complementary finite-momentum features that follow the passive photonic manifold\textbf{. e,f}, Reference (e) and metasurface (f) PL circular-dissymmetry panels. \textbf{g,h}, Spectrally integrated angular PL maps and the corresponding circular-dissymmetry texture. Strong far-field circular contrast is interpreted as helicity-selective radiative routing.}\label{main:fig5}
\end{figure}

\clearpage
\begin{figure}[p]
\centering
\includegraphics[width=\linewidth,height=.74\textheight,keepaspectratio]{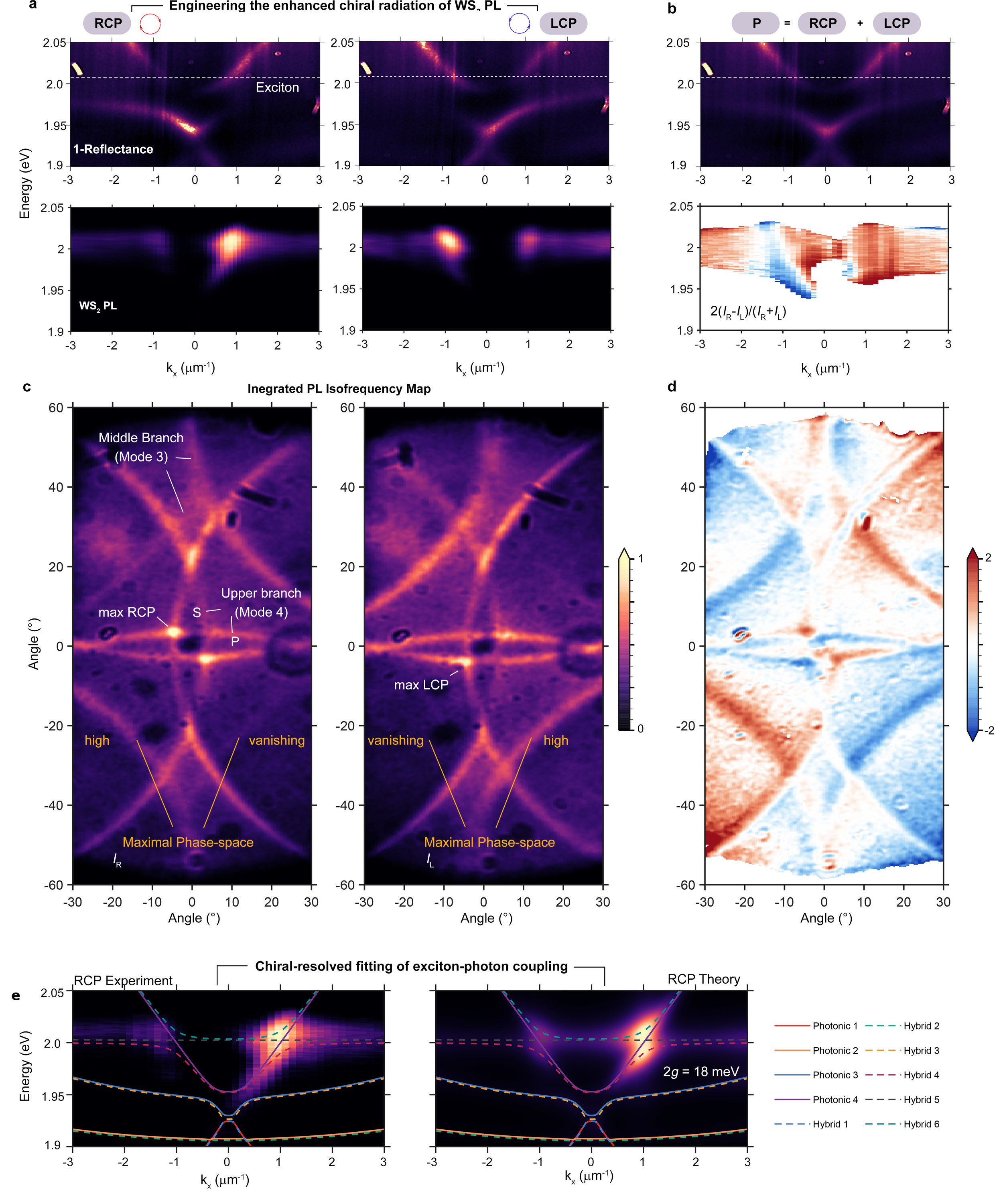}
\caption{\textbf{Spectral engineering of momentum-locked WS\ensuremath{_2} emission.} \textbf{a}, RCP/LCP reflectance (top) and PL (bottom) after alignment with the A-exciton. \textbf{b}, P-polarized reflectance and PL circular dissymmetry. \textbf{c,d}, Integrated RCP/LCP angular PL and corresponding dissymmetry, revealing extended domains associated with the middle and upper bands. \textbf{e}, Measured and simulated RCP PL using a six-state exciton--photon model (2\emph{g} = 18 meV); solid and dashed lines denote bare and hybrid branches.}\label{main:fig6}
\end{figure}

\clearpage
\setcounter{figure}{0}
\setcounter{table}{0}
\setcounter{equation}{0}
\renewcommand{\theHfigure}{supp.\arabic{figure}}
\renewcommand{\theHtable}{supp.\arabic{table}}
\renewcommand{\theHsection}{supp.\arabic{section}}
\renewcommand{\theHequation}{supp.\arabic{section}.\arabic{equation}}
\renewcommand{\thesection}{S\arabic{section}}
\renewcommand{\thesubsection}{S\arabic{section}.\arabic{subsection}}
\makeatletter
\renewcommand\section{\@startsection{section}{1}{\z@}{-2.7ex plus -.7ex minus -.2ex}{1.2ex plus .2ex}{\normalfont\large\bfseries}}
\renewcommand\subsection{\@startsection{subsection}{2}{\z@}{-2.1ex plus -.5ex minus -.2ex}{.8ex plus .2ex}{\normalfont\normalsize\bfseries}}
\patchcmd{\l@section}{\setlength\@tempdima{1.5em}}{\setlength\@tempdima{2.25em}}{}{}
\renewcommand*\l@subsection{\@dottedtocline{2}{2.25em}{3.2em}}
\makeatother
\renewcommand{\thefigure}{S\arabic{figure}}
\renewcommand{\thetable}{S\arabic{table}}
\numberwithin{equation}{section}
\setcounter{tocdepth}{2}

\pdfbookmark[0]{Supporting Information}{support}
\begin{center}
{\Large Supporting Information\par}
\medskip
{\large\bfseries Maximal Chiral Radiation Engineering with Bound States in the Continuum and Momentum-Locked Valley Emission\par}
\medskip
Gianluca Balestra$^{1}$, Sergio Balestrieri$^{2}$, Laura Polimeno$^{1}$,\\
David Maria Tobaldi$^{1}$, Iolena Tarantini$^{3}$, Massimo Cuscun\`a$^{1}$,\\
Gianluigi Zito$^{2,*}$, Marco Esposito$^{1,*}$
\end{center}
\begin{center}
\small
$^{1}$ Institute of Nanotechnology (NANOTEC), National Research Council of Italy (CNR),
Via Monteroni, 73100 Lecce, Italy\\
$^{2}$ Institute of Applied Sciences and Intelligent Systems ``E. Caianiello'' (ISASI),
National Research Council of Italy (CNR), Via Pietro Castellino 111, 80131 Naples, Italy\\
$^{3}$ Department of Experimental Medicine, University of Salento, 73100 Lecce, Italy\\
$^{*}$ Corresponding authors: gianluigi.zito@na.isasi.cnr.it; marco.esposito@cnr.it
\end{center}
\tableofcontents
\clearpage

\section{Four-wave model}
\label{sec:theory}

\subsection{Definition}

The four-wave Hamiltonian determines the hybrid dispersion; its radiation operator maps each eigenstate onto the open polarization channels. We use $d_{\mu,\eta;j}$ for elementary couplings, $a_{S,n}^{\eta},a_{P,n}^{\eta}$ for total modal amplitudes and $a,b,c$ for the complex symmetry-law coefficients. A helicity-selective radiation zero in output port $\eta$ is defined by

\begin{equation}
\mathbf D_{\sigma,\eta}(k_{\sigma})\boldsymbol\psi_n(k_{\sigma})=0,
\qquad
\mathbf D_{\bar\sigma,\eta}(k_{\sigma})\boldsymbol\psi_n(k_{\sigma})\neq 0,
\label{eq:chiralBIC}
\end{equation}
Here $\eta=t,b$ denotes the output port and $\sigma,\bar\sigma$ the two opposite helicities. The other radiation channels and Ohmic loss need not vanish. The common complex pole of each eigenmode is distinguished from the real eigenfrequency of the Hermitian backbone.

\begin{table}[!tp]
\centering
\caption{Core notation used in the Supporting Information.}
\label{tab:notation}
\small
\begin{tabularx}{\linewidth}{>{\raggedright\arraybackslash}p{0.22\linewidth}X}
\toprule
Symbol & Meaning \\
\midrule
$\HH(k)$ & Hermitian four-wave Hamiltonian describing the real-frequency hybrid dispersion. \\
$\boldsymbol\psi_n(k)$ & Four-component eigenvector of branch $n$ in the basis $\{|D_+\rangle,|Q_1\rangle,|D_-\rangle,|Q_2\rangle\}$. \\
$\omega_n^{(H)},\widetilde\omega_n$ & Respectively, the Hermitian backbone eigenfrequency and the complex open-system eigenfrequency (scattering pole). \\
$\omega_n,\gamma_n$ & Pole resonance frequency and full decay-rate linewidth: $\widetilde\omega_n=\omega_n-\ii\gamma_n/2$. \\
$\widetilde E_n,\lambda_n$ & Energy-unit scattering pole ($\hbar\widetilde\omega_n$) and complex eigenenergy of the six-state exciton--photon Hamiltonian, respectively. \\
$v_g,U,C,V,\alpha_1,\alpha_2$ & Hamiltonian parameters defined in the main manuscript: linear-wave slope, linear-wave coupling, linear--quadratic hybridization, $Q_2$ coupling, and the two quadratic curvatures. \\
$\mathbf D(k)$ & Complex radiation operator mapping the four-wave resonant subspace onto the open polarization channels. \\
$\mathbf D_{s,\eta},\mathbf D_{p,\eta}$ & $S/P$ rows of $\mathbf D$ for output port $\eta=t,b$. \\
$d_{\mu,\eta;j}$ & Elementary radiation coupling of internal component $j$ into channel $\mu$ and port $\eta$; not the emitted amplitude of a full eigenmode. \\
$a_{S,n}^{\eta},a_{P,n}^{\eta}$ & Complex linear-polarization amplitudes radiated by eigenstate $n$ into port $\eta$. \\
$a_{R,n}^{\eta},a_{L,n}^{\eta}$ & Corresponding local circular-polarization amplitudes. \\
$S_3,B_{SP},\Delta\phi_{SP}$ & Helicity Stokes parameter, $S/P$ amplitude-balance parameter, and relative $S/P$ phase. \\
$\zeta_L,\zeta_R$ & Fractional residual intensity in the nominally cancelled circular channel. \\
$\Grad,\Gnr$ & Radiative and non-radiative linewidth matrices. Scalar modal linewidths use lowercase $\gamma$. \\
\bottomrule
\end{tabularx}
\end{table}

With fields proportional to $\exp(-\ii\omega t)$, the source-free electric field of the periodic structure satisfies
\begin{equation}
\left[
(\nabla+\ii k\hat{\mathbf x})\times\mu_0^{-1}(\nabla+\ii k\hat{\mathbf x})\times
-\omega^2\varepsilon_0\varepsilon_r(\mathbf r,\omega)
\right]\mathbf E=0.
\label{eq:maxwell}
\end{equation}
For dispersive materials this is a nonlinear non-Hermitian eigenproblem. RCWA solves the driven real-frequency problem. We use a local resonant projection of the Maxwell problem~\cite{Sauvan2013,Kristensen2014}.

A Feshbach/quasi normal mode partition separates a finite resonant subspace $\mathcal Q$ from the radiation continuum $\mathcal P$,
\begin{equation}
\mathcal H=\mathcal Q\oplus\mathcal P.
\end{equation}
In the spectral range of interest the resonant subspace is truncated to
\begin{equation}
\begin{gathered}
\mathcal Q=
\operatorname{span}
\{\lvert D_+\rangle,\lvert Q_1\rangle,\lvert D_-\rangle,\lvert Q_2\rangle\},
\\
\boldsymbol\psi_n(k)=
\begin{pmatrix}
c_{1n}&c_{2n}&c_{3n}&c_{4n}
\end{pmatrix}^{T}.
\end{gathered}
\label{eq:basis}
\end{equation}
The $D_{\pm}$ components are counter-propagating approximately linear waves, whereas $Q_1$ and $Q_2$ are approximately quadratic waves that generate the observed avoided crossings and weakly dispersive response.
Along the measured $\Gamma$--X cut, the Hermitian backbone is
{\setlength{\arraycolsep}{1.65pt}
\begin{equation}
\boxed{
\begin{gathered}
\HH(k)=
\begin{pmatrix}
\omega_1+v_g k & C & U & -V\\
C & \omega_2+\alpha_1 k^2 & -C & 0\\
U & -C & \omega_1-v_g k & V\\
-V & 0 & V & \omega_3+\alpha_2 k^2
\end{pmatrix},
\\
\HH(k)\boldsymbol\psi_n(k)=\omega_n^{(H)}(k)\boldsymbol\psi_n(k).
\end{gathered}
}
\label{eq:HH}
\end{equation}
}
Here $v_g$ is the magnitude of the opposite slopes of the linear pair, $U$ opens their gap, $C$ hybridizes the linear pair with $Q_1$, $V$ couples $Q_2$ to the counter-propagating pair with opposite signs, and $\alpha_1$ and $\alpha_2$ set the curvatures of the two quadratic waves. No helicity-dependent momentum offset is introduced in \cref{eq:HH}. For a reciprocal nonmagnetic structure, the complete eigenfrequency spectrum satisfies
\begin{equation}
\operatorname{spec}\HH(k)=\operatorname{spec}\HH(-k),
\label{eq:reciprocal_spectrum}
\end{equation}
although the modal composition of an individual tracked branch can vary strongly with the sign of $k$. In the three-dimensional helicoidal structure, this spectral relation follows from reciprocity rather than from an in-plane mirror operation.

A signed local structural coordinate $\chi_g$, odd under enantiomer reversal, can be defined for a depth-dependent aperture trajectory $\boldsymbol\rho(z)=[x(z),y(z)]^T$ as

\begin{equation}
\chi_g=
\frac{1}{L_\chi^2}
\int_0^t
\left[
\boldsymbol\rho(z)\times
\frac{d\boldsymbol\rho(z)}{dz}
\right]\cdot\hat{\mathbf z}\,dz.
\label{eq:chi_g}
\end{equation}
For an ideal helix of radius $R$ and angular span $\Delta\theta$, $\chi_g=R^2\Delta\theta/L_\chi^2$, with $L_\chi$ a reference length. This is a local coordinate rather than a universal chirality measure.

The relative permittivity can then be expanded locally as
\begin{equation}
\varepsilon_r(\mathbf r,\omega;\chi_g)
=
\varepsilon_r^{(0)}(\mathbf r,\omega)
+
\chi_g\,\varepsilon_r^{(1)}(\mathbf r,\omega)
+
O(\chi_g^2),
\label{eq:epsilon_chi}
\end{equation}
The first-order permittivity correction is odd under the mirror exchanging enantiomers and modifies both the eigenfields and their radiation overlaps.

\subsection{Radiation operator}

The radiation operator is
\begin{equation}
\boxed{
\mathbf a=\mathbf D\boldsymbol\psi,
\qquad
\mathbf D(k)=
\begin{pmatrix}
\mathbf D_{s,t}(k)\\
\mathbf D_{p,t}(k)\\
\mathbf D_{s,b}(k)\\
\mathbf D_{p,b}(k)
\end{pmatrix}.
}
\label{eq:D}
\end{equation}
For a selected output port $\eta\in\{t,b\}$ and eigenstate $n$,
\begin{equation}
\mathbf a_n^{\eta}(k)=
\begin{pmatrix}
a_{S,n}^{\eta}\\
a_{P,n}^{\eta}
\end{pmatrix}
=
\begin{pmatrix}
\mathbf D_{s,\eta}(k)\\
\mathbf D_{p,\eta}(k)
\end{pmatrix}
\boldsymbol\psi_n(k),
\label{eq:asp}
\end{equation}
so that
\begin{equation}
a_{\mu,n}^{\eta}(k)
=
\sum_{j=1}^{4}
d_{\mu,\eta;j}(k)c_{jn}(k),
\qquad
\mu\in\{S,P\}.
\label{eq:sum}
\end{equation}
Each observed radiation amplitude is therefore a coherent sum of four internal leakage pathways.

Microscopically, a continuum-coupling coefficient can be written schematically as a field overlap,
\begin{equation}
d_{\mu,\eta;j}(k,\chi_g)
=
\mathcal N_{\mu,\eta;j}
\int_{V_{\rm cell}}
\mathbf E_{\mu,\eta;{\rm out}}^*
\cdot
\Delta\varepsilon_r(\mathbf r,\chi_g)
\mathbf E_j\,d^3r,
\label{eq:d_overlap}
\end{equation}
The normalization factor $\mathcal N_{\mu,\eta;j}$ depends on the QNM/channel convention. For dispersive normalization, see Refs.~\cite{Sauvan2013,Kristensen2014}. Hence

\begin{equation}
\mathbf D(k,\chi_g)
=
\mathbf D^{(0)}(k)
+
\chi_g\mathbf D^{(1)}(k)
+
O(\chi_g^2).
\label{eq:Dchi}
\end{equation}
Write each matrix element as
\begin{equation}
d_{\mu,\eta;j}
=
\sqrt{\gamma_{\mu,\eta;j}}\,
\exp[\ii\Phi_{\mu,\eta;j}].
\label{eq:d_amp_phase}
\end{equation}
Both amplitude and phase depend on the geometry. A local helicity-dependent parametrization is

\begin{equation}
\begin{aligned}
d_{\sigma,\eta;j}(k,\chi_g)
&=g_{\eta j}(k)\left[1+\chi_g u_{\eta j}(k)\right.\\
&\quad\left.+s_\sigma\chi_g v_{\eta j}(k)\right]+O(\chi_g^2),\\
&\quad s_R=+1,\quad s_L=-1,
\end{aligned}
\label{eq:d_uv}
\end{equation}
The real and imaginary parts of $u$ and $v$ change amplitude and phase; an allowed contribution odd under helicity, enantiomer and momentum reversal is proportional to $s_\sigma\chi_g k$.

For a linear passive nonmagnetic structure, Lorentz reciprocity constrains the complete scattering matrix in a power-normalized reciprocal channel basis as
\begin{equation}
\mathbf S(k)
=
\mathbf\Pi\,
\mathbf S^{T}(-k)\,
\mathbf\Pi^{-1},
\label{eq:Sreciprocity}
\end{equation}
where $\mathbf\Pi$ implements reversal of the physical ports and the associated local polarization convention. Reciprocity does not imply top--bottom mirror equivalence for the three-dimensional helicoidal structure, so the four rows in \cref{eq:D} are retained independently.
For either physical output port, the local circular basis is
\begin{equation}
a_R=\frac{a_S-\ii a_P}{\sqrt2},
\qquad
a_L=\frac{a_S+\ii a_P}{\sqrt2},
\label{eq:RL}
\end{equation}
The circular rows of the radiation operator are therefore
\begin{equation}
\mathbf D_{R,\eta}
=
\frac{\mathbf D_{s,\eta}-\ii\mathbf D_{p,\eta}}{\sqrt2},
\qquad
\mathbf D_{L,\eta}
=
\frac{\mathbf D_{s,\eta}+\ii\mathbf D_{p,\eta}}{\sqrt2}.
\label{eq:DRDL}
\end{equation}
For reflection, input and output waves propagate in opposite directions; the input and output Jones transformations must therefore use the local helicity convention appropriate to each propagation direction. 

\subsection{Radiation cancellation}

For a tracked eigenstate, the coherent sum in Eq.~\eqref{eq:sum} implements Friedrich--Wintgen interference~\cite{Friedrich1985,Hsu2016,Balestrieri2026}. A selected circular-channel zero occurs when

\begin{equation}
a_{\sigma,n}^{\eta}(k_\sigma)
=
\mathbf D_{\sigma,\eta}(k_\sigma)
\boldsymbol\psi_n(k_\sigma)
=0,
\label{eq:chiral_zero}
\end{equation}
with finite complementary radiation. The eigenvector lies in the null space of the selected circular row, generally distinct from those of the linear polarization rows.

The circular Stokes parameter is
\begin{equation}
S_3
=
\frac{|a_R|^2-|a_L|^2}{|a_R|^2+|a_L|^2}
=
\frac{2\operatorname{Im}(a_Pa_S^*)}
{|a_S|^2+|a_P|^2}.
\label{eq:S3}
\end{equation}
From \cref{eq:RL},
\begin{equation}
a_L=0
\Longleftrightarrow
a_P=+\ii a_S,
\qquad
a_R=0
\Longleftrightarrow
a_P=-\ii a_S.
\label{eq:zero}
\end{equation}
Thus the cancellation of one circular channel requires equal $S/P$ amplitudes and phase quadrature.
\begin{equation}
B_{SP}\equiv
\frac{|a_S|^2-|a_P|^2}
{|a_S|^2+|a_P|^2},
\qquad
\Delta\phi_{SP}\equiv
\arg(a_P)-\arg(a_S).
\label{eq:Bphi}
\end{equation}
Consequently $S_3=\sqrt{1-B_{SP}^2}\sin\Delta\phi_{SP}$. For Figs.~\ref{fig:S7} and \ref{fig:S8} the normalized circular residuals are

\begin{equation}
\begin{gathered}
\zeta_L
\equiv
\frac{|a_L|^2}{|a_R|^2+|a_L|^2}
=
\frac{1-S_3}{2},
\\
\zeta_R
\equiv
\frac{|a_R|^2}{|a_R|^2+|a_L|^2}
=
\frac{1+S_3}{2}.
\end{gathered}
\label{eq:zeta}
\end{equation}

\subsection{Open-system Hamiltonian}

Opening the four-wave subspace to the continuum gives
\begin{equation}
\boxed{
\Heff(k)
=
\HH(k)
+
\Delta_{\mathrm{rad}}(k)
-
\frac{\ii}{2}\mathbf D^\dagger(k)\mathbf D(k)
-
\frac{\ii}{2}\Gnr(k).
}
\label{eq:Heff}
\end{equation}
With power-normalized temporal coupled-mode amplitudes,
\begin{equation}
\mathbf D^\dagger\mathbf D
=
\Grad,
\end{equation}
so the diagonal terms describe the radiative leakage of the bare four-wave components and the off-diagonal terms describe continuum-mediated dissipative coupling. $\Gnr$ contains Ohmic absorption and other non-radiative losses, while $\Delta_{\mathrm{rad}}$ is the Hermitian principal-value radiative shift.

For the coherent driven problem, let $\mathbf c(t)\in\mathbb C^4$ be the internal modal-amplitude vector and $\mathbf s_{\pm}$ the incoming/outgoing channel amplitudes. A local TCMT representation is
\begin{align}
\frac{d\mathbf c}{dt}
&=
-\ii\Heff\mathbf c
+
\mathbf K\mathbf s_+,
\\
\mathbf s_-
&=
\mathbf C_{\mathrm{bg}}\mathbf s_+
+
\mathbf D\mathbf c,
\label{eq:TCMT}
\end{align}
where $\mathbf K$ couples the incoming continuum to the resonant subspace and $\mathbf C_{\mathrm{bg}}$ contains direct/non-resonant scattering. The corresponding scattering matrix is
\begin{equation}
\mathbf S(\omega,k)
=
\mathbf C_{\mathrm{bg}}(\omega,k)
+
\ii\mathbf D(k)
\left[
\omega\mathbf I-\Heff(k)
\right]^{-1}
\mathbf K(k).
\label{eq:S_matrix}
\end{equation}
An open-system eigenmode $n$ is defined by a complex resonance pole,
\begin{equation}
\begin{gathered}
\Heff(\mathbf k)\boldsymbol\psi_n^R(\mathbf k)
=\widetilde\omega_n(\mathbf k)\boldsymbol\psi_n^R(\mathbf k),
\\
\widetilde\omega_n(\mathbf k)
=\omega_n(\mathbf k)-\frac{\ii}{2}\gamma_n(\mathbf k),
\end{gathered}
\label{eq:complex_pole_definition}
\end{equation}
where $\omega_n=\operatorname{Re}\widetilde\omega_n$ and
$\gamma_n=-2\operatorname{Im}\widetilde\omega_n$ denote, respectively,
the pole frequency and its full decay-rate linewidth for the convention
$\exp(-\ii\omega t)$. For numerical Hamiltonians parameterized directly
in energy units (eV or meV), the same expression applies to
$\widetilde E_n=\hbar\widetilde\omega_n$, with all linewidths in energy
units; equivalently, the model equations use $\hbar=1$.

Near an isolated simple pole $\widetilde\omega_n$, with right and left eigenvectors normalized biorthogonally, the resonant contribution has the form
\begin{equation}
\mathbf S(\omega,k)
=
\mathbf C_{\mathrm{reg}}(\omega,k)
+
\frac{
\mathbf a_n(k)\,
\boldsymbol\kappa_n^{T}(k)
}{
\omega-\widetilde\omega_n(k)
}
+\cdots,
\label{eq:pole_expansion}
\end{equation}
where
\begin{equation}
\mathbf a_n
=
\mathbf D\boldsymbol\psi_n^{R},
\qquad
\boldsymbol\kappa_n^{T}
=
\ii(\boldsymbol\psi_n^{L})^\dagger\mathbf K.
\label{eq:pole_vectors}
\end{equation}
A simple-pole residue has rank one. The full Jones matrix also contains background and other poles.

The model reflectance maps use Lorentzian lines:
\begin{equation}
I_{\sigma}(E,k)
=
\sum_n
\frac{
W_{\sigma n}(k)
}{
[E-E_n(k)]^2+
[\gamma_{\mathrm{tot},n}(k)/2]^2
},
\label{eq:reduced_map}
\end{equation}
Here $W_{\sigma n}$ contains the excitation and output weights. This reduced representation describes separated resonances with slowly varying background; overlapping or Fano line shapes require Eq.~\eqref{eq:S_matrix}.


\section{Symmetry and radiation zeros}
\label{sec:design_main}

\subsection{Parent symmetry}
\label{sec:azimuth_parent}

Let $\mathbf k=(k_x,k_y)^T$ and $\mathbf a=(a_x,a_y)^T$ be the laboratory-basis radiation vector for one isolated tracked eigenmode and output port. For a nondegenerate $C_{4v}$ parent at $\Gamma$ with one-dimensional character $\chi(g)$, covariance under an in-plane symmetry operation $g$ requires

\begin{equation}
 \boxed{\mathbf a(R_g\mathbf k)=\chi(g)R_g\mathbf a(\mathbf k).}
 \label{eq:az_covariance}
\end{equation}
Here the character describes the electric field. Since $R_{C_2}=-I$ and $\chi(C_2)=+1$ for each one-dimensional $C_{4v}$ representation, the parent vector vanishes at $\Gamma$ and its leading analytic term is odd:

\begin{equation}
 \mathbf a(\mathbf k)=M\mathbf k+O(k^3),\qquad
 M R_g=\chi(g)R_g M.
 \label{eq:az_matrix_rule}
\end{equation}
In particular, the axial mirror $M_y:(x,y)\mapsto(x,-y)$ and diagonal mirror $M_d:(x,y)\mapsto(y,x)$ are represented by
\begin{equation}
 R_y=\begin{pmatrix}1&0\\0&-1\end{pmatrix},\qquad
 R_d=\begin{pmatrix}0&1\\1&0\end{pmatrix}.
 \label{eq:az_mirrors}
\end{equation}
Applying Eq.~\eqref{eq:az_matrix_rule} to these two generators fixes the tensor $M$, apart from a complex scalar $a$ specific to the branch and port. The four symmetry-allowed leading patterns are
\begin{equation}
 \begin{array}{rll}
 A_1:&\mathbf a=a(k_x,k_y)^T,&\text{radial},\\[2pt]
 A_2:&\mathbf a=a(-k_y,k_x)^T,&\text{azimuthal},\\[2pt]
 B_1:&\mathbf a=a(k_x,-k_y)^T,&\text{opposite diagonal entries},\\[2pt]
 B_2:&\mathbf a=a(k_y,k_x)^T,&\text{off-diagonal entries}.
 \end{array}
 \label{eq:az_irreps}
\end{equation}
All four one-dimensional representations are dark at $\Gamma$ for zeroth-order radiation. The two-dimensional $E$ representation transforms as the outgoing vector and can radiate; degenerate modes require a matrix description~\cite{Zhen2014,Hsu2016}.

Parameterize the in-plane momentum by its signed magnitude $k$ and azimuth $\beta$ from the $x$ axis,
\begin{equation}
\begin{gathered}
 \mathbf k=k(\cos\beta,\sin\beta)^T,\\
 \mathbf e_p=(\cos\beta,\sin\beta)^T,\\
 \mathbf e_s=(-\sin\beta,\cos\beta)^T.
 \end{gathered}
\label{eq:az_basis}
\end{equation}
The local TM and TE electric-amplitude projections near normal incidence are $a_P=\mathbf e_p^T\mathbf a$ and $a_S=\mathbf e_s^T\mathbf a$. At oblique incidence the usual power-normalization factors must be included. For $B_1$,

\begin{equation}
 a_P^{(0)}(k,\beta)=ak\cos 2\beta,\qquad
        a_S^{(0)}(k,\beta)=-ak\sin 2\beta.
 \label{eq:az_B1}
\end{equation}
Along $\Gamma$--X ($\beta=0$), the leading leakage is TM; along $\Gamma$--M ($\beta=\pi/4$) it is TE. Equal amplitudes at $\beta=\pi/8$ are not circular because the unperturbed components share a common complex coefficient. For $B_2$,

\begin{equation}
 a_P^{(0)}=ak\sin 2\beta,\qquad a_S^{(0)}=ak\cos 2\beta.
 \label{eq:az_B2}
\end{equation}
At exactly $\Gamma$ the local TE/TM basis is direction dependent; the Cartesian radiation vector remains well defined.

\subsection{Taper and slant}\label{sec:azimuth_perturb}

For the Chen benchmark, the signed taper $\delta$ and $x$-directed through-film slant $\phi$ are respectively odd and even under $M_y$. The $B_1$ parent is even under this mirror, giving

\begin{equation}
 \mathbf a(R_y\mathbf k,-\delta,\phi)
 =R_y\mathbf a(\mathbf k,\delta,\phi).
 \label{eq:az_perturb_parity}
\end{equation}
At $\mathbf k=0$, differentiation with respect to $\delta$ requires $\partial_\delta\mathbf a\propto\mathbf e_y$, whereas differentiation with respect to $\phi$ requires $\partial_\phi\mathbf a\propto\mathbf e_x$. When combined with the parent $B_1$ momentum law, this gives the lowest-order vectorial normal form
\begin{equation}
\begin{gathered}
 \boxed{
 \mathbf a(\mathbf k,\delta,\phi)=
 a\begin{pmatrix}k_x\\-k_y\end{pmatrix}
 +b\delta\begin{pmatrix}0\\1\end{pmatrix}
 +c\phi\begin{pmatrix}1\\0\end{pmatrix}
 +O(\epsilon^2),}
 \\ \epsilon\sim\max(|\mathbf k|,|\delta|,|\phi|).
 \end{gathered}
\label{eq:az_B1_perturbed}
\end{equation}
Symmetry fixes the vector directions and leading powers but not the complex coefficients, which depend on the branch and port (Sec.~\ref{sec:az_FW_multimode}). Projection into the local polarization basis gives

\begin{align}
 a_P(k,\beta,\delta,\phi)
 =ak\cos 2\beta+b\delta\sin\beta+c\phi\cos\beta,
 \label{eq:az_dp_general}
\\
 a_S(k,\beta,\delta,\phi)
 =-ak\sin 2\beta+b\delta\cos\beta-c\phi\sin\beta.
 \label{eq:az_ds_general}
\end{align}
The terms containing $2\beta$ are inherited from the parent $B_1$ BIC; those containing $\beta$ project the geometry-controlled offsets onto the local outgoing basis. Therefore, the apparent ``TE-opening'' or ``TM-opening'' character of a perturbation is generally \emph{azimuth dependent}.

On $\Gamma$--X,
\begin{equation}
 a_P^{\Gamma X}=ak+c\phi,\qquad a_S^{\Gamma X}=b\delta.
 \label{eq:az_GX}
\end{equation}
Taper opens TE radiation while leaving the TM amplitude's first-order momentum slope unchanged. Slant produces an offset in the TM amplitude and can shift its zero. On $\Gamma$--M,
\begin{equation}
 a_P^{\Gamma M}=\frac{b\delta+c\phi}{\sqrt2},\qquad
        a_S^{\Gamma M}=-ak+\frac{b\delta-c\phi}{\sqrt2}.
 \label{eq:az_GM}
\end{equation}
The momentum-dependent channel is exchanged between the two cuts. Taper-induced partial radiative loss scales as $|b|^2\delta^2$ along $\Gamma$--X and as $|b|^2\delta^2/2$ in the TM channel along $\Gamma$--M ($\phi=0$). Let $q=k-k_B$ measure distance from an exact simple P zero, $a_P\simeq a(0)q$, with a finite S amplitude $a_S\simeq b(0)\delta$. Then

\begin{equation}
  \frac{a_P(+\epsilon)/a_S(+\epsilon)}{a_P(-\epsilon)/a_S(-\epsilon)}
  \longrightarrow-1=e^{\ii\pi}.
\label{eq:chen_phase_step}
\end{equation}
The relative phase changes by $\pi$. Opposite quadratures require the additional phase compatibility $\arg[a(0)/b(0)]\simeq\pm\pi/2$; they are not guaranteed by the common pole alone.

The approximate amplitude-balance condition is
\begin{equation}
  |k-k_B(\phi,\delta)|\,|a(q,\delta,\phi)|
   = |\delta|\,|b(q,\delta,\phi)|.
\label{eq:chen_amplitude_design}
\end{equation}
When $a$ and $b$ are locally constant, the two candidate momenta are
\begin{equation}
 k_{\pm}(\phi,\delta)\simeq k_B(\phi,\delta)
      \pm |\delta|\left|\frac{b(0)}{a(0)}\right|.
\label{eq:chen_predict}
\end{equation}
Thus slant sets the midpoint, while taper sets the separation in the phase-compatible limit.

\subsection{Helicity-zero trajectories}
\label{sec:azimuth_zeros}

Because $a,b,c$ are complex, a visually dark polarization feature is not automatically an exact zero. For example, the TM amplitude along $\Gamma$--X has minimum magnitude at
\begin{equation}
 k_{p,\min}=-\frac{\mathrm{Re}(a^*c)}{|a|^2}\phi,
 \qquad
 |a_P(k_{p,\min})|
 =\frac{|\mathrm{Im}(a^*c)|}{|a|}|\phi|.
 \label{eq:az_complex_zero}
\end{equation}
An exact real-momentum P zero requires $\operatorname{Im}(a^*c)=0$; a finite minimum implies continuous phase rotation, not an exact $\pi$ jump. With $\sigma=+1$ for LCP suppression and $-1$ for RCP suppression, the circular cancellation reads

\begin{equation}
 a_P-\ii\sigma a_S
 =ak\,\e^{\ii\sigma2\beta}
 +\big(c\phi-\ii\sigma b\delta\big)\e^{\ii\sigma\beta}.
 \label{eq:az_helicity_factor}
\end{equation}
Therefore, to first order, the \emph{complex candidate} momentum of a circular-channel zero is
\begin{equation}
 k_\sigma^{\mathrm{cand}}(\beta,\delta,\phi)
 =-\frac{c\phi-\ii\sigma b\delta}{a}\,\e^{-\ii\sigma\beta}.
 \label{eq:az_helicity_k}
\end{equation}
A true zero requires real $k_\sigma^{\mathrm{cand}}$ within the local expansion regime. Otherwise, writing $A_\sigma=a e^{\ii\sigma2\beta}$ and $B_\sigma=(c\phi-\ii\sigma b\delta)e^{\ii\sigma\beta}$, the minimum residual is

\begin{equation}
\begin{gathered}
 k_{\sigma,\min}
 =-\frac{\mathrm{Re}(A_\sigma^*B_\sigma)}{|A_\sigma|^2},
 \\
 |a_P-\ii\sigma a_S|_{\min}
 =\frac{|\mathrm{Im}(A_\sigma^*B_\sigma)|}{|A_\sigma|}.
 \end{gathered}
\label{eq:az_helicity_residual}
\end{equation}

\subsection{Two design routes}\label{sec:design_route_single}

On mirror-invariant $\Gamma$--X and $\Gamma$--M cuts of a symmetric square lattice, each nondegenerate eigenmode has a definite mirror parity and can couple to only one linear polarization. Different S/P spectral peaks may therefore belong to different poles. Two radiation projections of the same eigenmode share a pole by construction (Eq.~\eqref{eq:complex_pole_definition}). Off a mirror-invariant cut, both projections may be allowed without structural deformation.

For an isolated nondegenerate pole continuously tracked under deformation, its local radiation vector varies analytically with momentum and the perturbations. Chen's dielectric aperture~\cite{Chen2023} provides the benchmark of a the symmetry rules derived here. The full vectorial derivation is illustrated in Sec.~\ref{sec:vectorial_C_points}, Fig. S1 and S2. The specific trapezoid aperture is shown in Fig. S3.

\label{sec:SP_hybrid_poles}

If the relevant S and P responses instead originate from distinct poles, their amplitudes cannot be combined in a single-mode cancellation law. Breaking the mirror symmetry can couple their modal sectors. For initially uncoupled $|S_0\rangle,|P_0\rangle$ with poles $\widetilde\omega_S^{(0)},\widetilde\omega_P^{(0)}$, the helicoidal deformation allows

\begin{equation}
H_{SP}^{\mathrm{eff}}(\mathbf k,\chi_g)=
\begin{pmatrix}
\widetilde\omega_S^{(0)}(\mathbf k,\chi_g)&g_{SP}(\mathbf k,\chi_g)\\
g_{PS}(\mathbf k,\chi_g)&\widetilde\omega_P^{(0)}(\mathbf k,\chi_g)
\end{pmatrix}.
\label{eq:SP_hybrid_Heff}
\end{equation}
The off-diagonal couplings $g_{SP},g_{PS}$ vanish in the mirror-symmetric reference and can include coherent and dissipative contributions. Hybridization produces two generally distinct poles; each hybrid eigenvector carries its own coherently projected $S/P$ radiation vector, $\mathbf a_{SP,\pm}^{\eta}=\mathbf D_{SP}^{\eta}\boldsymbol\psi_\pm^R$. Direct changes of radiation coupling and changes of eigenvector composition are both included by the full four-wave model. The straight-hole and helicoidal comparison is presented in Fig. S4 and S5. 

\subsection{Radiation coefficients and link to the Hamiltonian}
\label{sec:az_FW_multimode}

For one eigenvector $\mathbf v_n$ of the non-Hermitian Hamiltonian, we can write $\mathbf a_n^{\eta}=\mathbf D_{xy}^{\eta}\mathbf v_n$. The local coefficients $a,b,c$ are the respective derivatives of this output with respect to momentum and the two deformations. For example,
\begin{equation}
\begin{gathered}
c=\left.\partial_\phi(\mathbf e_x^T\mathbf D_{xy}^{\eta}\mathbf v_n)\right|_0,\\
b=\left.\partial_\delta(\mathbf e_y^T\mathbf D_{xy}^{\eta}\mathbf v_n)\right|_0 .
\end{gathered}
\label{eq:az_multi_coeff}
\end{equation}
The derivatives include the on-branch frequency dependence and use one continuous eigenvector gauge. The product rule
\begin{equation}
\frac{d\mathbf a_n^{\eta}}{d\phi}
=\frac{d\mathbf D_{xy}^{\eta}}{d\phi}\mathbf v_n
+\mathbf D_{xy}^{\eta}\frac{d\mathbf v_n}{d\phi}
\label{eq:az_multi_product}
\end{equation}
separates direct modification of continuum coupling from Hamiltonian-mediated mode mixing. The latter is especially relevant near avoided crossings. The complex coefficients must therefore be calibrated for the tracked resonance and output port, not transferred unchanged between distinct geometries. Beyond the local expansion, cancellation is evaluated directly on the full hybrid eigenvector.
\subsection{Scalar inverse design}
\label{sec:inverse_geometry}

For a prescribed real signed momentum $k$ and azimuth $\beta$, we invert the $B_1$ radiation law to obtain real taper and slant controls for a selected branch and port. The complex coefficients must be calibrated in a consistent amplitude normalization. The extension to independently oriented perturbations is developed in Sec.~\ref{sec:vectorial_C_points} (Figs.~\ref{fig:S1} and \ref{fig:S2}).

Using Eqs.~\eqref{eq:az_dp_general} and \eqref{eq:az_ds_general}, the RCP-zero condition in our convention is
\begin{equation}
 a_S=\ii a_P,\qquad a_R=0.
 \label{eq:inv_R_condition}
\end{equation}
The opposite channel remains radiative only if $a_P\ne0$.

Multiplying $a_S-\ii a_P$ by $\e^{\ii\beta}$ and using $\sin2\beta+\ii\cos2\beta=\ii\e^{-\ii2\beta}$ yields
\begin{equation}
 b\delta-\ii c\phi=\ii ak\e^{-\ii\beta}.
 \label{eq:inv_complex}
\end{equation}
Thus one complex cancellation condition becomes two \emph{real} equations for the two independently adjustable geometric perturbations. Write $a=a_r+\ii a_i$, $b=b_r+\ii b_i$ and $c=c_r+\ii c_i$. Separating the real and imaginary parts gives
\begin{equation}
 \begin{pmatrix}
 b_r&c_i\\
 b_i&-c_r
 \end{pmatrix}
 \begin{pmatrix}\delta\\\phi\end{pmatrix}
 =k\begin{pmatrix}
 a_r\sin\beta-a_i\cos\beta\\
 a_r\cos\beta+a_i\sin\beta
 \end{pmatrix}.
 \label{eq:inv_matrix}
\end{equation}
The real system requires calibration of both geometry-response coefficients.

The determinant of the design matrix is
\begin{equation}
 \det M=-\operatorname{Re}(bc^*).
 \label{eq:inv_det}
\end{equation}
For $\operatorname{Re}(bc^*)\neq0$, inversion gives the two desired geometry parameters explicitly:
\begin{equation}
 \begin{aligned}
 \delta(k,\beta)
 &=-k\frac{\operatorname{Im}\!\left(ac^*\e^{-\ii\beta}\right)}
 {\operatorname{Re}(bc^*)},\\[3pt]
 \phi(k,\beta)
 &=-k\frac{\operatorname{Re}\!\left(ab^*\e^{-\ii\beta}\right)}
 {\operatorname{Re}(bc^*)}.
 \end{aligned}
 \label{eq:inv_solution}
\end{equation}
These solutions are local to a tracked branch and port. The complementary channel must remain finite; cancellation of both linear projections is a dark state, not finite circular output.

At $\beta=0$ the RCP-zero condition becomes $b\delta=\ii(ak+c\phi)$. The corresponding $\Gamma$--M constraint is $(1-\ii)b\delta-(1+\ii)c\phi=\sqrt2\,ak$. They follow from the same real inverse system, with the appropriate parent polarization projection.

At $k=0$, the polarization basis defined relative to the incidence plane is not unique; the correct normal-incidence statement is made in the fixed laboratory basis. Equation~\eqref{eq:az_B1_perturbed} gives $a_x=c\phi$ and $a_y=b\delta$. Circular cancellation with the helicity convention inherited from the $\beta=0$ limit requires
\begin{equation}
 b\delta=\ii c\phi.
 \label{eq:inv_Gamma_complex}
\end{equation}
For real nonzero $\delta$ and $\phi$, Eq.~\eqref{eq:inv_Gamma_complex} has a solution \emph{only if}
\begin{equation}
 \operatorname{Re}(bc^*)=0,\qquad
 \frac{\delta}{\phi}=\frac{\ii c}{b}\in\mathbb R.
 \label{eq:inv_Gamma_criterion}
\end{equation}
The phase condition $\operatorname{Re}(bc^*)=0$ states that the taper- and slant-induced radiation offsets are in quadrature (up to the appropriate sign); it is not imposed by the amplitude-balance law alone. Taking absolute values gives
\begin{equation}
 |\delta|=\left|\frac cb\right|\,|\phi|
 =\sqrt{\mathcal A_{\mathrm{Chen}}}\,|\phi|,
 \qquad \mathcal A_{\mathrm{Chen}}\equiv|c/b|^2,
\label{eq:inv_Gamma_A}
\end{equation}
This recovers the Chen amplitude relation~\cite{Chen2023}, with the sign fixed by the selected helicity. It is also the singularity condition of Eq.~\eqref{eq:inv_matrix}: when quadrature holds, the nonzero normal-incidence solutions form a continuous line. Without it, the only linear-order solution at $k=0$ is the fully dark undeformed state.

When $b,c\ne0$ and $c=\ii s b$ with $s\in\mathbb R$, the inverse equation becomes
\begin{equation}
 \delta+s\phi=\frac{\ii ak e^{-\ii\beta}}{b},
 \label{eq:inv_singular_complex}
\end{equation}
which has real solutions at $k\ne0$ only if $\operatorname{Im}(\ii a e^{-\ii\beta}/b)=0$. If compatible, the remaining real linear constraint gives a one-parameter family; otherwise there is no exact first-order circular zero at the prescribed momentum. The phase-compatible calibration along one axis therefore cannot automatically be extrapolated to arbitrary azimuth. The independent vectorial controls introduced in Sec.~\ref{sec:vectorial_C_points} remove this geometric restriction when their complex coefficients satisfy the local invertibility condition.

\subsection{Basic laws of radiation for C$_{2v}$, C$_{2}$ and C$_{6v}$ point groups}
\label{sec:other_symmetries}
The derivations extend the covariance condition of Eq.~\eqref{eq:az_covariance} to other parent point groups. The circular-cancellation criterion is unchanged, while the allowed radiation tensor, momentum power and symmetry of the perturbations depend on the parent irreducible representation.
\label{sec:symmetry_extension}

\subsubsection{$C_{2v}$: anisotropic radiation}
\label{sec:extension_C2v}

All four $C_{2v}$ irreducible representations are one dimensional; unlike $C_{4v}$ there is no two-dimensional $E$ representation in this group. For a $C_{2v}$ parent with its mirrors along $x$ and $y$, the $C_2$-even, one-dimensional representations $A_1$ and $A_2$ have vanishing outgoing amplitudes at $\Gamma$. The symmetry-allowed linear fields are
\begin{equation}
\begin{aligned}
 A_1:&\quad \mathbf a_0=(a_x k_x,\,a_y k_y)^T+O(k^3),\\
 A_2:&\quad \mathbf a_0=(a_y k_y,\,a_x k_x)^T+O(k^3),
\end{aligned}
\label{eq:ext_C2v_fields}
\end{equation}
where $a_x,a_y$ are generally independent complex coefficients. For $A_1$ the local polarization projections become
\begin{equation}
\begin{aligned}
 a_P^{(0)}&=k(a_x\cos^2\beta+a_y\sin^2\beta),\\
 a_S^{(0)}&=k(a_y-a_x)\sin\beta\cos\beta.
\end{aligned}
\label{eq:ext_C2v_projected}
\end{equation}
For $A_2$,
\[
\begin{aligned}
a_P^{(0)}&=k(a_x+a_y)\sin\beta\cos\beta,\\
a_S^{(0)}&=k(a_x\cos^2\beta-a_y\sin^2\beta).
\end{aligned}
\]
 The $C_{4v}$ $B_1$ angular selection rule is recovered from the $A_1$ expression only when $a_y=-a_x$. A universal TE/TM exchange between $\Gamma$--X and $\Gamma$--M is therefore \emph{not} imposed by $C_{2v}$ alone.

For an $A_1$ mode, if a signed in-plane deformation $\delta$ and an $x$-directed slant $\phi$ transform like the $y$ and $x$ vector components, respectively, the simplest allowed perturbation is
\begin{equation}
 \mathbf a=\begin{pmatrix}a_x k_x+c\phi\\a_y k_y+b\delta\end{pmatrix}
 +O(\epsilon^2), \qquad
 \epsilon=\max(|k|,|\delta|,|\phi|).
\label{eq:ext_C2v_perturbed}
\end{equation}
Its TE/TM amplitudes follow immediately by projection onto $(\cos\beta,\sin\beta)$ and $(-\sin\beta,\cos\beta)$. Different mirror characters or distortion orientations change the permitted offsets. In particular, an aperture with \emph{only one truncated corner} generally has $C_s$, not $C_{2v}$, symmetry and need not obey Eq.~\eqref{eq:ext_C2v_perturbed} with only one representation channel.

\subsubsection{$C_2$: normal incidence}
\label{sec:extension_C2}

This case provides a useful diagnostic for distinguishing an idealized $C_2$-symmetric model from the actual three-dimensional nanohelical aperture, whose full point group must be determined from its depth-dependent geometry. A $180^\circ$ rotation about $z$ acts on the tangential outgoing electric-field vector as $R_{C_2}=-I$. For a nondegenerate eigenmode of $C_2$ character $\chi_2=\pm1$, covariance gives
\begin{equation}
 \mathbf a(-\mathbf k)=-\chi_2\,\mathbf a(\mathbf k).
 \label{eq:ext_C2_covariance}
\end{equation}
At $\Gamma$, a $C_2$-\emph{even} mode ($\chi_2=+1$) must satisfy
\begin{equation}
 \mathbf a(\mathbf 0)=\mathbf 0,\qquad
 \mathbf a(\mathbf k)=M\mathbf k+O(k^3),
 \label{eq:ext_C2_even}
\end{equation}
with a general complex $2\times2$ matrix $M$. Thus \emph{both} circular projections vanish at $\Gamma$: retaining this symmetry protection cannot generate a \emph{bright} helicity-selective radiation zero at normal incidence, because the complementary circular channel is dark as well. With only $C_2$ symmetry, there is also no universal requirement that the matrix $M$ produce the $\cos2\beta/\sin2\beta$ exchange particular to a $C_{4v}$ $B_1$ branch.

For a $C_2$-\emph{odd} mode ($\chi_2=-1$), by contrast, a constant term $\mathbf a(\mathbf0)$ is symmetry allowed, so a $\Gamma$ BIC is not protected by $C_2$ alone. Its accidental cancellation or a tuned circular output may be possible, but \emph{neither is guaranteed or forbidden} by the $C_2$ operation. In particular, the rigorous statement is not that every $C_2$ structure is incapable of circular radiation at normal incidence; it is that $C_2$ alone \emph{does not symmetry-enforce a nontrivial one-helicity-only zero at $\Gamma$}.

In particular, an exact $C_2$-even mode cannot exhibit a P-only zero at $\Gamma$ with finite S leakage. The channel-selective response of the completed nanohelix is discussed in Sec.~\ref{sec:nanohelix_design} without assigning it exact $C_2$ symmetry.

\subsubsection{$C_{6v}$: higher-order zeros}
\label{sec:extension_C6v}

For isolated one-dimensional $C_{6v}$ parent modes, the $A_1$ and $A_2$ representations allow first-order radial and azimuthal radiation,
\begin{equation}
 A_1:\ \mathbf a_0=a_6(k_x,k_y)^T,\qquad
 A_2:\ \mathbf a_0=a_6(-k_y,k_x)^T.
 \label{eq:ext_C6v_linear}
\end{equation}
The $B_1$/$B_2$ representations instead forbid linear leakage. With the mirror convention chosen to assign $B_1$ to $(k_x^2-k_y^2,-2k_xk_y)^T$, their leading radiation is
\begin{equation}
 \begin{aligned}
 B_1:\quad \mathbf a_0&=a_6(k_x^2-k_y^2,\,-2k_xk_y)^T,\\
 B_2:\quad \mathbf a_0&=a_6(2k_xk_y,\,k_x^2-k_y^2)^T.
 \end{aligned}
 \label{eq:ext_C6v_quadratic}
\end{equation}
The TE/TM projections of the $B_1$ mode are
\begin{equation}
\begin{gathered}a_P^{(0)}=a_6k^2\cos3\beta,\\
 a_S^{(0)}=-a_6k^2\sin3\beta,\\
 \gamma_{\rm rad}\propto k^4.
\end{gathered}
 \label{eq:ext_C6v_angular}
\end{equation}
Thus the angular harmonic becomes $3\beta$, rather than $2\beta$, and the radiation-zero power is quadratic rather than linear. The corresponding $B_2$ mode exchanges the sine/cosine projections. The two-dimensional $E_1$ and $E_2$ representations must be retained when present. The outgoing transverse plane waves transform as $E_1$, so an $E_1$ parent is symmetry-allowed to radiate at $\Gamma$, whereas $E_2$ modes remain dark there by this selection rule unless the symmetry is broken. Degenerate representations require a matrix-valued description, not a scalar law for an arbitrarily selected eigenvector.

A further difference concerns the \emph{symmetry type} of the structural control. For a $B$-type parent, a vector-like $E_1$ slant cannot produce a constant radiative term at $\Gamma$ to first order, because $B\otimes E_1=E_2$ rather than the outgoing vector representation $E_1$. An $E_2$-type in-plane distortion can open that channel since $B\otimes E_2=E_1$. For a selected orientation of its two-component distortion $\bm\eta=(\eta_1,\eta_2)$ and an $x$-directed slant, one allowed local normal form is
\begin{equation}
 \mathbf a\simeq
 a_6\begin{pmatrix}k_x^2-k_y^2\\-2k_xk_y\end{pmatrix}
 +b_6\begin{pmatrix}\eta_1\\-\eta_2\end{pmatrix}
 +c_6\phi\begin{pmatrix}k_x\\-k_y\end{pmatrix}.
 \label{eq:ext_C6v_perturbed}
\end{equation}
The $E_2$ deformation opens radiation at $O(\eta)$, whereas the $E_1$ slant enters as $O(\phi k)$ and vanishes at $\Gamma$ to this order. When a single projected component is balanced against the quadratic parent radiation, a local zero can scale as $|k_{\rm zero}|\sim\sqrt{|\eta|}$; an \emph{exact} zero additionally requires compatible complex phases. Therefore the Chen linear relation between slant and taper cannot be transferred directly to this symmetry class.

\subsubsection{Inverse-design criterion}
\label{sec:extension_coefficients}
For each of these parent groups, symmetry specifies the expansion $\mathbf a=\mathbf a_0+\mathbf u\delta+\mathbf v\phi$. For target helicity $\sigma=\pm1$, solve the real and imaginary parts of $F_\sigma=a_S-\ii\sigma a_P=H_\sigma+B_\sigma\delta+C_\sigma\phi=0$, with nonzero complementary radiation. A nonsingular real Jacobian gives a unique local solution; a singular one gives a compatible family or no solution. The complex coefficients include both direct and hybridization-mediated responses (Eq.~\eqref{eq:az_multi_product}); they require branch- and port-specific calibration. The different momentum powers illustrated above establish why the square-lattice linear scaling cannot be extrapolated to all symmetry classes.

\begin{figure}[!tp]
 \centering
 \includegraphics[width=0.93\linewidth,height=0.72\textheight,keepaspectratio]{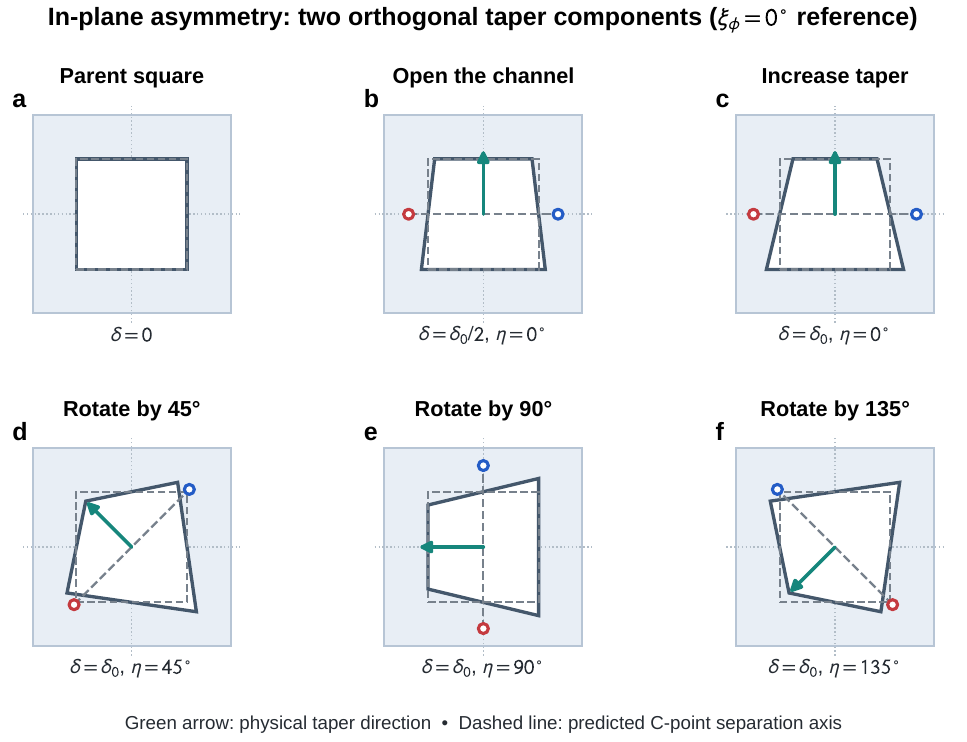}
 \caption{Engineering the in-plane deformation azimuth for a square-aperture parent. \textbf{a}, Undeformed aperture ($\delta=0$): the two circular zeros coincide at the parent radiation zero in the phase-compatible limit. \textbf{b,c}, Increasing the strength of the reference taper opens the orthogonal radiation component and increases the C-point separation. \textbf{d--f}, Superposition of symmetry-related orthogonal taper components at fixed $\delta=\delta_0$ rotates the separation axis to $45^\circ$, $90^\circ$ and $135^\circ$, using $\xi_\phi=0$ as the reference direction. Green arrows indicate physical taper directions for the displayed sign convention; the dashed lines and colored symbols indicate the predicted separation axis and complementary helicity-zero labels, not positions in the real-space unit cell. The shapes are illustrative realizations of vectorial perturbations, rather than full-wave-optimized designs.}
 \label{fig:S1}
\end{figure}

\begin{figure}[!tp]
 \centering
 \includegraphics[width=0.99\linewidth,height=0.72\textheight,keepaspectratio]{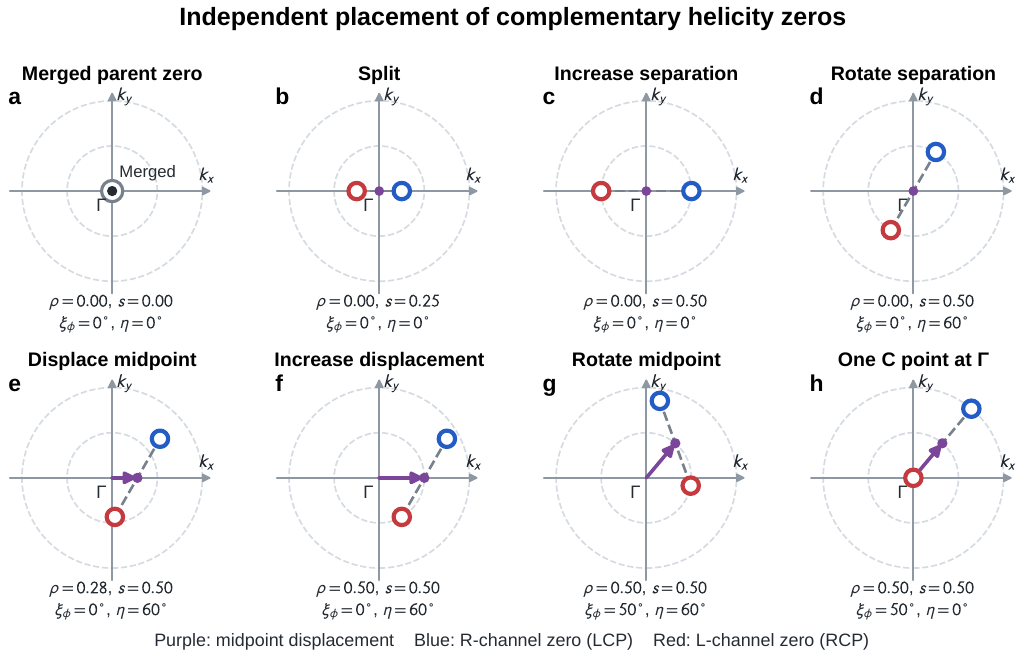}
 \caption{Placement of the complementary C-point pair in the two-dimensional momentum plane, calculated from Eq.~\eqref{eq:vectorial_polar}. \textbf{a}, The undeformed parent has coincident circular zeros at $\Gamma$. \textbf{b,c}, Increasing $\delta$ separates the C points symmetrically about $\Gamma$. \textbf{d}, Changing $\eta$ rotates their joining axis. \textbf{e,f}, Increasing $|\phi|$ translates the midpoint at fixed separation and relative orientation. \textbf{g}, Changing the slant-controlled azimuth $\xi_\phi$ rotates the midpoint and, at fixed relative angle $\eta$, the separation vector. \textbf{h}, With $s=\rho$ and $\eta=0$, $C_{L0}$ reaches $\Gamma$ while $C_{R0}$ remains at finite momentum. Purple arrows indicate $\boldsymbol\rho$; blue points are R-channel zeros (LCP radiation), and red points are L-channel zeros (RCP radiation). The momentum magnitudes are normalized to a common illustrative momentum scale, not fitted Chen data. For $\rho=0$, the laboratory $k_x$ direction is used as the limiting angular reference.}
 \label{fig:S2}
\end{figure}

\section{Vectorial C-point control}
\label{sec:vectorial_C_points}

For one $C_{4v}$ $B_1$-derived pole and output port, two independently oriented perturbations extend the scalar law of Eq.~\eqref{eq:az_B1_perturbed} to the two-dimensional momentum plane. Here the port index is suppressed and $\eta$ denotes the relative orientation of the C-point pair.

\subsection{Synthetic momentum}

Let $\boldsymbol\delta=(\delta_x,\delta_y)^T$ describe two independent, symmetry-related in-plane taper components, and let $\boldsymbol\phi=(\phi_x,\phi_y)^T$ describe the two components of a through-film slant. These parameter doublets transform as in-plane vectors under the parent $C_{4v}$ operations; their basis is fixed by choosing the reference taper $\boldsymbol\delta=\delta\mathbf e_y$ and slant $\boldsymbol\phi=\phi\mathbf e_x$ of Eq.~\eqref{eq:az_B1_perturbed}. Here $\delta=|\boldsymbol\delta|$ and $|\phi|=|\boldsymbol\phi|$ denote their magnitudes. For the $B_1$ representation, the parent radiation tensor $T=\mathrm{diag}(1,-1)$ satisfies $TR_g=\chi_{B_1}(g)R_g T$ for each in-plane symmetry operation $g$. Covariance of the radiation vector under the simultaneous transformation of momentum and deformation then gives the first-order law
\begin{equation}
 \mathbf a=T\left(a\mathbf k-b\boldsymbol\delta+c\boldsymbol\phi\right)+O(\epsilon^2).
 \label{eq:vectorial_law}
\end{equation}
In particular, the minus sign in front of $b\boldsymbol\delta$ ensures consistency with the original $+b\delta\mathbf e_y$ radiation opening. The $90^\circ$-rotated basis deformation has the corresponding $B_1$ transformation sign. An arbitrary taper orientation can be synthesized at first order by combining these two basis deformations; it need not be realized by rotating the whole aperture relative to the square lattice.

For $a\ne0$, define the complex synthetic momentum
\begin{equation}
 \boxed{
\begin{gathered}\mathbf K_{\mathrm{syn}}=\mathbf k+\mathbf u,\\
 \mathbf u=\frac{c}{a}\boldsymbol\phi-\frac{b}{a}\boldsymbol\delta,\\
 \mathbf a=aT\mathbf K_{\mathrm{syn}}+O(\epsilon^2).
\end{gathered}
}
 \label{eq:vectorial_Ksyn}
\end{equation}
Unlike the physical Bloch momentum $\mathbf k$, the geometry-induced displacement $\mathbf u$ is generally complex. Its real part displaces the reference radiation zero in momentum space, whereas its imaginary part allows the two circular projections to vanish at different real momenta. This is a radiation-law parametrization, not a change of the physical Bloch wavevector or a general shift of the eigenfrequency dispersion.

\subsection{Midpoint and separation}

Using the circular convention of Eq.~\eqref{eq:RL}, $\sigma=+1$ denotes LCP suppression and $\sigma=-1$ denotes RCP suppression. At near-normal incidence, with the same leading-order local polarization normalization as in Eqs.~\eqref{eq:az_dp_general} and \eqref{eq:az_ds_general},
\begin{align}
 a_P-\ii\sigma a_S
 &=\e^{\ii\sigma\beta}(a_x-\ii\sigma a_y)\notag\\
 &=a\e^{\ii\sigma\beta}(K_{\mathrm{syn},x}+\ii\sigma K_{\mathrm{syn},y})+O(\epsilon^2).
 \label{eq:vectorial_project}
\end{align}
The azimuthal phase factor does not affect the zeros; at $\Gamma$ use the fixed laboratory basis. Solving for real $\mathbf k$ yields
\begin{equation}
 \boxed{\mathbf k_\sigma=-\operatorname{Re}\mathbf u+\sigma J\operatorname{Im}\mathbf u,
 \qquad J=\begin{pmatrix}0&1\\-1&0\end{pmatrix}.}
 \label{eq:vectorial_zeros}
\end{equation}
Thus $\operatorname{Re}\mathbf u$ translates the pair and $\operatorname{Im}\mathbf u$ splits it along a $90^\circ$-rotated axis. Denote the RCP and LCP radiation zeros by $C_{R0}$ and $C_{L0}$; their midpoint and directed half-separation are
\begin{equation}
\begin{gathered}
 \boldsymbol\rho=\tfrac12(\mathbf k_{R0}+\mathbf k_{L0})=-\operatorname{Re}\mathbf u,
 \\
\mathbf s=\tfrac12(\mathbf k_{R0}-\mathbf k_{L0})=-J\operatorname{Im}\mathbf u,\\
 \mathbf k_{R0}=\boldsymbol\rho+\mathbf s,
 \qquad\mathbf k_{L0}=\boldsymbol\rho-\mathbf s.
 \end{gathered}
 \label{eq:vectorial_pair}
\end{equation}
The complementary circular intensity at either zero is $2|a|^2|\operatorname{Im}\mathbf u|^2$ to leading order. Thus $\mathbf s\ne0$ gives distinct C points of opposite helicity, while $\mathbf s=0$ gives a merged radiation zero (the parent BIC at $\Gamma$ in the undeformed limit), not a radiating circular state. A merged zero in one port need not be a complete BIC.

\subsection{Four geometric controls}

The separation between translation and splitting becomes particularly transparent for the phase-compatible case
\begin{equation}
 \frac{c}{a}=C\in\mathbb R,\qquad \frac{b}{a}=\ii B,\quad B\in\mathbb R,
 \qquad BC\ne0.
 \label{eq:vectorial_quadrature}
\end{equation}
Then $\boldsymbol\rho=-C\boldsymbol\phi$ and $\mathbf s=BJ\boldsymbol\delta$. Writing $\rho=|\boldsymbol\rho|$ and $s=|\mathbf s|$, the complete C-point pair admits the polar representation
\begin{equation}
\begin{aligned}
 \boldsymbol\rho&=\rho
 \begin{pmatrix}\cos\xi_\phi\\\sin\xi_\phi\end{pmatrix},
 & \rho&=\left|\frac{c}{a}\right||\phi|,\\
 \mathbf s&=s
 \begin{pmatrix}\cos(\xi_\phi+\eta)\\\sin(\xi_\phi+\eta)\end{pmatrix},
 & 2s&=2\left|\frac{b}{a}\right|\delta.
 \end{aligned}
 \label{eq:vectorial_polar}
\end{equation}
Here $\xi_\phi$ is the slant-controlled azimuth of the midpoint vector $\boldsymbol\rho$ in the physical $(k_x,k_y)$ plane; $\eta$ is the signed angle of the directed C-point joining vector relative to $\boldsymbol\rho$, measured towards $C_{R0}$. These definitions distinguish the geometric direction from the resulting momentum direction: $\boldsymbol\phi=-\boldsymbol\rho/C$, so the physical slant azimuth is equal to $\xi_\phi$ or shifted by $\pi$, depending on the signed coefficient $C$ and the slant convention. Similarly, $\boldsymbol\delta=-J\mathbf s/B$; for $B>0$ the physical taper azimuth is $\xi_\phi+\eta+\pi/2$ (with an additional $\pi$ for $B<0$). At $\rho=0$, $\xi_\phi$ is undefined and a fixed laboratory reference direction may be used for $\eta$; at $s=0$, the separation orientation is immaterial.

Equation~\eqref{eq:vectorial_polar} identifies four controls: the slant magnitude $|\phi|$ sets the midpoint radius from $\Gamma$; the slant-controlled orientation $\xi_\phi$ sets its polar angle; the in-plane asymmetry magnitude $\delta$ sets the C-point distance; and the relative in-plane deformation orientation $\eta$ sets the angle of their joining vector with respect to $\boldsymbol\rho$. At fixed $\eta$, rotating $\xi_\phi$ rotates the whole pair; to retain the laboratory orientation of the joining vector, counter-rotate $\eta$ by the same angle. These controls address the four C-point coordinates locally, within the first-order model.

Figure~\ref{fig:S1} illustrates how combining orthogonal taper components engineers the separation axis, with the $90^\circ$ offset of Eq.~\eqref{eq:vectorial_zeros}. Figure~\ref{fig:S2} shows the complementary translation controls. The original Chen progression~\cite{Chen2023} is the collinear special case: one zero reaches normal incidence if $s=\rho>0$ and $\eta=0$ or $\pi$, with the other at $2\boldsymbol\rho$.

\subsection{Complex coefficients}

The clean division of the four controls in Eq.~\eqref{eq:vectorial_polar} is a phase-compatible limit, not a consequence of $C_{4v}$ symmetry alone. When the ratios $b/a$ and $c/a$ are generally complex, the real and imaginary parts of either perturbation may contribute to both translation and splitting. Nevertheless, for prescribed target momenta the desired $\boldsymbol\rho$ and $\mathbf s$ follow from Eq.~\eqref{eq:vectorial_pair}. In the same first-order approximation the necessary real perturbations are obtained from the two-dimensional real linear system, applied independently to each Cartesian component $j=x,y$,
\begin{equation}
 \begin{pmatrix}
 -\operatorname{Re}(b/a)&\operatorname{Re}(c/a)\\
 -\operatorname{Im}(b/a)&\operatorname{Im}(c/a)
 \end{pmatrix}
 \begin{pmatrix}\delta_j\\\phi_j\end{pmatrix}
 =
 \begin{pmatrix}-\rho_j\\(J\mathbf s)_j\end{pmatrix}.
 \label{eq:vectorial_inverse}
\end{equation}
The determinant $\operatorname{Im}[(c/a)^*(b/a)]$ must be nonzero for general local placement. In the phase-compatible case, $\boldsymbol\phi=-\boldsymbol\rho/C$ and $\boldsymbol\delta=-J\mathbf s/B$. This local rule requires pole-resolved verification of the coefficients, branch identity and higher-order corrections; it does not prescribe arbitrary Brillouin-zone positions, frequencies or radiative rates.

\begin{figure}[!tp]
\centering
\includegraphics[width=0.98\linewidth,height=0.72\textheight,keepaspectratio]{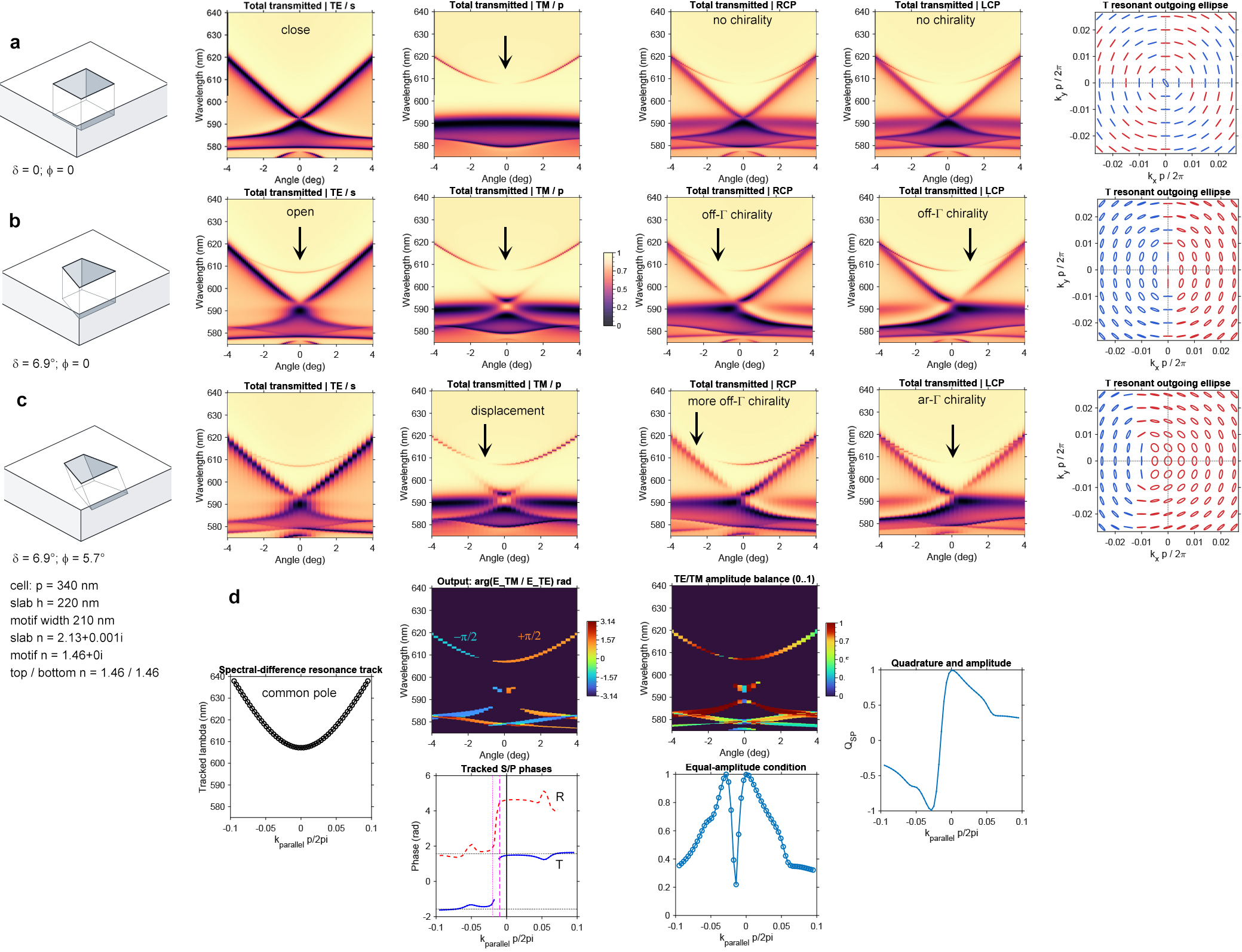}
\caption{Engineering helicity-selective radiation through in-plane and out-of-plane symmetry breaking. \textbf{a–c}, Geometric progression of a Chen-type dielectric aperture, with corresponding RCWA transmission maps for S, P, RCP and LCP polarizations along $\Gamma$-X and momentum-space distributions of the resonant outgoing polarization ellipses. \textbf{a}, The symmetric square aperture supports a parent \(B_1\) BIC at $\Gamma$, with symmetry-forbidden S radiation along $\Gamma$–X. \textbf{b}, In-plane tapering (\(\delta\neq0,\ \phi=0\)) opens the S radiation channel and generates two complementary C-points at opposite momenta. \textbf{c}, Introducing an out-of-plane slant (\(\phi\neq0\)) displaces the P-channel radiation zero, shifting one C-point to normal incidence and the other further away from $\Gamma$. \textbf{d}, Resonance tracking, relative S/P phase, amplitude balance and combined quadrature–amplitude analysis of the BIC-derived branch. The simultaneous fulfilment of amplitude balance and opposite phase quadratures accounts for the complementary circular-channel zeros, validating the symmetry-derived radiation laws.}
\label{fig:S3}
\end{figure}

\begin{figure}[!tp]
\centering
\includegraphics[width=0.98\linewidth,height=0.72\textheight,keepaspectratio]{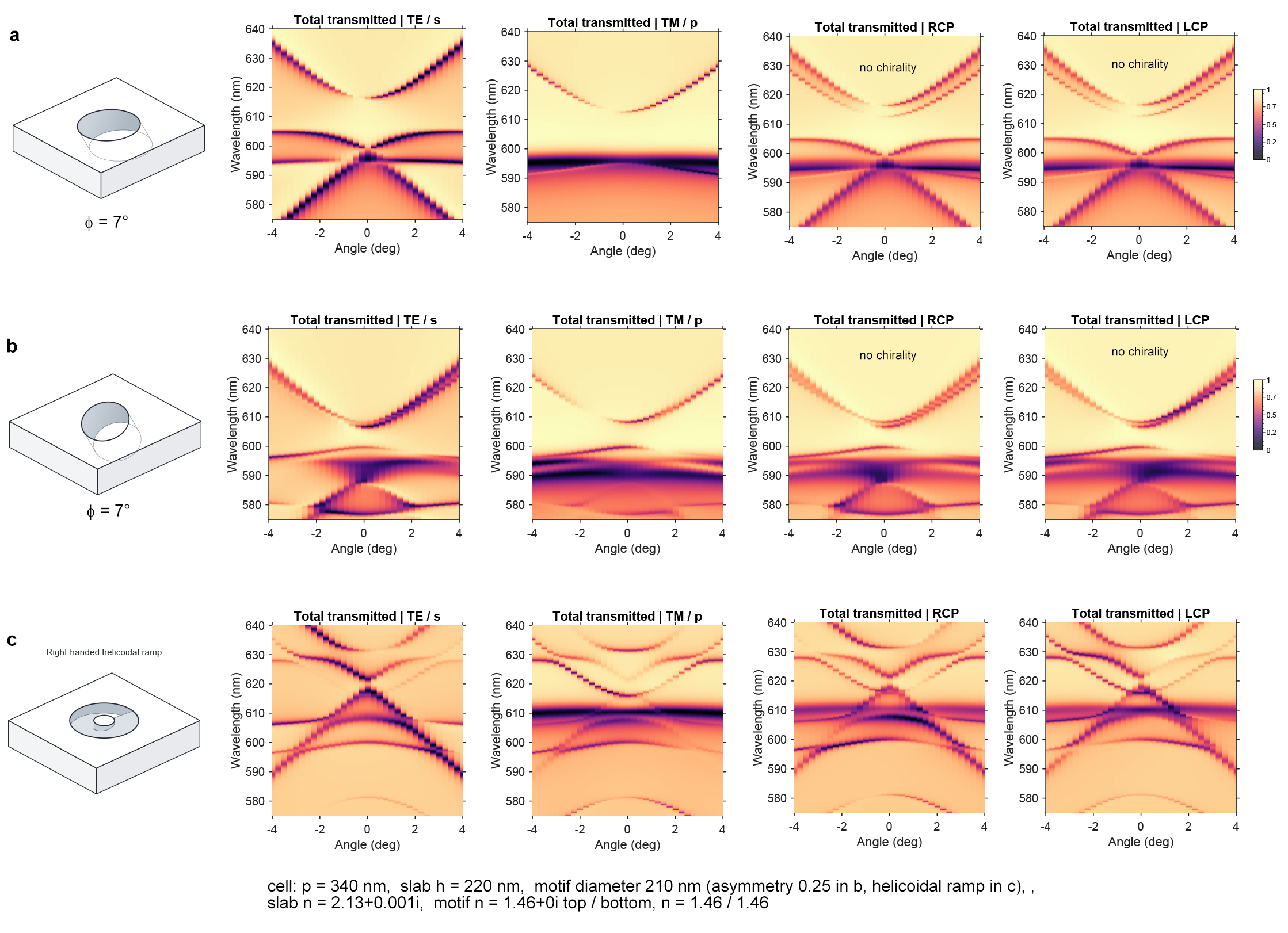}
\caption{Common-pole requirement and mode hybridization in dielectric metasurfaces. Calculated angle-resolved transmission spectra for S-, P-, RCP- and LCP-polarized illumination. \textbf{a}, Slanted circular aperture (\(\phi=7^\circ\)), for which the relevant S- and P-polarized resonances belong to distinct branches. The absence of a common pole prevents the application of the proposed single-resonance chirality-engineering mechanism. \textbf{b}, Introducing an in-plane elliptical deformation (\(\delta=0.25\)) brings the two branches spectrally closer without establishing a common pole, yielding no pronounced helicity-selective response. \textbf{c}, A right-handed helicoidal ramp provides an alternative route by promoting hybridization between otherwise polarization-separated modes, as reflected by the redistribution of resonant features across the S and P spectra and the emerging contrast between RCP and LCP transmission. Nevertheless, this example illustrates that intrinsic three-dimensional structural chirality does not necessarily translate into strong or intrinsic optical chirality. Although the helicoidal geometry produces a finite circular dichroism, maximal resonant helicity selectivity is attained only when the amplitude and phase conditions for circular-channel cancellation are simultaneously satisfied. The material composition, lattice period, slab thickness and characteristic aperture dimensions are deliberately kept close to those of the Chen-type slanted trapezoidal aperture (Fig. S3) to isolate the role of aperture geometry in the radiation-engineering mechanism. The helicoidal geometry is subsequently implemented in the silver metasurface and engineered to achieve maximal helicity selectivity in its optical response. Further spectral tailoring of the metasurface enables this response to be transferred to the emission of the coupled WS$_{2}$ monolayer, yielding circular dissymmetry approaching its theoretical limit.}
\label{fig:S4}
\end{figure}

\section{Benchmarks of Radiation-channel opening and mode hybridization}

\label{sec:nanohelix_design}
\subsection{Trapezoidal and helicoidal apertures}
Figures~\ref{fig:S3} and \ref{fig:S4} illustrate two routes to 
establishing the common-pole condition required by our radiation 
engineering strategy. The first consists in opening an additional 
radiation channel of an existing eigenmode. The second relies on 
hybridizing initially polarization-separated eigenmodes.

The Chen-type dielectric aperture in Fig.~\ref{fig:S3} provides a 
direct realization of the first route and a scalar implementation 
of the vectorial controls introduced in Figs.~\ref{fig:S1} 
and \ref{fig:S2}. In the square-aperture reference, the relevant 
$B_1$-derived branch radiates into the P channel away from 
$\Gamma$, while S radiation is symmetry-forbidden along 
$\Gamma$--X (Fig.~\ref{fig:S3}a). Introducing an in-plane taper 
$\delta$ opens the S radiation channel of the same eigenmode. 
The two complementary circular-channel zeros consequently emerge 
at opposite momenta, with their separation controlled by $\delta$ 
(Fig.~\ref{fig:S3}b). The additional through-film slant $\phi$ 
displaces the P radiation zero and hence the midpoint of the 
pair, bringing one circular-channel zero to normal incidence 
(Fig.~\ref{fig:S3}c). The branch-resolved analysis in 
Fig.~\ref{fig:S3}d illustrates the underlying mechanism. The 
phase reversal across the P radiation zero establishes opposite 
S/P quadratures on its two sides, while the equal-amplitude 
condition identifies the positions of maximal helicity selectivity.

The same geometric perturbations do not necessarily produce the 
same optical response in a different aperture. To illustrate 
this point, we retain material parameters, lattice period, slab 
thickness and characteristic aperture dimensions close to those 
of the Chen-type benchmark and change the aperture geometry 
(Fig.~\ref{fig:S4}). For the slanted circular aperture, the 
relevant S and P resonances belong to distinct photonic branches 
(Fig.~\ref{fig:S4}a). An additional in-plane elliptical 
deformation brings the two branches spectrally closer, yet they 
remain distinct and no appreciable helicity selectivity emerges 
(Fig.~\ref{fig:S4}b). Spectral proximity alone is insufficient 
to establish the required common-pole condition.

A possible route to overcoming this limitation is to promote 
mode hybridization through a continuous azimuthal variation of 
the aperture depth. The resulting helicoidal ramp breaks the 
mirror symmetries that otherwise prevent coupling between the 
two modal manifolds. Figure~\ref{fig:S4}c shows the substantial 
reorganization of the photonic branches and the emergence of 
a finite RCP/LCP transmission contrast. This example also 
highlights a distinction of practical importance. Intrinsic 
three-dimensional structural chirality does not necessarily 
translate into a strong chiral optical response or into 
helicity selectivity at normal incidence. Even when hybridization 
enables both polarization components to radiate from the same 
eigenmode, their amplitudes and relative phase must still be 
engineered to achieve circular-channel cancellation.

We exploit this second route in the silver nanohelical 
metasurface described in the main text and presented in Figure~\ref{fig:S5}. Although the circular-hole 
reference belongs to the $C_{4v}$ point group, the azimuthal 
depth variation of the helicoidal aperture generally breaks 
$C_{2z}$ symmetry. The radiation operator 
also retains independent top and bottom radiation channels to 
account for the asymmetric dielectric environment.
Remarkably, despite the intrinsic chirality of the unit cell, 
the relevant hybridized branch retains a strongly suppressed 
P radiation component near $\Gamma$, while its S component 
remains finite.
At normal incidence, the large imbalance between the two 
radiation amplitudes prevents circular-channel cancellation. 
Moving away from $\Gamma$, the P amplitude increases and can 
balance the S amplitude in phase quadrature. This behavior 
serves a different purpose from that of the Chen-type benchmark. 
Here, we seek complementary regions of maximal helicity 
selectivity at opposite finite momenta, distributed symmetrically 
within the collection range. The weak dispersion of the relevant 
hybridized branches further extends their spectral overlap with 
the WS$_2$ A-exciton over a broad angular range, allowing the 
engineered helicity--momentum dependence to be transferred 
to the monolayer emission.

\section{Model fitting and validation}
\label{Sec:fitting}

\subsection{Hybridization and dispersion}

\begin{figure}[!tp]
\centering
\includegraphics[width=0.98\linewidth,height=0.72\textheight,keepaspectratio]{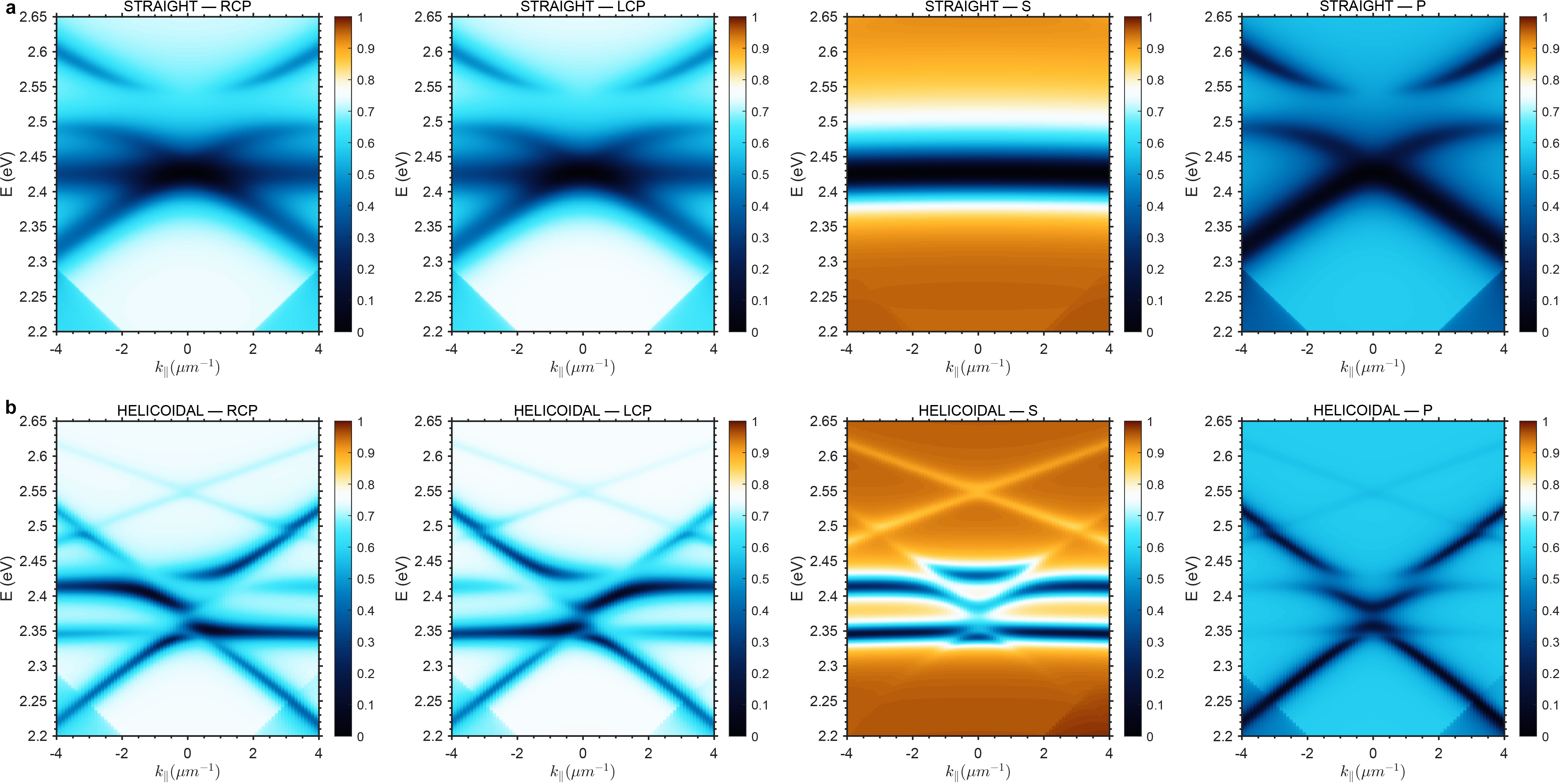}
\caption{\textbf{Helicoidal geometry induces hybridization between the $S$- and $P$-polarized photonic branches.} (a) Polarization- and helicity-resolved RCWA dispersions calculated along $\Gamma$--X for the non-helicoidal reference structure with a straight vertical aperture. (b) Corresponding dispersions for the helicoidal aperture. In the straight-hole reference, the $S$- and $P$-polarized branches remain largely separable. Introducing the helicoidal modulation hybridizes the $S$- and $P$-derived branches and redistributes their radiative weight, producing distinct RCP and LCP dispersions across the same underlying multimode band manifold.}
\label{fig:S5}
\end{figure}

Figure~\ref{fig:S5} compares the straight-hole reference with 
the helicoidal aperture in the Ag metasurface used for the 
experimental characterization. In the reference structure, 
the S and P resonances remain largely separated, and the two 
circular polarizations probe essentially the same photonic 
dispersion. Introducing the helicoidal ramp reorganizes the 
photonic branches and redistributes their radiative weight 
between the two linear polarization channels. The resulting 
RCP and LCP spectra exhibit complementary resonant features, 
consistent with the hybridization mechanism discussed in 
Fig.~\ref{fig:S4}.

\begin{figure}[!tp]
\centering
\includegraphics[width=0.98\linewidth,height=0.72\textheight,keepaspectratio]{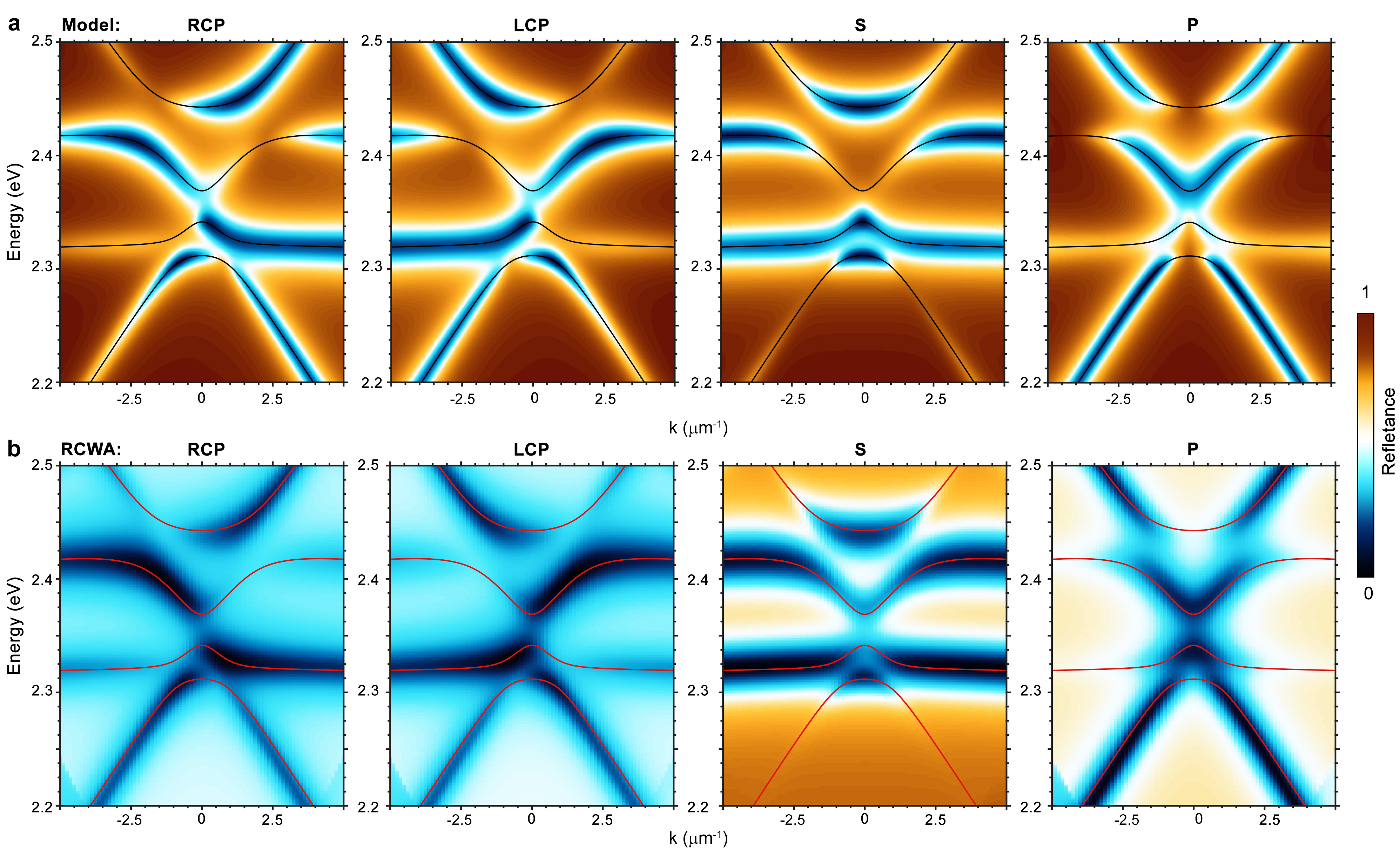}
\caption{\textbf{Validation of the Hamiltonian model against full-wave RCWA calculations.} (a) Helicity- and polarization-resolved dispersions obtained from the four-wave Hamiltonian and radiation operator. (b) Corresponding RCWA simulations. From left to right the panels show RCP, LCP, $S$, and $P$ responses. Black curves in the model panels and red curves on the RCWA maps trace the same four hybridized eigenbranches. Agreement of branch curvature, avoided crossings, polarization redistribution, and complementary RCP/LCP visibility validates the separation between the common multimode dispersion $\HH(k)$ and the momentum-dependent continuum coupling $\mathbf D(k)$.}
\label{fig:S6}
\end{figure}

Figure~\ref{fig:S6} compares the dispersions obtained from the 
four-wave Hamiltonian and its associated radiation operator 
with the full-wave RCWA calculations. The same four eigenbranches 
underlie all polarization-resolved spectra. The agreement in 
branch curvature, avoided crossings and polarization-dependent 
visibility supports the description of the system in terms of 
a common multimode Hamiltonian coupled to a structured radiation 
continuum. In particular, the complementary visibility of the 
branches in the RCP and LCP spectra is reproduced without 
introducing separate Hamiltonians for the two helicities. 
This distinction is central to our approach: the Hamiltonian 
determines the eigenstates and their dispersion, whereas the 
complex radiation operator determines how these states couple 
to the outgoing polarization channels.

\subsection{Jones matrix and modal radiation}

The full-wave vector calculation in the RCWA solver returns 
the complex reflection Jones matrix in the linear basis,
\begin{equation}
\mathbf R_{SP}(E,k)
=
\begin{pmatrix}
r_{SS}&r_{SP}\\
r_{PS}&r_{PP}
\end{pmatrix}.
\label{eq:J}
\end{equation}
The columns correspond to S- and P-polarized incidence, with 
the total reflected intensities given by their squared norms. 
The transformation to the circular basis accounts for the 
respective propagation directions of the incident and 
reflected waves.

To investigate the origin of the helicity contrast, we examine 
the complex amplitudes of the outgoing radiation. The full 
Jones matrix contains both resonant and non-resonant scattering 
and may include contributions from several poles, particularly 
near avoided crossings. Rather than identifying an individual 
matrix column with the modal radiation vector 
$\mathbf D\boldsymbol\psi_n$, we use the singular-value 
decomposition at each $(E,k)$,
\begin{equation}
\mathbf R_{SP}
=
\mathbf U
\begin{pmatrix}
\sigma_1&0\\
0&\sigma_2
\end{pmatrix}
\mathbf V^\dagger,
\qquad
\sigma_1\ge\sigma_2\ge0,
\label{eq:SVD}
\end{equation}
and define the dominant outgoing polarization estimator
\begin{equation}
\widehat{\mathbf a}_{SP}
=
\sigma_1\mathbf u_1
\equiv
\begin{pmatrix}
\hat a_S\\
\hat a_P
\end{pmatrix}.
\label{eq:ahat}
\end{equation}
The hat distinguishes this quantity from the radiation vector 
of an individual eigenmode. Its circular Stokes parameter, 
amplitude balance, relative phase and circular-channel residuals 
are evaluated using Eqs.~\eqref{eq:S3}, \eqref{eq:Bphi} 
and \eqref{eq:zeta}. The singular-value ratio
\begin{equation}
\rho_{\mathrm{rank}}=\sigma_2/\sigma_1
\label{eq:rank}
\end{equation}
quantifies the departure from a rank-one response. Small values 
indicate a dominant outgoing polarization, although they do 
not establish the presence of an isolated resonant pole.

\begin{figure}[t!]
\centering
\includegraphics[width=0.98\linewidth,height=0.72\textheight,keepaspectratio]{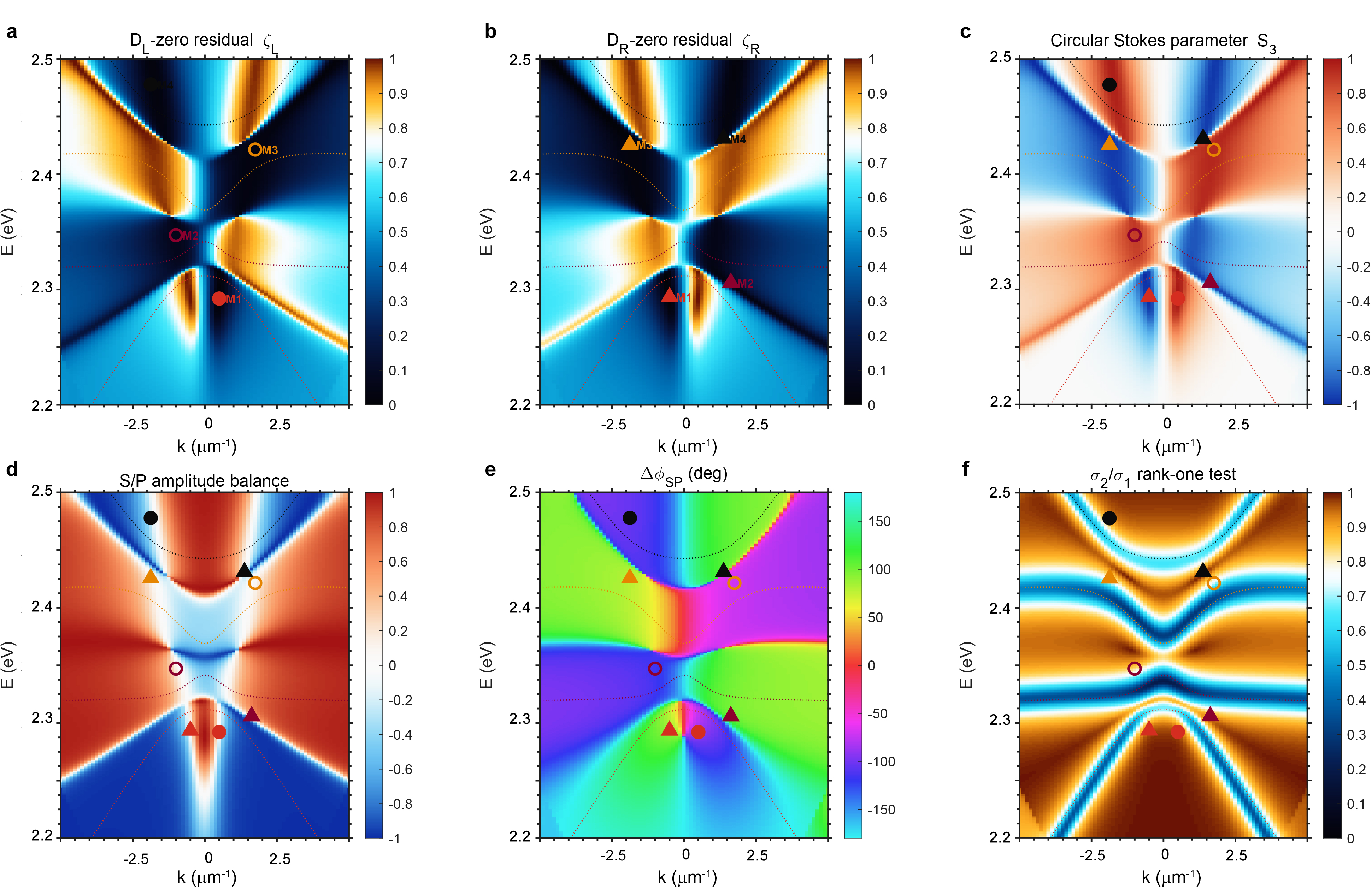}
\caption{\textbf{Chiral-radiation-zero diagnostics extracted from the complex RCWA Jones matrix.} (a) Normalized $a_L$-zero residual $\zeta_L$. (b) Normalized $a_R$-zero residual $\zeta_R$. (c) Circular Stokes parameter $S_3$. (d) $S/P$ amplitude balance $B_{SP}$. (e) Relative phase $\Delta\phi_{SP}=\arg(a_P)-\arg(a_S)$. (f) Singular-value ratio $\rho_{\mathrm{rank}}=\sigma_2/\sigma_1$. Dotted curves trace the four fitted hybrid branches. Circles identify $a_L\rightarrow0$ candidates and triangles $a_R\rightarrow0$ candidates; marker color labels the tracked branch. Open and filled markers indicate successively more stringent helicity-purity thresholds used in the analysis. At the chiral-zero candidates, channel suppression coincides with $|a_S|\simeq|a_P|$, $\Delta\phi_{SP}\simeq\pm90^{\circ}$, and $|S_3|\rightarrow1$. The rank-one map indicates where the raw Jones response can be represented by a single dominant outgoing polarization vector and where background/multimode contributions remain significant.}
\label{fig:S7}
\end{figure}

Figure~\ref{fig:S7} summarizes this analysis across the 
energy--momentum plane. The residual circular fractions in 
Figs.~\ref{fig:S7}a,b identify candidate regions of 
circular-channel cancellation. Their correspondence with 
the extrema of $S_3$, the S/P amplitude balance and the 
relative phase in Figs.~\ref{fig:S7}c--e reveals the origin 
of the helicity contrast. In particular, the suppression of 
one circular component occurs where the two linear radiation 
amplitudes become comparable and approach phase quadrature. 
The singular-value ratio in Fig.~\ref{fig:S7}f provides an 
additional measure of the dominance of the extracted 
polarization state.

Strictly, the radiation polarization of an individual 
resonance is determined by its pole residue. A pole-resolved 
analysis can be performed by fitting all four complex Jones 
elements with a shared complex pole,
\begin{equation}
\begin{gathered}
r_{ij}(E,k)=c_{ij}^{(0)}(k)+c_{ij}^{(1)}(k)(E-E_0)\\
+\frac{\mathcal R_{ij,n}(k)}{E-\widetilde E_n(k)},
\qquad i,j\in\{S,P\}.
\end{gathered}
\label{eq:common_pole_fit}
\end{equation}
For an isolated simple pole, the residue factorizes as
$\boldsymbol{\mathcal R}_n=
\mathbf a_n^{(\mathrm{out})}
[\boldsymbol\kappa_n^{(\mathrm{in})}]^T$
(Eq.~\eqref{eq:pole_expansion}), separating the outgoing 
radiation from the excitation efficiency. Its dominant left 
singular vector therefore gives the modal outgoing polarization.

\begin{figure}[t!]
\centering
\includegraphics[width=0.98\linewidth,height=0.72\textheight,keepaspectratio]{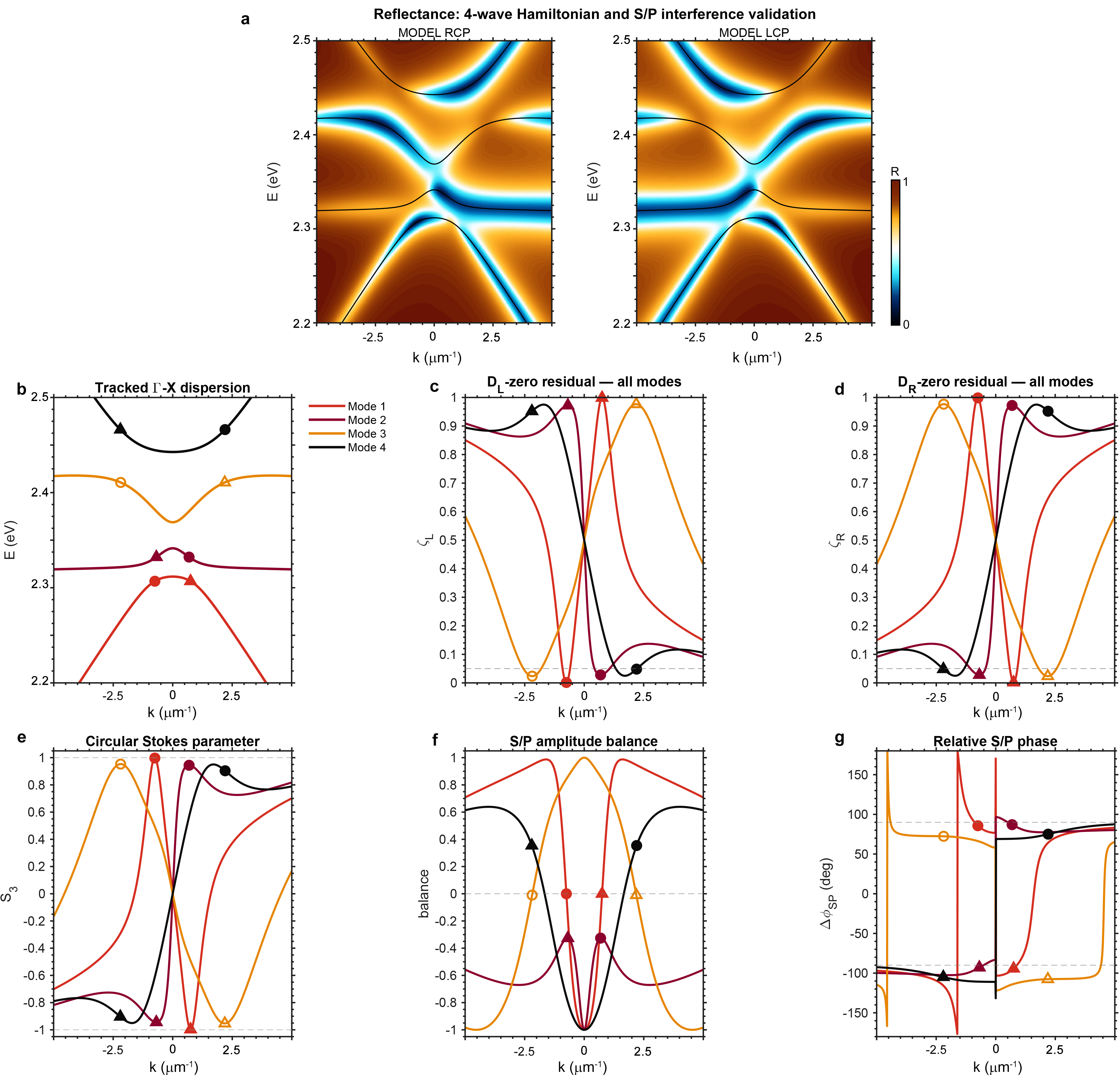}
\caption{\textbf{Mode-resolved chiral-zero diagnostics of the analytical four-wave radiation model.} (a) Helicity-resolved spectral maps generated by the fitted model. (b) Tracked $\Gamma$--X dispersion of modes M1--M4. (c,d) $a_L$- and $a_R$-zero residuals, with the dashed line marking the diagnostic threshold. (e) Circular Stokes parameter $S_3$. (f) $S/P$ amplitude balance $B_{SP}$. (g) Relative phase $\Delta\phi_{SP}$. Red, dark red, orange, and black curves correspond to M1--M4. Circles denote $a_L\rightarrow0$ candidates and triangles $a_R\rightarrow0$ candidates. The analytical model reproduces the simultaneous suppression of one circular projection, amplitude balance, and phase quadrature found independently in the RCWA Jones analysis of Fig.~\ref{fig:S7}.}
\label{fig:S8}
\end{figure}

Here, Fig.~\ref{fig:S7} examines the full RCWA scattering 
response, whereas Fig.~\ref{fig:S8} evaluates the radiation 
amplitudes of the individual eigenstates directly through 
the fitted four-wave model,
$\mathbf a_n^\eta=\mathbf D_{SP}^\eta\boldsymbol\psi_n$.

The branch-resolved analysis in Fig.~\ref{fig:S8} reveals 
how the helicity of each eigenmode evolves along its 
dispersion. Figures~\ref{fig:S8}a,b identify the four 
hybridized branches, while Figs.~\ref{fig:S8}c--g relate 
the circular-channel residuals to the corresponding Stokes 
parameter, amplitude balance and relative phase. The 
simultaneous approach to equal S/P amplitudes and phase 
quadrature reproduces the complementary helicity-selective 
regions identified in the full-wave Jones analysis. 
Importantly, the model attributes this behavior to the 
radiation of individual hybridized eigenstates rather than 
to the spectral overlap of independent S and P resonances.

\subsection{Near fields and radiation projections}
\label{sec:nearcheck}

\begin{figure}[t!]
\centering
\includegraphics[width=0.98\linewidth,height=0.72\textheight,keepaspectratio]{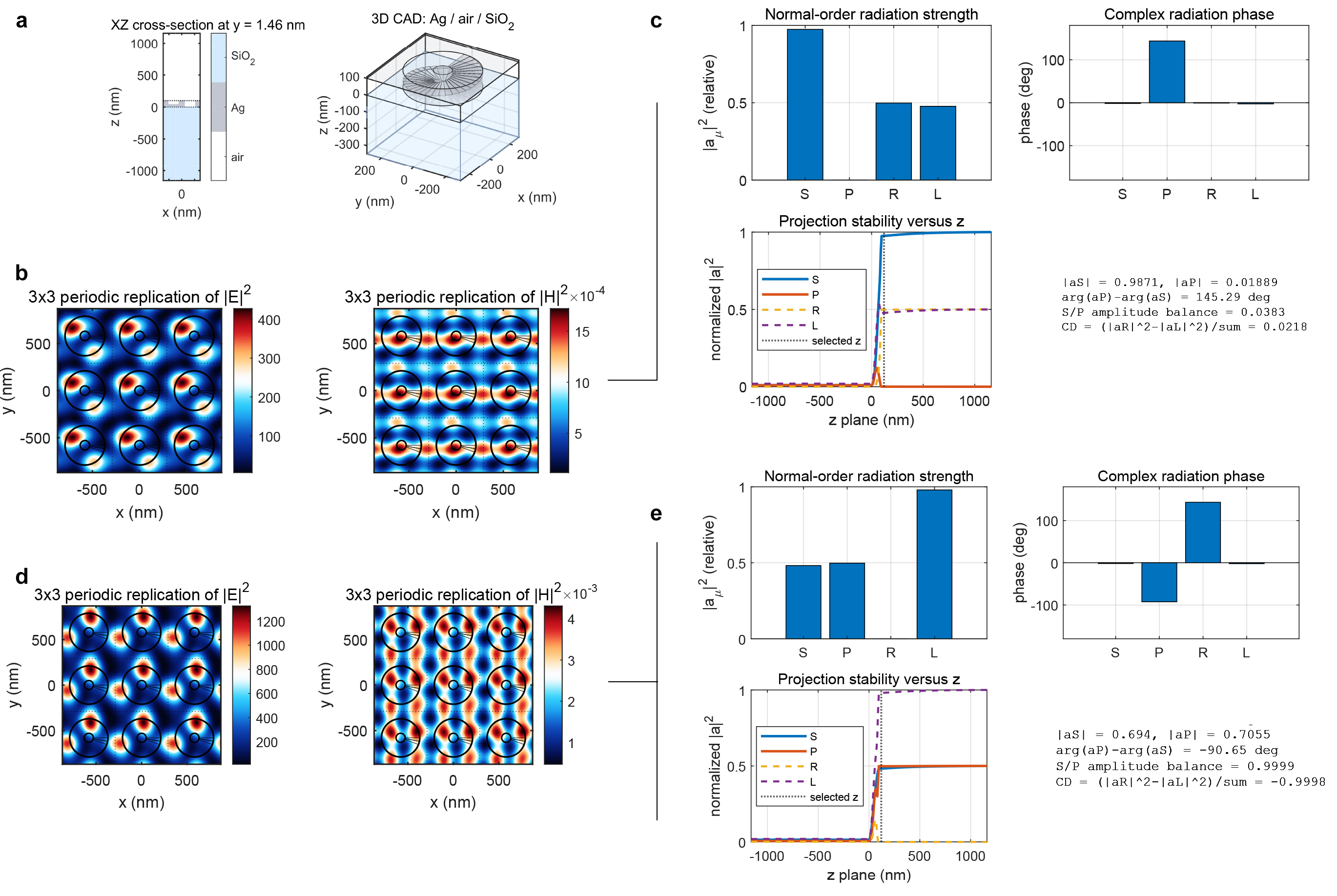}
\caption{\textbf{Near-field and radiation-channel characterization of the linear and chiral qBIC states.} (a) Material cross-section and three-dimensional CAD representation of the helicoidal aperture in the Ag film on SiO$_2$. (b) $3\times3$ periodic replication of the electric- and magnetic-field intensities for the linearly polarized qBIC. (c) Corresponding decomposition into $S$, $P$, RCP and LCP radiation amplitudes, their complex phases, and the stability of the projection with distance from the metasurface. The $P$ projection is strongly suppressed while the $S$ component remains radiative. (d) Periodically replicated electric- and magnetic-field intensities for the chiral qBIC. (e) Radiation-channel analysis of the chiral state. The nearly equal $S/P$ amplitudes and relative phase close to $-90^{\circ}$ satisfy Eq.~\eqref{eq:zero}, suppressing one circular projection while the complementary helicity remains radiative.}
\label{fig:S9}
\end{figure}

Figure~\ref{fig:S9} provides a complementary description 
of the radiation mechanism by comparing the near fields 
and far-field projections of the linearly and circularly 
polarized qBIC states supported by the same helicoidal 
geometry.

For the linearly polarized qBIC 
(Figs.~\ref{fig:S9}b,c), the P radiation component is 
strongly suppressed, while the S component remains finite. 
The resulting amplitude imbalance prevents cancellation 
in either circular channel. For the chiral qBIC 
(Figs.~\ref{fig:S9}d,e), both linear components contribute 
to the outgoing field with nearly equal amplitudes and 
a relative phase close to $-90^\circ$. Their coherent 
superposition suppresses one circular radiation component 
while maintaining finite radiation into the complementary 
helicity.

The radiation projections are evaluated at increasing 
distances from the metasurface to distinguish the 
propagating field from the evanescent contributions. 
The suppression of one circular component in the far field 
does not imply the absence of that component in the near 
field. Indeed, strong local fields can coexist with 
destructive interference in the corresponding outgoing 
radiation channel.

These results illustrate the distinction between the local 
electromagnetic field and its projection onto the radiation 
continuum. The helicoidal geometry enables the hybridization 
of the photonic modes, while the balance and relative phase 
of their radiation amplitudes determine the helicity of 
the emitted field.

\begin{figure}[t!]
\centering
\includegraphics[width=0.92\linewidth,height=0.72\textheight,keepaspectratio]{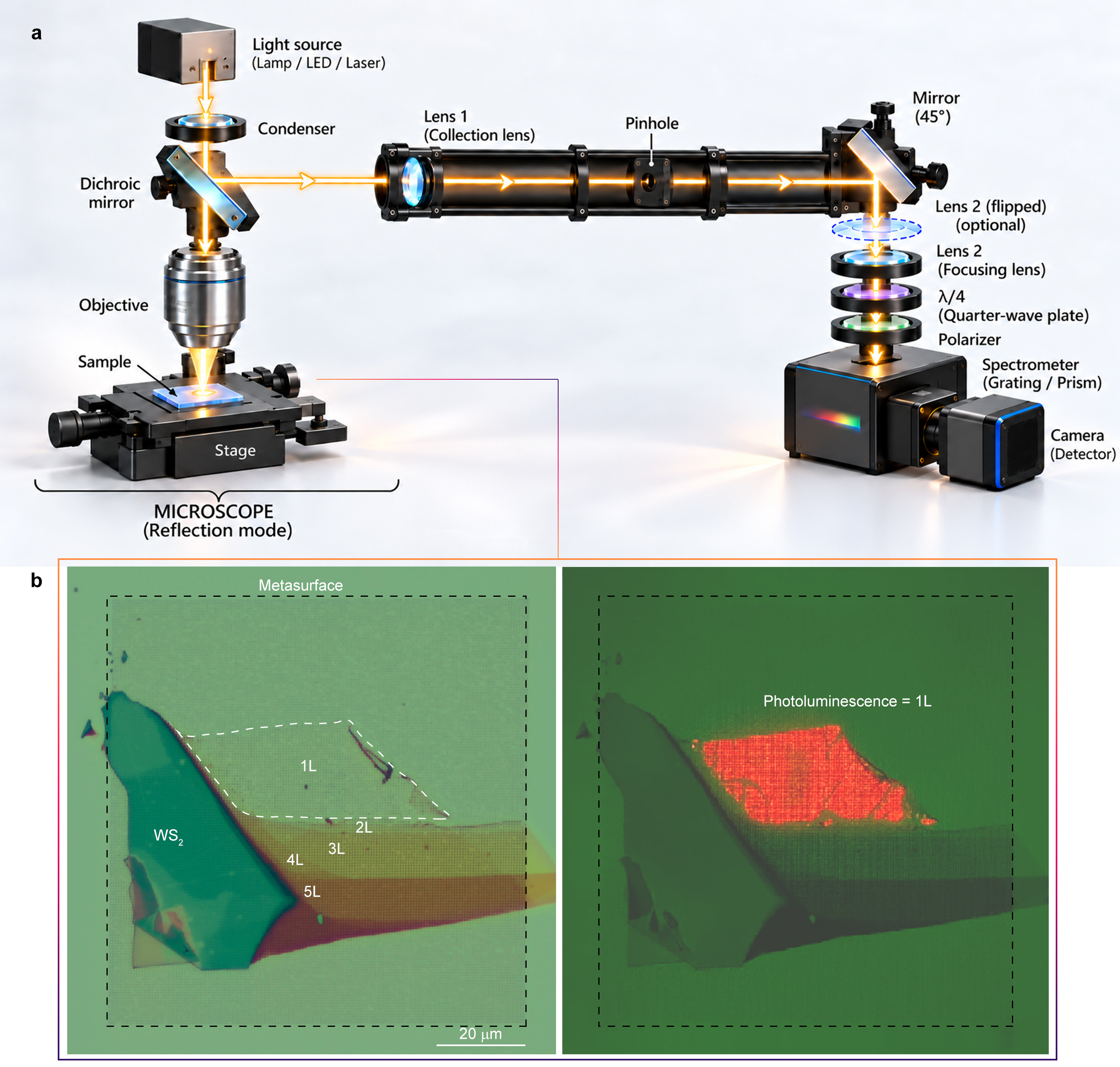}
\caption{\textbf{Optical characterization and WS$_2$ integration (measurement schematic).} (a) Schematic of the optical pathway used for polarization-resolved reflectance and 488-nm-excited PL, including objective/Fourier-plane collection, quarter-wave plate, analyser and spectrometer/CCD. (b) Schematic Ag/SiO$_2$ stack and monolayer WS$_2$ interface. The diagram is based on the reported experimental configuration and is not an optical micrograph or a measured PL map.}
\label{fig:S10}
\end{figure}

\begin{figure}[t!]
\centering
\includegraphics[width=0.90\linewidth,height=0.72\textheight,keepaspectratio]{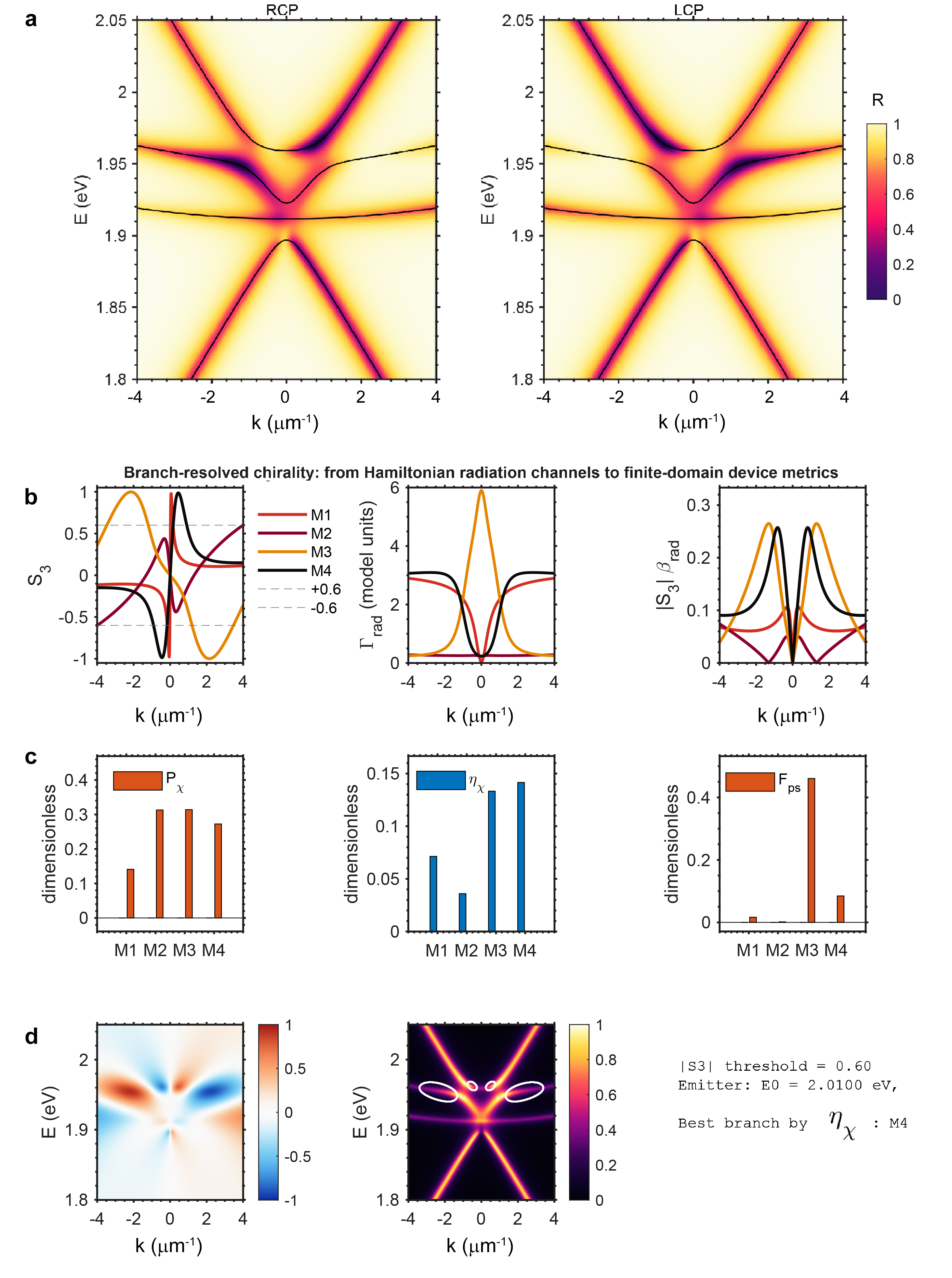}
\caption{\textbf{Branch-resolved chirality and finite-domain radiative metrics of the chiral four-wave model.} (a) RCP- and LCP-resolved spectral maps calculated from the fitted four-wave model; black curves trace the four hybrid eigenbranches. (b) Mode-resolved $S_3$, total radiative linewidth $\gamma_{\mathrm{rad}}=\gamma_R+\gamma_L$, and local chiral-radiation weight $|S_3|\beta_{\mathrm{rad}}$. Dashed lines in the $S_3$ panel mark the $|S_3|=0.60$ threshold used for the finite-domain analysis. (c) Integrated branch metrics: $P_\chi$ (emitter-weighted helicity purity), $\eta_\chi$ (chiral radiative efficiency), and $F_{\mathrm{ps}}$ (emitter-weighted phase-space coverage above $|S_3|=0.60$). M4 maximizes $\eta_\chi$, whereas M3 maximizes $F_{\mathrm{ps}}$, separating efficient chiral extraction from broad high-chirality coverage. (d) Continuous $S_3(E,k)$ map and normalized radiative spectral weight. White contours identify the part of the finite energy--momentum domain satisfying $|S_3|\ge0.60$. The emitter envelope is centered at $E_0=2.010$~eV.}
\label{fig:S11}
\end{figure}

\newpage
\section{Chiral radiation metrics}
\label{sec:metrics}

\subsection{Local quantities}
To quantify useful chiral radiation over the finite emitter and collection window (Fig.~\ref{fig:S11}), we distinguish helicity purity, radiative efficiency and phase-space coverage.


For tracked branch $n$, define the helicity-resolved radiative linewidths in the selected output channel as
\begin{equation}
\gamma_{R,n}(k)=|a_{R,n}(k)|^2,
\qquad
\gamma_{L,n}(k)=|a_{L,n}(k)|^2,
\label{eq:GammaRL}
\end{equation}
for power-normalized channels. The selected-port radiative linewidth used in Fig.~\ref{fig:S11}b is
\begin{equation}
\gamma_{\mathrm{rad},n}(k)=\gamma_{R,n}(k)+\gamma_{L,n}(k).
\label{eq:Grad}
\end{equation}
The full radiative linewidth sums both ports. In a single-port approximation, the helicity and branching fraction are
\begin{equation}
\begin{gathered}
S_{3,n}(k)=\frac{\gamma_{R,n}-\gamma_{L,n}}{\gamma_{R,n}+\gamma_{L,n}},
\\
\beta_{\mathrm{rad},n}(k)=
\frac{\gamma_{\mathrm{rad},n}(k)}
{\gamma_{\mathrm{rad},n}(k)+\gamma_{\mathrm{nr},n}(k)}.
\end{gathered}
\label{eq:betarad}
\end{equation}
The local quantity plotted in Fig.~\ref{fig:S11}b is
\begin{equation}
w_{\chi,n}(k)=|S_{3,n}(k)|\,\beta_{\mathrm{rad},n}(k).
\label{eq:localweight}
\end{equation}
This quantity penalizes nonradiative loss and low helicity purity. For a two-port calculation, the denominator of $\beta_{\mathrm{rad},n}$ and $\eta_{\chi,n}$ must use $\gamma_{\mathrm{rad},n}^{\mathrm{tot}}+\gamma_{\mathrm{nr},n}$, where $\gamma_{\mathrm{rad},n}^{\mathrm{tot}}=\sum_{\eta=t,b}\sum_{\sigma=R,L}|a_{\sigma,n}^{\eta}|^2$. The numerator retains the collected port. 

\subsection{Emitter weighting}

The normalized WS$_2$ emission envelope $W_X$ weights each branch within the A-exciton spectral region $E_0\pm0.04$~eV (with $E_0$ the spectral center used for the calculation):

\begin{equation}
w_{X,n}(k)=W_X[E_n(k)],
\label{eq:WX}
\end{equation}
The integration interval $\mathcal K$ is the collected momentum range in Fig.~\ref{fig:S11}. Figure~\ref{fig:S10} shows the Fourier-plane collection geometry described in Sec.~\ref{sec:setup}.

\subsection{Integrated metrics}

The helicity purity is
\begin{equation}
P_{\chi,n}=
\frac{\displaystyle\int_{\mathcal K}
w_{X,n}(k)\,\gamma_{\mathrm{rad},n}(k)\,|S_{3,n}(k)|\,dk}
{\displaystyle\int_{\mathcal K}
w_{X,n}(k)\,\gamma_{\mathrm{rad},n}(k)\,dk}.
\label{eq:Pchi}
\end{equation}
$P_\chi$ is the radiative-weighted mean helicity purity.

The chiral radiative efficiency is
\begin{equation}
\eta_{\chi,n}=
\frac{\displaystyle\int_{\mathcal K}
w_{X,n}(k)\,\gamma_{\mathrm{rad},n}(k)|S_{3,n}(k)|\,dk}
{\displaystyle\int_{\mathcal K}
w_{X,n}(k)\,[\gamma_{\mathrm{rad},n}(k)+\gamma_{\mathrm{nr},n}(k)]\,dk}.
\label{eq:etachi}
\end{equation}
$\eta_\chi$ additionally penalizes nonradiative loss.

The phase-space coverage is
{\small
\begin{equation}
F_{\mathrm{ps},n}(S_{\mathrm{th}})=
\frac{\displaystyle\int_{\mathcal K}
w_{X,n}(k)\,\gamma_{\mathrm{rad},n}(k)\,
\Theta\!\left(|S_{3,n}(k)|-S_{\mathrm{th}}\right)\,dk}
{\displaystyle\int_{\mathcal K}
w_{X,n}(k)\,\gamma_{\mathrm{rad},n}(k)\,dk}.
\label{eq:Fps}
\end{equation}
}
Here $\Theta$ is the Heaviside function, and $F_{\rm ps}$ is the fraction of weighted radiative output above threshold $S_{\rm th}=0.60$. In Fig.~\ref{fig:S11}c, M4 maximizes $\eta_\chi$ and M3 maximizes $F_{\rm ps}$. The continuous maps in Fig.~\ref{fig:S11}d use the branch spectral line shape
\begin{equation}
\begin{gathered}
\mathcal L_n(E,k)=
\frac{[\gamma_{\mathrm{tot},n}(k)/2]^2}
{[E-E_n(k)]^2+[\gamma_{\mathrm{tot},n}(k)/2]^2},
\\
\gamma_{\mathrm{tot},n}=\gamma_{\mathrm{rad},n}+\gamma_{\mathrm{nr},n},
\end{gathered}
\label{eq:Lorentz}
\end{equation}
and construct the helicity map
\begin{equation}
S_3(E,k)=
\frac{\sum_n \mathcal L_n(E,k)\,[\gamma_{R,n}(k)-\gamma_{L,n}(k)]}
{\sum_n \mathcal L_n(E,k)\,[\gamma_{R,n}(k)+\gamma_{L,n}(k)]},
\label{eq:S3map}
\end{equation}
while the normalized radiative spectral weight is proportional to
\begin{equation}
\mathcal R(E,k)\propto
\sum_n\mathcal L_n(E,k)\gamma_{\mathrm{rad},n}(k).
\label{eq:Rmap}
\end{equation}
The white contours in Fig.~\ref{fig:S11}d mark $|S_3|=0.60$ and make explicit where the helicity requirement and appreciable radiative spectral weight overlap.

\section{WS$_2$ photoluminescence}
\label{sec:PL}

\subsection{Optical setup}
\label{sec:setup}

Figure~\ref{fig:S10} shows the reflectance and micro-PL measurement path and Ag/WS$_2$ stack. PL was excited non-resonantly by linearly polarized 488-nm light and analysed in circular polarization using a quarter-wave plate and analyser.

\subsection{Valley selection rules}

Opposite circular optical selection rules characterize the $K$ and $K'$ valleys of monolayer WS$_2$~\cite{Xiao2012,Mak2012,Zeng2012}. Under non-resonant 488-nm excitation, relaxation and intervalley scattering distinguish material populations from far-field helicity~\cite{Glazov2014,Moody2016}. The optical feeding of a resonant state and its branching into the detected continuum are treated separately.

For branch $n$, define

\begin{equation}
\kappa_{\sigma n}(k,\omega)
\propto
\left|
\mathbf D_{\sigma}(k)\boldsymbol\psi_n(k)
\right|^2,
\qquad
\beta_{\sigma n}
=
\frac{\kappa_{\sigma n}}
{\kappa_{\mathrm{tot},n}},
\label{eq:beta}
\end{equation}
where $\kappa_{\mathrm{tot},n}$ includes the sum over radiative ports/helicities together with absorption, disorder/edge loss and other decay channels. A minimal weak-coupling expression for the detected PL is
\begin{equation}
\begin{aligned}
I_{\sigma}(k,\omega)
&=\eta_{\sigma}(k,\omega)
\sum_{\nu=K,K'}N_{\nu}\\
&\quad\times\sum_n\mathcal F_{\nu n}(k,\omega)
\beta_{\sigma n}(k,\omega)+I_{\sigma}^{\mathrm{bg}}.
\end{aligned}
\label{eq:PL}
\end{equation}
Here $N_\nu$ is the population feeding valley-linked transition $\nu$, $\mathcal F_{\nu n}$ describes projected LDOS and spatial overlap, $\beta_{\sigma n}$ the detected branching fraction, and $\eta_\sigma$ the collection response. A channel-resolved Green function already includes branching and must not be weighted a second time.

At a helicity-selective radiation zero,
\begin{equation}
\mathbf D_{\sigma}\boldsymbol\psi_n
\rightarrow0
\quad\Rightarrow\quad
\kappa_{\sigma n}
\rightarrow0
\quad\Rightarrow\quad
\beta_{\sigma n}
\rightarrow0,
\label{eq:PL_zero}
\end{equation}
while the local field and the complementary radiative channel can remain finite or enhanced. A dark feature in helicity-resolved PL is therefore an \emph{extraction zero}; it is not evidence that the local photonic state or exciton population vanishes. This distinction is consistent with the more general separation between local LDOS enhancement and far-field BIC leakage~\cite{Ji2025}.

\subsection{Valley populations and helicity}
Fast intervalley relaxation can suppress a steady-state valley-population imbalance even when the radiative branching fractions differ strongly. Consequently, pronounced helicity-selective PL does not establish a material valley polarization. The experiment probes valley-linked optical routing rather than an independent measurement of the valley populations.

\subsection{Exciton--photon model}
\label{sec:fw4_ws2_pl}

To model the measured momentum-resolved PL, we extend the four-wave Hamiltonian to two valley excitons, $K$ and $K'$. In the photonic basis $(D_+,Q_1,D_-,Q_2)$, the effective photonic Hamiltonian is

\begin{equation}
\begin{gathered}
H_{\rm{eff}}(k)=H_{\mathrm{H}}(k)
-\frac{i}{2}\left[D^{\dagger}(k)D(k)+\Gnr\right],
\\
D(k)=\begin{pmatrix}D_R(k)\\D_L(k)\end{pmatrix},
\end{gathered}
\label{eq:fw4_nonhermitian_pl}
\end{equation}
Here $\Gnr=\gamma_{\mathrm{nr}}\mathbb{I}_4$ in the diagonal-loss approximation used for the fit.

with $D_R=(D_S-iD_P)/\sqrt{2}$ and $D_L=(D_S+iD_P)/\sqrt{2}$.
The radiation amplitudes of an eigenstate
are obtained by coherent projection onto the right- and left-circular channels.

The weak-coupling PL fit uses the six-state Hamiltonian with two valley excitons
\begin{equation}
H_6(k)=
\begin{pmatrix}
H_{\rm {eff}}(k) & \mathbf g_K(k) & \mathbf g_{K'}(k)\\
\mathbf g_K^{\dagger}(k) & E_X-i\gamma_X/2 & 0\\
\mathbf g_{K'}^{\dagger}(k) & 0 & E_X-i\gamma_X/2
\end{pmatrix},
\label{eq:fw6_ws2_pl}
\end{equation}
where $E_X$ and $\gamma_X$ denote the exciton energy and linewidth
(in the same energy units as the Hamiltonian). The valley-dependent
coupling vectors can be generally parameterized as
\begin{equation}
\begin{gathered}
\mathbf g_K(q)=\frac{1+s_Xq}{2}
\begin{pmatrix}
2g_1e^{i\varphi_1^{(X)}}\\2g_2e^{i\varphi_2^{(X)}}\\
2g_3e^{i\varphi_3^{(X)}}\\2g_4e^{i\varphi_4^{(X)}}
\end{pmatrix},\\
\mathbf g_{K'}(q)=T_4\mathbf g_K^*(-q),\\
T_4=\begin{pmatrix}
0&0&1&0\\0&-1&0&0\\1&0&0&0\\0&0&0&-1
\end{pmatrix}.
\end{gathered}
\label{eq:fw_valley_couplings_pl}
\end{equation}
$T_4$ implements the candidate time-reversal pairing of the Hermitian four-wave basis. Reciprocity of the dissipative model was checked separately by comparing hybrid eigenenergies at $\pm q$.

\begin{figure}[!tp]
\centering
\includegraphics[width=0.90\linewidth,height=0.72\textheight,keepaspectratio]{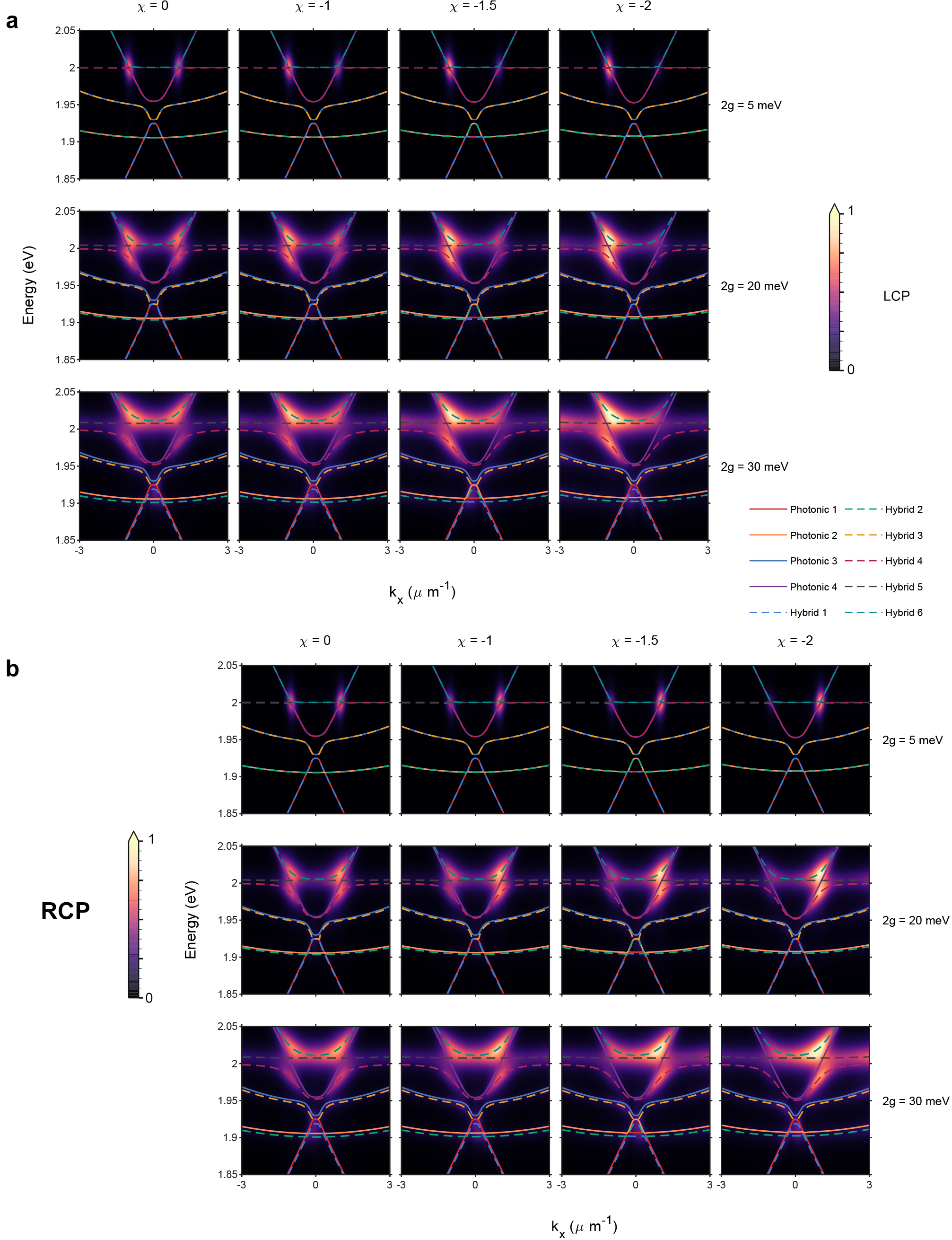}
\caption{\textbf{Branch-resolved chiral emission in the exciton--photon model.} (a) Normalized LCP-resolved PL maps for increasing chirality parameter $\chi_g$ and exciton--photon coupling $2g$. (b) Corresponding RCP maps. Dashed curves trace the hybrid eigenbranches. Emitter energy: 2.006 eV; linewidth (FWHM): 37 meV.}
\label{fig:S12}
\end{figure}

The eigenmodes $H_6(q)\mathbf u_n=\lambda_n\mathbf u_n$ are tracked by adjacent-momentum eigenvector overlap. For normalized right eigenvectors with photonic components $\mathbf u_n^{\rm ph}$ and exciton components $u_{nK},u_{nK'}$, the calculated PL is
\begin{align}
I_\sigma(E,q)&\propto
\sum_n W_n(q)\,
\left|D_\sigma(q)\mathbf u_n^{\rm ph}(q)\right|^2
\mathcal L_n(E,q),\\
W_n(q)&=p_K|u_{nK}|^2+p_{K'}|u_{nK'}|^2
\notag\\
&\quad+\eta_{\rm res}\left(1-|u_{nK}|^2-|u_{nK'}|^2\right),\\
\mathcal L_n(E,q)&=
\frac{\gamma_n(q)/(2\pi)}
{[E-\operatorname{Re}\lambda_n(q)]^2+[\gamma_n(q)/2]^2},\\
\gamma_n(q)&=2|\operatorname{Im}\lambda_n(q)|+\gamma_{\rm add},
\label{eq:fw_valley_pl_intensity}
\end{align}
Here $p_K=(1+P_V)/2$ and $p_{K'}=(1-P_V)/2$ specify valley-population weights; $\eta_{\rm res}$ accounts for optional photonic-reservoir feeding. Radiation within each mode is coherent. Different modes add incoherently, weighted by their excitonic fractions. Figure~\ref{fig:S12} shows RCP/LCP spectral maps calculated as functions of $\chi_g$ and $2g_j=2g$ ($j=1,\ldots,4$). Circular dissymmetry is calculated as
\begin{equation}
\mathcal{D}(E,k_{\parallel})=
\frac{2\,[I_R(E,k_{\parallel})-I_L(E,k_{\parallel})]}
{I_R(E,k_{\parallel})+I_L(E,k_{\parallel})}.
\label{eq:fw_valley_pl_dissymmetry}
\end{equation}
Experimental intensities were acquired under identical CCD exposure conditions; display-only scaling was excluded from dissymmetry evaluation. The model was fitted as described in Sec.~\ref{Sec:fitting}, with exciton energy fixed when fitting the coupling strength. Parameters are reported in Table~\ref{tab:fw4_ws2_fit}.

\begin{table}[!tp]
\centering
\caption{Fitted and fixed parameters ($\hbar=1$; energy units) for the RCP WS$_2$ PL fit in Fig. 6e of the main text.}
\label{tab:fw4_ws2_fit}
\begingroup
\footnotesize
\setlength{\tabcolsep}{4.5pt}
\renewcommand{\arraystretch}{1.03}
\begin{tabularx}{\textwidth}{@{}l l X@{}}
\toprule
Parameter & Fit value & Definition and units \\
\midrule
\multicolumn{3}{@{}l}{\textit{Four-wave photonic Hamiltonian}} \\
$\omega_1$ & $1.917$ & Reference Dirac crossing point (eV). \\
$(\omega_2,\omega_3)$ & $(1.907,\,1.932)$ & Quadratic bare-mode energies (eV). \\
 $v_g$ & $70\pm5$ & Group velocity of Dirac waves (meV per unit $k$ in inverse micron). \\
$(\alpha_1,\alpha_2)$ & $(0.51\pm0.05,\,0.44\pm0.05)\times 70$ &  Quadratic bare dispersion coefficients (meV$\,\mu$m$^{2}$). \\
$(U,C,V)$ & $(2\pm0.5,\,2\pm1,\,-8\pm3)$ & Four-wave coherent coupling parameters (meV). \\
\addlinespace[2pt]
\multicolumn{3}{@{}l}{\textit{Non-Hermitian radiation and chiral coupling}} \\
$\gamma_{\mathrm{nr}}$ & $5$ & Non-radiative photonic diagonal term (meV). \\
$(\gamma_1,\gamma_2,\gamma_3,\gamma_4)$ & $(10\pm3,\,5\pm1,\,10\pm3,\,5\pm1)$ & Bare FW radiation loss parameters (meV). \\
$(\phi_1,\phi_2,\phi_3,\phi_4)$ & $(0,\,0,\,0,\,0)$ & Bare radiation phases (degrees). \\
$\chi_g$ & $+2$ & RCP chiral coefficient (dimensionless). \\
\addlinespace[2pt]
\multicolumn{3}{@{}l}{\textit{WS$_2$ exciton-polariton emission}} \\
$E_X$ & $2.006$ & WS$_2$ A-exciton energy (eV). \\
$\gamma_X$ & $37$ & Exciton FWHM (meV). \\
$(2g_1,2g_2,2g_3,2g_4)$ & $(18\pm3,\,18\pm3,\,18\pm3,\,18\pm3)$ & Bare basis-resolved exciton--photon splitting parameters (meV). \\
$(\varphi_1^X,\varphi_2^X,\varphi_3^X,\varphi_4^X)$ & $(0,\,0,\,0,\,0)$ & Complex phases of $K$-valley exciton--photon couplings (degrees). \\
$(s_X,P_V)$ & $(0,\,0)$ & Odd-in-$k$ valley-coupling slope and valley-population polarization. \\
Emission model & Modal Lorentzians & PL weighted by Hopfield exciton coefficient $|X^2|$; $K/K'$ represented by time-reversal-paired excitons (six states). \\
\addlinespace[2pt]
\multicolumn{3}{@{}l}{\textit{Momentum calibration and spectral reconstruction}} \\
$k$ range; $N_k$ & $[-3,\,+3]$; $501$ & Momentum range ($\mu$m$^{-1}$) and number of calculated momentum samples. \\
Mode tracking & Enabled & Assignment by adjacent-momentum eigenvector overlap. \\
$E$ range; $N_E$ & $[1.90,\,2.05]$; $401$ & Reconstructed photon-energy range (eV) and number of energy samples. \\
\bottomrule
\end{tabularx}
\endgroup
\end{table}

\begin{figure}[!tp]
\centering
\includegraphics[width=0.93\linewidth,height=0.72\textheight,keepaspectratio]{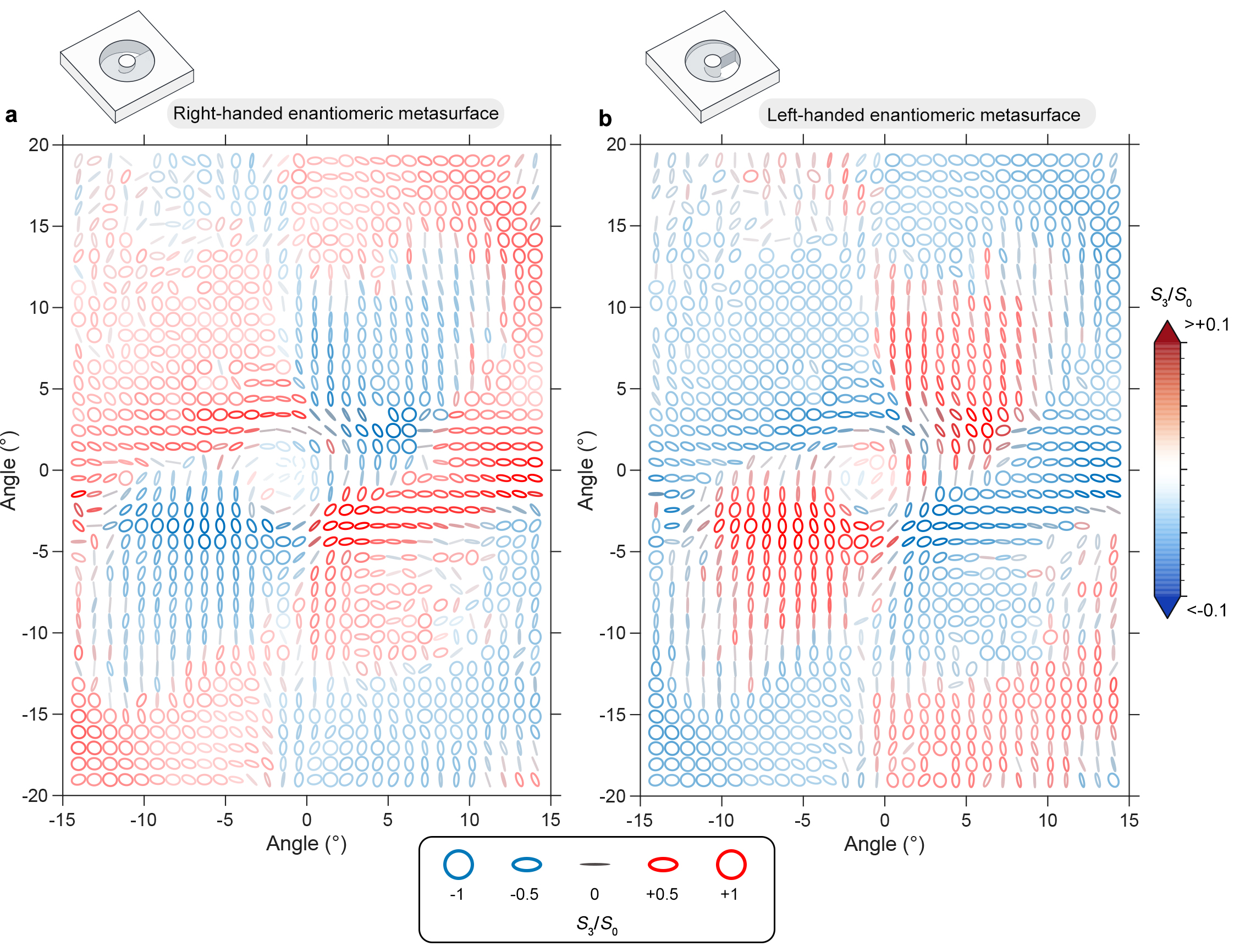}
\caption{\textbf{Enantiomer-dependent polarization textures of WS$_2$ photoluminescence.} Momentum-resolved polarization ellipses of WS$_2$ photoluminescence coupled to right-handed (a) and left-handed (b) silver nanohelical apertures. Ellipse orientation and ellipticity encode the local polarization state, while the colors indicate the normalized circular Stokes parameter $S_3$. The reversal of structural handedness redistributes the circular-polarization domains. Ellipse opacity is weighted by the local emission intensity. The plotted $S_3$ color scale is thresholded near $\pm0.1$ and should not be read as a continuous quantitative scale extending to $\pm1$. These polarization textures alone do not establish an imbalance between WS$_2$ valley populations.}
\label{fig:S13}
\end{figure}

\subsection{Helicity-dependent momentum routing}
\label{sec:reciprocal_momentum_routing}

For approximately symmetric exciton feeding and collection, 
the complementary radiation zeros at opposite momenta result 
in $I_R(k,\omega)\simeq I_L(-k,\omega)$ on the relevant 
branch pair. The structural handedness thus determines the 
association between photon helicity and emission direction.

Figure~\ref{fig:S13} illustrates this mechanism by comparing 
the momentum-resolved polarization textures of WS$_2$ 
photoluminescence coupled to right- and left-handed silver 
nanohelical apertures. Reversing the structural enantiomer 
changes the sign of the chirality parameter $\chi_g$ and 
reverses the helicity distribution across momentum space, 
while preserving the overall winding of the polarization 
texture, with topological charge $+1$ for both enantiomers. 
The structural handedness therefore controls the spatial 
distribution of the circular polarization domains without 
reversing the polarization winding.

This comparison provides experimental evidence that the 
helicity--momentum dependence of the photoluminescence is 
governed by the engineered radiation properties of the 
metasurface. The enantiomeric geometry acts as a control 
parameter for routing the two circular polarization 
components of the WS$_2$ emission into complementary 
momentum regions.

\end{document}